\documentclass[preprint,12pt,authoryear]{elsarticle}

\usepackage{amssymb} 
\usepackage{amsmath} 
\usepackage[hidelinks]{hyperref} 
\usepackage{xcolor} 
\hypersetup{colorlinks=true,linkcolor=blue,
            urlcolor=blue,citecolor=blue}


\usepackage[margin=1.0in]{geometry} 
\usepackage{cleveref}
\Crefname{equation}{Eq.}{Eqs.}
\Crefname{figure}{Fig.}{Figs.}
\Crefname{table}{Tab.}{Tabs.}
\Crefname{section}{Sec.}{Secs.}

\usepackage{pdfpages} 

\newcommand{\nn}{\nonumber}
\newcommand{\bs}[1]{\boldsymbol{#1}}
\newcommand{\rbr}[1]{\left( {#1}\right)} 
\newcommand{\vbr}[1]{\left( {#1} \right)} 
\newcommand{\sbr}[1]{\left[ {#1} \right]} 
\newcommand{\modulus}[1]{\left\lvert{#1} \right\rvert} 
\newcommand{\qtex}[1]{\quad \text{#1}\quad} 
\newcommand{\msemi}{\quad ; \quad} 

\newcommand{\pd}{\partial}
\newcommand{\eps}{\varepsilon}
\newcommand{\beps}{\bs{\varepsilon}}
\newcommand{\sig}{\sigma}
\newcommand{\bsig}{\bs{\sigma}}
\newcommand{\iden}{\bs{I}}
\newcommand{\idenfthsym}{\mathbb{I}^s} 
\newcommand{\bgam}{\bs{\gamma}}

\newcommand{\tdtnpone}{^{\rbr{n+1}}}
\newcommand{\tdtnp}{} 
\newcommand{\tn}{^{\rbr{n}}}

\newcommand{\bsigtdt}{\bsig\tdtnp}

\newcommand{\bsigdevtdt}{\bs{s}\tdtnp}
\newcommand{\bepst}{\beps\tn}
\newcommand{\bepstdt}{\beps\tdtnp}

\newcommand{\Bet}{\bs{B}_e\tn}
\newcommand{\Betdt}{\bs{B}_e\tdtnp}

\newcommand{\defrtdt}{\bs{d}\tdtnp}
\newcommand{\ct}{c\tn}
\newcommand{\ctdt}{c\tdtnp}
\newcommand{\qdott}{\dot{q}\tn}
\newcommand{\qdottdt}{\dot{q}\tdtnp}
\newcommand{\sigtdt}{\sig\tdtnp}

\begin{document}

\begin{frontmatter}

\title{{\bf FEM simulations  of large-strain viscoplastic flow and strain-induced phase transformation under high pressure  in a dynamic rotational diamond anvil cell }}

\author[ISUAerE]{Aniket Singh \corref{email}}

\author[UMAerE]{Achyut Dhar \corref{email}}

\author[ISUAerE,ISUMechE]{Valery I. Levitas \corref{email}}

\cortext[email]{Email: \href{mailto:anikets@iastate.edu}{anikets@iastate.edu};
                \href{mailto:adhar@iastate.edu}{adhar@iastate.edu};
                \href{mailto:vlevitas@iastate.edu}{vlevitas@iastate.edu (Corresponding author)}}

\affiliation[ISUAerE]{
  organization={Department of Aerospace Engineering},
  institution={Iowa State University, Ames, IA 50011, USA}
}

\affiliation[UMAerE]{
  organization={Department of Aerospace Engineering and Mechanics},
  institution={University of Minnesota, Minneapolis, MN 55455, USA}
}

\affiliation[ISUMechE]{
  organization={Department of Mechanical Engineering},
  institution={Iowa State University, Ames, IA 50011, USA}
}

\begin{abstract}

Processes involving severe plastic deformation (SPD) and phase transformations (PTs) under high pressures are widespread in various technologies for producing nanostructured high-pressure phases, surface treatment, friction and wear, nature, and physical studies. Coupled SPD and PTs are studied in situ in a rotational diamond anvil cell (RDAC), in which torsion is applied to the compressed materials, combined with finite element method (FEM) analysis. Recently, the first in situ experiments on high-strain-rate SPD and PTs were performed in a dynamic RDAC {with rough anvils}. The goal of the paper is to present the first model, FEM algorithms, and simulations for the severe viscoplastic deformations and PTs to support ongoing experimental efforts, including planning of experiments and measurement strategy.   A simple generalization of the model for coupled viscoplastic strain and strain-induced PTs for a high-strain-rate process is suggested and specified for the $\alpha-\omega$ PT in Zr. { The } model involves finite elastic, plastic, and transformational strains, nonlinear elasticity, pressure-, plastic strain rate-, and volume fraction of   $\omega$-Zr-dependent yield strength, and plastic strain-governed and pressure- and strain rate-dependent PT kinetics. Deformations of diamonds are described by the fourth-order elastic energy with cubic symmetry. The key computational challenge was to find an expression for the consistent tangent moduli { for sample}, which was done using two different methods.
Contact conditions included complete adhesion along the diamond culet and Coulomb friction on the variable contact area between the sample and the conical region of the diamond.  Viscoplastic solutions are obtained for {dynamic} torsion under constant force without PT and with PT, and with strain-rate-independent and {strain-rate-}dependent kinetics. Complex redistributions of the friction stress components, pressure, equivalent plastic strain, strain rate, {yield strength} and volume fraction of $\omega$-Zr are obtained and analyzed.  
Viscoplastic and frictional heating produce a small temperature increase, proving that a dRDAC offers a unique opportunity for high-strain-rate testing under high pressure at practically constant temperature. Obtained results develop intuition for planning and analyzing experimental results and will be used for iterative experimental/computational development of corresponding models.

\end{abstract}

\end{frontmatter}

\tableofcontents

\noindent\rule{\textwidth}{0.5pt}

\section{Introduction}
\label{sec:Introduction}

Processes involving coupling of SPD and PTs under high pressures are widespread in the synthesis of metastable high-pressure phases (\cite{bridgman-1935,bridgman-1937,Blank-Estrin-2014,Blank-MatTran-19,Cheng-Levitas-etal-12,levitasetal-SiC-12,Gaoetal-17,Levitas-MT-23,Levitas-ProgMatSci-26}) and nanostructured materials (\cite{edalati2022nanomaterials,Review-24,Review-ceramics-25,Mazilkin-19,Levitas-ProgMatSci-26}), contact friction, wear, cutting, polishing,  and other surface processing techniques (\cite{Patten-Cherukuri-Yan-section6-04,Goeletal-15}), the interpretation of the deep-focus earthquake (\cite{green+burnley-1989,green-etal-Science-13,levitas2021resolving}), and in physical experiments that model the above phenomena.
SPD  under high pressure is routinely used for producing nanostructured materials with unique combinations of properties 
(\cite{edalati2022nanomaterials,Review-24,Review-ceramics-25}). In most cases, high pressure torsion (HPT) with metallic or ceramic  anvils, initiated by \cite{bridgman-1935,bridgman-1937,bridgman-1947,bridgman-book1952}, is applied for these purposes.  However, these processes cannot be studied in situ and extensive post-mortem characterization methods, including X-ray diffraction, transmission and scanning electron microscopy, etc., are utilized. Development of the rotational diamond anvil cell (RDAC) 
(\cite{Blank-Estrin-2014,Blank-MatTran-19,novikov+polotnyak+shvedov+levitas-1999,RDAC-ISM-15}) 
allowed researchers to examine processes occurring during  HPT in situ using X-ray diffraction with synchrotron radiation at the governmental facilities (\cite{Pandey-Levitas-ActaMat-20,Yesudhasetal-NatCom-Si-24,Lin-Levitas-Zr-PT-nanostructure-25,Linetal-olivine-GRL-25,Bradby-APL-25}).

 An analytical solution for twisting a sample under constant force by rigid anvils was presented in \cite{Levitas-chapter-04}.
 FEM simulations of plastic flow during HPT with metallic anvils were reviewed  in \cite{Vinogradov-Estrin-18,Pereira-Figueiredo-review-19}; see also \cite{Menhdi-Levitas-Feng-MSEA-17}.
 FEM simulations of plastic flow in RDAC were initiated in \cite{levitas-zarechnyy-APL-07,Levitas-Zarechnyy-HPR-10} assuming  small elastic strains and Hooke's elasticity rule and 
 in \cite{Feng-Levitas-Sci-Rep-17,Feng-Levitas-IJP-17} with large elastic strains, nonlinear elasticity, and pressure-dependent yield strength.
 We would also like to mention FEM simulations of compression in DAC up to megabar pressures, in \cite{merkel+hemley+mao-1999,Merkel-FEM-00} in a simplified formulation and  in \cite{Feng-Levitas-Hemley-IJP-16,Levitas-Kamrani-W-19} in a strictly geometrically nonlinear formulation,
  which were well fitted to 
 experimental pressure distributions and sample thickness profiles from \cite{hemley-97,Li-etal-PNAS-17}.
 This allowed one to determine reliable distributions of all components of stress and plastic strain tensors in \cite{Feng-Levitas-Hemley-IJP-16,Levitas-Kamrani-W-19}, which could not be measured.

  Starting from works by \cite{bridgman-1935,bridgman-1937,bridgman-1947} (see also review in \cite{Edalati-Horita-16}), followed by experiments in RDAC (\cite{Blank-Estrin-2014,Levitasetal-JCP-BN-06,Cheng-Levitas-etal-12,levitasetal-SiC-12,Pandey-Levitas-ActaMat-20,Bradby-etal-NanoLett-26}), 
  it was known that SPD reduces the PT pressure compared to hydrostatic conditions, leads to new phases that cannot be obtained under hydrostatic conditions, substitutes reversible PTs with irreversible PTs, and leads to plastic strain-controlled kinetics instead of time-controlled one. The largest reduction in PT pressure is for  PT graphite to cubic diamond (from 70 to 0.7 GPa, i.e., by a factor of 100) and  reversible graphite-hexagonal diamond PT (from 20 to 0.4 GPa, i.e.,  by 50 times) (\cite{Gaoetal-17}), 
   for  highly ordered rhombohedral to cubic BN (from 55 to 5.6 GPa) (\cite{levitas+shvedov-2002}), as well as for  Si-I to Si-II PT for 100 nm particles
   (from 16.2 to 0.3 GPa, i.e., by a factor of 54) (\cite{Yesudhasetal-NatCom-Si-24}). Some PTs were not observed at any hydrostatic pressure and room temperature but were obtained under plastic straining. Examples include PTs from olivine to spinel  (\cite{Linetal-olivine-GRL-25}), Si-I to Si-III PT in  30 nm  particles  (\cite{Yesudhasetal-NatCom-Si-24}), and PT from highly disordered hexagonal to superhard wurtzitic BN (\cite{Cheng-Levitas-etal-12}).
         The main results are analyzed in the short reviews \cite{Levitas-JPCM-18,Levitas-MT-19,Levitas-MT-23}  and the comprehensive review  \cite{Levitas-ProgMatSci-26}.

  The first analytical description of these phenomena  at three scales was
suggested in  \cite{Levitas-chapter-04}. 
The concept of the plastic strain-induced PTs under high pressure that occur during plastic  
flow was introduced. In contrast to pressure- and stress-induced PTs that start 
 at the pre-existing defects, strain-induced PTs occur by nucleating at new defects that
are generated by plastic flow. The only defect that can lead to  such a strong effect is a dislocation pileup, which produces a strong concentrator of all stresses at its tip, proportional to the number of dislocations $N$ in a pileup; $N$ could be 10 and even 100. 
Then, the
local stresses may meet  the local PT criterion (determined by atomistic simulations in \cite{Levitasetal-Instab-17,Zarkevichetal-18}) and cause barrierless nucleation of the high-pressure phase
at the applied pressure much smaller than that under hydrostatic loading (\cite{Levitas-chapter-04}). 
Later, dislocation pileup-based nucleation mechanism was confirmed by nanoscale (\cite{Javanbakht-Levitas-PRB-16,Javanbakht-Levitas-JMS-18}) and scale-free (\cite{Levitas-etal-PRL-18,Esfahani-Levitas-AM-20}) phase-field approach, molecular dynamics (\cite{chen2019amorphization}), and concurrent atomistic-continuum approaches (\cite{peng2022atomistic,Peng-etal-CMS-23}) approaches, as well as in experiments (\cite{Yesudhasetal-NatCom-Si-24}); see also reviews \cite{Levitas-MT-19,Levitas-MT-23,Levitas-ProgMatSci-26}. 

Scaling up nanoscale results led to the microscale plastic strain-controlled kinetic equation for PT in \cite{Levitas-chapter-04}. Time is not a parameter in this equation; accumulative plastic strain $q$  acts as a time-like parameter. This kinetics was used in all macroscale modeling of the behavior of a sample in RDAC.  
 An analytical solution for initiation of strain-induced PT during the torsion of a sample under constant force by rigid anvils was analyzed in \cite{Levitas-chapter-04}.     
           FEM simulations of plastic flow in RDAC were initially performed in \cite{Levitas-Zarechnyy-PRB-RDAC-10,Feng-Zarechnyy-Levitas-JAP-13-2,Feng-Levitas-JAP-13,Feng-Levitas-JAP-16}  for   small elastic and transformational strains and Hooke's elasticity rule and 
 in \cite{Feng-Levitas-IJP-BN-RDAC-19} with a fully geometrically and physically nonlinear formulation and pressure-dependent yield strength.
 Combined experimental-analytical-FEM approaches were developed for compression in DAC
(\cite{Levitas-etal-NatCom-23,Dhar-Levitas-kinetics-24})  to 
determine  very heterogeneous  tensorial stress and plastic strain  fields in the sample, friction shear
stress, and volume fraction of phases by fitting the FEM solution to the measurable { experimental fields} and solving the inverse problem.
This led, in particular, to calibration and verification of the strain-controlled kinetic model for the $\alpha-\omega$ PT in Zr. 
   Various parametric studies were performed with variation of the friction conditions, geometric parameters of the sample and gasket,
 yield strengths of phases and gasket, and kinetic parameters to understand complex mechanical and 
transformational behavior of the sample, interpret and plan experiments.
 
 Most of these HPT and RDAC experiments and all computational studies were performed under slow quasi-static loading.
Many applications, like dynamic material synthesis, ball milling, shot peening, armor penetration, high-velocity friction and wear, shock propagation and mitigation (\cite{Lloyd-etal-ActaMat-22}), deep-focus earthquakes (\cite{green+burnley-1989,green-etal-Science-13,levitas2021resolving}), meteorite impact, etc., require understanding material behavior under high-strain-rate SPD and PT. 
HPT with metallic anvils was performed at up to 60 RPM and a strain rate of 20/s in \cite{Edalati-strain-rate-23}.
Dynamic HPT at up to 30,000 RPM with strain rates $>10^3/s$  was developed in \cite{Verleysen-20}; to mitigate significant heating, rotation angle increments were small ($<40^o$) and intermediate cooling was included.
As for quasi-static HPT, the tested sample could be studied postmortem only. 
Recently (\cite{Yesudhas-rDAC-arxiv-26}), the first high-strain-rate experiments in dynamic RDAC (dRDAC) with rough anvils were performed at up to 1,500 RPM and a strain rate of  2.3$\times 10^3/s$ on Fe-7\%Mn alloy.   Phase and microstructure evolution at the selected points of a sample have been recorded using in situ X-ray diffraction with a time resolution of 5 ms.  While important dynamic data
for microstructure evolution and new rules were determined, and some conceptual results for the bcc$\leftrightarrow$hcp  PT were obtained, 
no quantitative results on the effect of the strain rate on PT were gained. 
An in-situ experiment was already performed at 4,000 RPM, but has not been post-processed yet; 6,000 RPM and probably higher are possible with the current design.

For quasi-static experiments in RDAC and slow rotation experiments, we could collect big data by scanning the X-ray beam along the sample diameter after each compression and torsion increment, which could be used for calibration and verification of the material models (\cite{Levitas-etal-NatCom-23,Dhar-Levitas-kinetics-24}). For high strain rate experiments in dRDAC, real-time measurements can be done in a single material spot only, with scanning along the diameter before and after dynamic loading only. That is why the value of each dynamic experiment is much higher, which requires much more thoughtful planning and preliminary parametric modeling, {although} the dynamic  properties are still unknown.

The goal of the paper is to perform the first modeling,  simulations, and parametric studies of the deformational and transformational processes in the sample during high-speed torsion in dRDAC. We need to keep in mind that before and after high-speed twisting, quasi-static compression is applied. The following strategy is chosen. Since all deformational and transformational properties 
for the quasi-static model of coupled plastic straining and strain-induced PTs are known for the $\alpha-\omega$ PT in Zr only (\cite{Levitas-etal-NatCom-23,Dhar-Levitas-kinetics-24}), we will consider this material system as the basis. Then we include a generic viscoplastic multiplier $\dot{q}^n$ for the yield strength (see, e.g.,  \cite{Clayton-JMPS-24} for the coupled viscoplasticity and pressure-induced PTs) for each phase, and   
 solve viscoplastic problems in dRDAC without PT to understand the effect of the anvil rotation rate on the change in stress, plastic strain, and strain rate fields evolution and change in the geometry of the sample. Next, we keep the PT experimental kinetics for quasi-static loading and
 solve the same problems with the PT for different { anvil} rotation speeds. Then we conceptually justify, based on the dislocation pileup-induced nucleation model,  a linear relationship between the
 reduction in PT pressure due to plastic flow and the yield strength of the parent phase, and include the viscoplastic multiplier $\dot{q}^n$ for the yield strength. This results in the strain-rate dependence of the minimum pressure for the strain-induced PT, and allows us to examine the direct effect of viscoplasticity and rotation rate on the heterogeneous kinetics of strain-induced PTs in the sample.

 In all know methods of material testing at high strain rates, such as Kolsky/Hopkinson bars, plate, pressure-shear plate, or laser impacts, drop-weight impact,  etc.,  significant viscoplastic heating is involved. Due to the high thermal conductivity of diamonds, small sample thickness, and relatively large contact area, there is hope that the temperature rise will be minimal. By solving the thermoviscoplasticity problem,
 we indeed show that even for 8,000 RPM, the temperature increase {in the Zr sample} does not exceed  $13\; \mathrm{K} $. 
 
 The problem under study includes multiple nonlinearities due to finite elastic and transformational strains and large plastic strains, 
  third-order elasticity for Zr phases and fourth-order elasticity for cubic diamond, pressure, volume fraction of  $\omega$-Zr,  and strain-rate-dependent yield strength, and coupling between plastic flow and strain-induced PT kinetics.
 In addition, contact conditions between the sample and diamond include variable contact area and Coulomb sliding.
 All these create a significant {challenge to get a converged solution for the dRDAC problem}, and finding consistent tangent moduli (stiffness) is the crucial part of the algorithm.
 For the rate-independent plasticity, tangent moduli were derived directly from the rate form of the constitutive equations using the consistency condition in \cite{Feng-Levitas-IJP-BN-DAC-17,Feng-Levitas-IJP-BN-RDAC-19} and implemented in the FEM code Abaqus (\cite{abaqus2024}). 
 For viscoplasticity, this is impossible to do, which significantly complicates derivations; see, e.g.,  \cite{szabo1990tangent,ju1990consistent}  for small-strain viscoplasticity. 
 We will use two approaches to derive the tangent moduli for our model. First, we will use time integrated form of rate constitutive equations, generalizing the approach in   \cite{szabo1990tangent,ju1990consistent} for the finite strains and coupling with strain-induced PT. Second, more general,  consistent tangent moduli are derived from the time integrated system of all equations, generalizing the method suggested in \cite{simo1985consistent} for {\it rate-independent} plasticity, for our model. Both expressions give similar convergence, which allowed us to solve all problems we planned. 

The paper is organized as follows. In \Cref{sec:Material model}, the kinematic description for finite deformations is presented with required decompositions in kinematic quantities to include elastic, plastic and transformational components for a sample material. Equations for non-linear elasticity, viscoplasticity, and PT kinetics are then discussed for the sample, followed by the nonlinear elasticity rule for diamond. The simplest strain rate dependence of the kinetic equation is justified. The section is concluded with material properties used for the Zr sample undergoing $\alpha$ to $\omega$ PT and constants for the nonlinear elastic energy function used for diamond. Numerical implementation is discussed in \Cref{sec:Numerical implementation}, including the algorithm for solution of system of equations and derivation of the tangent stiffness expressions for a sample and consistent tangent stiffness for diamond. Finally, the FEM model with geometry, boundary and contact conditions, and mesh for dRDAC simulation is presented. The problem of viscoplastic and frictional heating of dRDAC is presented 
in \Cref{sec:Transient thermal analysis for dRDAC}.
Results for dRDAC simulations are presented for three cases: \\
(a) with phase transformation and  strain rate-independent kinetics,  \\
(b) with phase transformation and strain rate-dependent kinetics, and\\
(c) without phase transformation, and  \\are discussed in detail in  \Cref{sec:dRDAC simulation results} concerning the evolution of different fields for three anvil rotation rates of 10, 1,000, and 8,000 RPM. 
Temperature evolution due to viscoplastic and frictional heating is included in \Cref{subsec:Thermal simulation results}. 
Implications for the experimental studies are summarized in \Cref{subsec:Implications}.
All findings are summarized in \Cref{sec:Discussion} with conclusions and direction for future work.

The following conventions are used in the text. All vectors and tensors are represented by bold symbols. Contractions of second order tensors $\bs{A}=\{A_{ij}\}$ and $\bs{B}=\{B_{ij}\}$ over one and two indices are defined as $\bs{A}\cdot\bs{B}=\{A_{ij}B_{jk}\}$ and $\bs{A}:\bs{B}=A_{ij}B_{ji}$ respectively. Similarly, for 4th order tensors $\bs{A}=\{A_{ijkl}\}$ and second order tensor $\bs{B}$, we designate contractions over one and two indices as $\bs{A}\cdot\bs{B}=\{A_{ijkm}B_{ml}\}$ and $\bs{A}:\bs{B}=\{A_{ijkl}B_{lk}\}$ respectively. Tensor product of two second order tensors $\bs{A}$ and $\bs{B}$ is defined as $\bs{A}\otimes\bs{B}=\{A_{ij}B_{kl}\}$.   Subscripts $s$ and $a$ denote the symmetric and antisymmetric parts of the tensors.

\section{Material model}
\label{sec:Material model}
The mechanical portion of the model is adopted from \cite{feng2017coupled} with some elaboration. 
\subsection{Kinematics}
\label{subsec:Kinematics}

The motion of material is described by the position vector $\bs{r}=\bs{r}\vbr{\bs{r}_0,t}$ for any time $t$. Here, $\bs{r}_0$ and $\bs{r}$ are the position vectors of a material point in the reference $ {\Omega}_0$ and current $ {\Omega}$ configurations, respectively. Due to large elastic and inelastic deformations, we consider the multiplicative decomposition of the deformation gradient $\bs{F}$ into elastic $\bs{F}_e$ and symmetric  inelastic $\bs{U}_i$ contributions:
\begin{equation}
    \bs{F}=\bs{F}_e\cdot \bs{U}_i \,. 
    \label{eq:deformation_gradient}
\end{equation}
Tensor $\bs{U}_i$ locally  maps position vectors $\bs{r}_0$ from $ {\Omega}_0$ into
 intermediate stress-free configuration $\Omega_i$.  Excluding material rotations from $\bs{U}_i$ and including them in 
  $\bs{F}_e=\bs{R}_e\cdot\bs{U}_e=\bs{V}_e\cdot\bs{R}_e$, does not reduce generality of consideration but 
   helps satisfying  the invariance of the constitutive equations with respect to the superposition of rigid body rotations in $\Omega_i$.    
Here, $\bs{V}_e,\bs{U}_e$, and $\bs{R}_e$ are the elastic left stretch and right stretch tensors, and the orthogonal rotation tensor, respectively.
  \par
The Lagrangian and Eulerian elastic strains in the reference and current configurations are defined as
\begin{equation}
    \bs{E}_e=\frac{1}{2}\rbr{\bs{U}_e\cdot\bs{U}_e-\bs{I}}\, ; \quad \bs{B}_e=\frac{1}{2}\rbr{\bs{V}_e\cdot\bs{V}_e-\bs{I}} \,, \label{eq:strains}
\end{equation}
where $\bs{I}$ is the second-order identity tensor.
 The velocity gradient in the current configuration,  
\begin{equation}
    \bs{l}=\dot{\bs{F}}\cdot \bs{F}^{-1}=\bs{W}+\bs{d}\,,
    \label{eqn:velocity_gradient}
\end{equation}
 is decomposed into symmetric deformation rate $\bs{l}_s=\bs{d}$ and antisymmetric spin $\bs{l}_a=\bs{W}$, respectively. The deformation rate tensor $\bs{d}$ is decomposed into elastic and inelastic parts as follows (\cite{levitas1996large}):
\begin{equation}
    \bs{d}=\stackrel{\nabla}{\bs{B}}_e-2\rbr{\bs{d}\cdot\bs{B}_e}_s+\bs{V}_e\cdot\bs{D}_i\cdot\bs{V}_e \,,
    \label{eqn:deformation_rate_decomposition}
\end{equation}
where $\stackrel{\nabla}{\bs{B}}_e=\dot{\bs{B}_e}-2\rbr{\bs{W}\cdot\bs{B}_e}_s$ is the Jaumann objective time derivative of $\bs{B}_e$ and $\bs{D}_i=\bs{R}_e\cdot\rbr{\dot{\bs{U}}_i\cdot\bs{U}_i^{-1}}_s\cdot\bs{R}_e^T$ is the inelastic deformation rate tensor. Below, we will need expression for $\stackrel{\nabla}{\bs{B}}_e$. In its simplification, we 
will take into account that for isotropic materials, tensors $\bs{B}_e$, $\bs{V}_e$, $\bs{D}_i$, and also stress tensor $\bsig$ possess the same principal axes and can be
arbitrarily permuted in the product of these tensors, which can be proved in the principal axes.
Elaborating Eq. (\ref{eqn:deformation_rate_decomposition}), we obtain
\begin{align}
    &\bs{d}=\stackrel{\nabla}{\bs{B}}_e-2 \bs{B}_e \cdot \bs{d}+2\left(\bs{B}_e \cdot\bs{d}\right)_a+\bs{V}_e^2 \cdot \bs{D}_i \rightarrow \nn \\
    &\bs{d}+2 \bs{B}_e \cdot \bs{d}=\left(1+2 \bs{B}_e\right) \cdot \bs{d}=\bs{V}_e^2 \cdot \bs{d}=\stackrel{\nabla}{\bs{B}}_e+2\left(\bs{B}_e \cdot \bs{d}\right)_a+ \bs{V}_e^2 \cdot \bs{D}_i \rightarrow \nn \\
    &\stackrel{\nabla}{\bs{B}}_e=\bs{V}_e^2 \cdot\left(\bs{d}-\bs{D}_i\right)-2\left(\bs{B}_e \cdot \bs{d}\right)_a  \, . \label{eqn:Be_Obj_rate}
\end{align}
\par
 An additive decomposition of the inelastic deformation rate into  plastic $\bs{D}_p$ and transformation $\bs{D}_t$ portions is utilized
\begin{equation}
    \bs{D}_i  =\bs{D}_p+\bs{D}_{t}\qtex{where}  \bs{D}_t  =\rbr{\frac{1}{3}{\bar{\eps}}_{t0} \bs{I}+\bgam_t}\dot{c} \qtex{and} \bs{D}_p =\rbr{\dot{\eps}_{p0}\iden+\bgam} \; 
    \label{eqn:inelastic_deformation_rate}
\end{equation}
with further decomposition into volumetric, $\bar{\eps}_{t0}$ and $\bar{\eps}_{p0}$, and deviatoric, $\bgam_t$ and $\bgam$  parts. In the current paper, the transformational strains are considered to be purely volumetric, i.e., $\bgam_t=0$, and plasticity is considered to be incompressible, i.e., $\eps_{p0}=0$. 

\subsection{Material model for a sample}
\label{subsec:Material model for a sample}
\textit{Elasticity rule} 

The nonlinear  elasticity rule for an isotropic material for the Cauchy stress $\bsig$ has the form derived in \cite{feng2017coupled} using the local dissipation inequality consisting of the stress rate $\bsig:\bs{d}$ and the rate of change of elastic energy $J^{-1}\dot{\Psi}_s$ terms along with the decomposition of $\bs{d}$  as follows
\begin{equation}
    \bsig=J^{-1}\rbr{2\bs{B}_e+\iden}\cdot\frac{\pd\Psi_s\vbr{\bs{B}_e,c}}{\pd\bs{B}_e}=\bs{f}\rbr{\bs{B}_e, \bs{c}},
     \label{eqn:sample_elasticity_rule}
\end{equation}
where $\Psi_s$ is the Helmholtz free energy of the sample material per unit volume in $\Omega_i$ and $J=\det\bs{F}_e$ is the Jacobian determinant of the elastic deformation gradient $\bs{F}_e$, characterizing the elastic volumetric strain. The choice of the configuration  $\Omega_i$ as the reference one is related to the fact that in experiments, elasticity rules and energy are determined by loading-unloading between $\Omega_i$ and $\Omega$. 
\par 
Here, we use the third-order Murnaghan potential function (\cite{murnaghan1937finite}) 
\begin{equation}
\Psi_s\vbr{\bs{B}_e,c}=\frac{\lambda_e\vbr{c}+2G\vbr{c}}{2}I_1^2-2G\vbr{c} I_2+\vbr{\frac{l\vbr{c}+2m\vbr{c}}{3}I_1^3-2m\vbr{c}I_1 I_2+n_e\vbr{c}I_3} \; ,\label{eqn:sample_helmholtz_free_energy}
\end{equation}
where $I_1, I_2$, and $ I_3$ are the first, second, and third invariants of $\bs{B}_e$, respectively. The energy  $\Psi_s$ depends on the volume fraction of the high pressure phase $c$ via linear mixture rule for the second    ($\lambda_e$ and $G$)  and third ($l$, $m$, and $n_e$) order elastic constants, like for, e.g.,
\begin{equation}
    \lambda_e\vbr{c}=\lambda_{e1}\rbr{1-c}+\lambda_{e2} c \; .
     \label{eqn:linear_mixture_rule}
\end{equation} 

\textit{Viscoplasticity} 

The flow rule consists of a scalar part
\begin{align}
    \text{Viscoplastic deformation}\quad&\phi\vbr{\bsig,\dot{q},c}=\sqrt{\frac{3}{2}\bs{s}:\bs{s}} -\sigma_y\vbr{p,\dot{q},c}=0   \qtex{for }  \phi\vbr{\bsig,0,c}>0; 
    \nn \\
   \text{Elastic deformation}\quad&\dot{q}=0   \qtex{for }  \phi\vbr{\bsig,0,c} \leq 0 \; , \label{eqn:stress_qdot_relation} 
\end{align}
and collinearity between the deviatoric stress tensor $\bs{s}=\bsig-{1}/{3}\;\mathrm{tr}\rbr{\bsig}\iden$ and the plastic deformation rate  $\bgam$
\begin{equation}
    \bgam=\modulus{\bgam}\frac{\bs{s}}{\sqrt{\bs{s}:\bs{s}}}=\modulus{\bgam}\bs{n}=\sqrt{\frac{3}{2}}\dot{q}\;\bs{n} \; . \label{eqn:flow_rule}
\end{equation}
Here, $\sqrt{\frac{3}{2}\bs{s}:\bs{s}}$ is the von Mises stress, 
 $\bs{n}=\frac{\bs{s}}{\sqrt{\bs{s}:\bs{s}}}$ is the unit vector along $\bs{s} $ and normal to the flow surface in Eq. (\ref{eqn:stress_qdot_relation}) in the deviatoric stress space, and the accumulated plastic strain is defined as $\dot{q}=\sqrt{2/3\;\bs{\bgam}:\bs{\bgam}}$.
The yield strength $\sigma_y$ depends on pressure, volume fraction of phases (linear mixture rule), and the accumulated plastic strain rate as follows
\begin{align}
   & \sigma_y\vbr{p,\dot{q},c}= \sigma_{y1}\vbr{p,\dot{q}}\rbr{1-c}+\sigma_{y2}\vbr{p,\dot{q}}c \, , \label{eqn:yield_strength} \\
      &\sigma_{y1}\vbr{p,\dot{q}}=\rbr{\sigma_{y01}+b_{p1}p}R_{v1}\vbr{\dot{q}} \nn \; , \qquad
    \sigma_{y2}\vbr{p,\dot{q}}=\rbr{\sigma_{y02}+b_{p2}p}R_{v2}\vbr{\dot{q}} \nn \, .
\end{align}
Here, $\sigma_{y01}$ and $\sigma_{y02}$ are the yield strengths of the low- and high-pressure phases, respectively, at ambient conditions, and $b_{p1}$ and $b_{p2}$ are the linear pressure hardening coefficients. The viscoplastic effect is introduced by means of the yield ratios $R_{vi}$  of the yield strengths under dynamic conditions and quasi-static loading conditions  (see, e.g.,  \cite{Clayton-JMPS-24}), respectively: 
\begin{align}
     R_{vi}\vbr{\dot{q}}=\frac{\sig_{y}\vbr{p,c, \dot{q}} }{\sig_{y}\vbr{ p,c,0}  }= 
        \begin{cases}
            1 & \text { for } \dot{q}/\dot{q}_0<1 \\ 
            \left(\dot{q}/\dot{q}_0\right)^{n_i} & \text { for } \dot{q}/\dot{q}_0 \geqslant 1
        \end{cases}  \; , \label{eqn:Rv}
\end{align}
where $\dot{q}_0$ is the characteristic plastic strain rate for the transition from time-independent to time-dependent regimes. 
Note that we imposed an additional condition that for $\dot{q}/\dot{q}_0<1$, the rate-independent plasticity is strictly recovered.
This is very important for our problems, because compression stages are quasi-static. 

An important point in our model is that it is independent of plastic strain and its path, and is isotropic, despite the fact that SPD produces strong texture. It was first approximately justified in \cite{levitas1996large} for several dozens of materials (metals,
 alloys, rocks, ceramics, etc.) that, for monotonous  loadings and above some
critical value of plastic strain, the initially isotropic polycrystals
deform as perfectly plastic and isotropic materials with a strain-path
independent limiting surface of perfect plasticity.  Specifically for Zr, the validity of this statement was proved in 
\cite{Levitas-MRL-23} by describing radial pressure distributions averaged over the sample thickness with the current rate-independent model, and in much more detail in  \cite{Levitas-etal-NatCom-23,Dhar-Levitas-kinetics-24} by 
reproducing  radial distributions of elastic radial and azimuthal strains, sample thickness profile, and volume fraction of $\omega$-Zr
(utilizing kinetic Eq. (\ref{eqn:PT_kinetics-0})) before, during, and after the  $\alpha-\omega$ PT. Also, the perfectly plastic stage corresponds to steady and strain-path-independent crystallite size and dislocation density, measured in situ in \cite{Levitas-MRL-23}.  
Thus, the rate-independent portion of the
current model is very well justified. 
Good correspondence between FEM simulations for Re and W in  \cite{Feng-Levitas-Hemley-IJP-16,Levitas-Kamrani-W-19} and experimental  pressure distributions and sample thickness profiles from \cite{hemley-97,Li-etal-PNAS-17}  at megabar pressures
also supports our mechanical model. 
Saturation of the strain hardening is currently  
accepted in the SPD community  (\cite{edalati2022nanomaterials,Review-24,Review-ceramics-25,Edalati-Horita-16}); however,
path-independence and isotropy were not proven. These topics were recently reviewed in \cite{Levitas-steady-JMRT-25}.
\\\\
\textit{PT kinetics} 

The kinetic equation for plastic strain-induced PT was derived in \cite{Levitas-chapter-04} as follows:
\begin{align}
    \frac{d c}{d q} =k\beta\frac{\rbr{1-c}}{c+\rbr{1-c}\beta}\; \frac{p-p_{\eps}}{p_h-p_{\eps}}   \qquad \qtex{for} \quad   p>p_{\eps}; \qquad  \beta=\frac{\sigma_{y02}}{\sigma_{y01}} \; . 
    \label{eqn:PT_kinetics-0}
\end{align}
Here, $p_{\eps}$ and $p_h$ are the minimum pressures for the plastic strain-induced PT and for the pressure-induced PT, respectively, and $k$ is a kinetic parameter; for  $  p\leq p_{\eps}$, one has $ \frac{d c}{d q} =0$. The ratio of the yield strengths of phases  $\beta$ mimics the fact that plastic strain localizes in the phase with the smaller yield strength. 
 \Cref{eqn:PT_kinetics-0} was derived utilizing the nanoscale mechanism of plastic strain-induced nucleation at the tip of dislocation pileups that formed in a polycrystalline material during plastic flow. Accumulated plastic strain $q$ is considered as a time-like parameter governing the PT kinetics.   \Cref{eqn:PT_kinetics-0} describes well experiments on the $\alpha-\omega$ PT in Zr at the sample center in \cite{Pandey-Levitas-ActaMat-20} and reasonably well in the entire sample in \cite{Dhar-Levitas-kinetics-24}.
 It is slightly generalized in \cite{Dhar-Levitas-kinetics-24} for even better correspondence with experiments, but since we are
 interested in generic results here, we will use  Eq. (\ref{eqn:PT_kinetics-0}).
 Note that $\beta$ does not include pressure dependence of the yield strengths, which was shown to give a more accurate fit to experiments in \cite{Dhar-Levitas-kinetics-24}.
  \par
Since dislocation pileups generate both tensile and compressive stresses in different regions, they can promote both direct and reverse PTs. Hence,  there are generally two terms in the kinetic equation, one for direct and one for reverse PT (\cite{Levitas-chapter-04}). However,  we only keep the term for the  direct PT from $\alpha$-Zr to $\omega$-Zr, since the reverse PT is not observed for Zr even  at very low pressures (\cite{Pandey-Levitas-ActaMat-20}). 
\par
To approximately introduce the effect of the strain rate into the kinetic Eq. (\ref{eqn:PT_kinetics-0}), we will use the following simplest model.
It follows from the  nanoscale phase-field simulations (\cite{Javanbakht-Levitas-PRB-16,Javanbakht-Levitas-JMS-18}), molecular dynamics (\cite{chen2019amorphization}), and concurrent atomistic-continuum approaches (\cite{peng2022atomistic,Peng-etal-CMS-23}) that the dislocation pileup under high shear stresses is localized at the grain boundary or other obstacles.  This implies that one can use the stress field of a superdislocation, i.e.,  $\bsig_{sd} \sim \mu Nb/r$ in the thermodynamic treatment of nucleation in 
\cite{Levitas-chapter-04}. Here, $\mu$ is the shear modulus, $b$ is the magnitude of the Burgers vector, and $r$ is the
distance from the midpoint of a pileup. The number of dislocations $N$ equilibrated in a superdislocation, in the first approximation is proportional to the applied shear stress $\tau=\tau_y \sim \sigma_{y01}$ (see (\cite{peng2022atomistic,Peng-etal-CMS-23})), i.e., $\bsig_{sd}  \sim \mu  \sigma_{y01} b/r$.   We use the yield strength of the parent phase, where nucleation occurs, and neglect its pressure dependence for simplicity. According to the thermodynamic treatment of nucleation in 
\cite{Levitas-chapter-04}, transformation work of stress $\bsig_{sd}$ averaged over the nucleus is responsible for the reduction of the minimum PT pressure for the pressure-induced PT $p_h$ down to  the minimum pressure for the plastic strain-induced PT $p_{\eps}$, i.e., this reduction is proportional to $ \sigma_{y01}$. 
Thus, 
\begin{align}
    p_{\eps}^{st}& = p_h - a_{pt} \sigma_{y01}, 
      \label{eqn:p_eps_st-0}  
\end{align}
where $a_{pt}$ is the proportionality factor, and subscript $st$ means quasi-static experiment.  
Eq. (\ref{eqn:p_eps_st-0}) is in qualitative agreement with experiments. Thus, SPD of $\alpha$-Zr, increasing $\sigma_{y01}$, reduced $p_{\eps}^{st}$ by 1.1 GPa compared to the annealed material in \cite{Pandey-Levitas-ActaMat-20}. 
Experiments for PTs from olivine to spinel  (\cite{Linetal-olivine-GRL-25}) demonstrate that $p_{\eps}^{st}$ linearly decreases with increasing accumulated plastic strain, i.e., with an increase in $\sigma_{y01}$.
Also, Eq. (\ref{eqn:p_eps_st-0}) predicts that in the region of validity of
the Hall-Petch relationship, where the yield strength increases with the reduction of the grain (or particle) size, $p_{\eps}^{st}$ must reduce. In contrast, for smaller grain sizes, for which 
the inverse Hall-Petch relationship is valid, and  the yield strength reduces with the reduction of the grain (or particle) size, $p_{\eps}^{st}$ must increase. That is what was observed in experiments for Si-I to Si-II PT:  for micron Si-I particles, $p_{\eps}^{st}=2.6$ GPa; for 100 nm particles, $p_{\eps}^{st}=0.3$ GPa; and for 30 nm particles, $p_{\eps}^{st}=4.9$ GPa
  (\cite{Yesudhasetal-NatCom-Si-24}).

To introduce the rate dependence due to viscoplastic effects in the PT kinetics, we assume a similar linear relationship 
for $p_{\eps}^{dyn}$ under dynamic loading and rate-dependent yield strength with the same $a_{pt}$, i.e., 
\begin{align}
    p_{\eps}^{dyn}\vbr{\dot{q}} = p_h - a_{pt}\sigma_{y01}R_{v1}\vbr{\dot{q}}= 
     p_h - \rbr{p_h-p_{\eps}^{st}}R_{v1}\vbr{\dot{q}}\;, 
    \label{eqn:p_eps_dyn}
\end{align}
where the term $a_{pt}\sigma_{y01}$  was excluded using Eq. (\ref{eqn:p_eps_st-0}).
Hence, it follows  from Eq. (\ref{eqn:p_eps_dyn}) that the minimum pressure for the plastic strain-induced PT reduces with increasing the plastic strain rates. 
The strain-rate-dependent PT kinetics is then defined as 
\begin{align}
    &\frac{d c}{d q} =k\beta^{dyn}\vbr{\dot{q}}\frac{\rbr{1-c}}{c+\rbr{1-c}\beta^{dyn}\vbr{\dot{q}}}
    \frac{p-p_{\eps}^{dyn}\vbr{\dot{q}}}{p_h-p_{\eps}^{st}}=A\vbr{p,c,\dot{q}} \qtex{for}   p>p^{dyn}_{\eps}(\dot{q}) ; \nn\\
   &\beta^{dyn}\vbr{\dot{q}}=\frac{\sigma_{y02}R_{v2}\vbr{\dot{q}}}{\sigma_{y01}R_{v1}\vbr{\dot{q}}}  . 
  \label{eqn:PT_kinetics}
\end{align}
The dynamic PT pressure $p_{\eps}^{dyn}$ is introduced in the numerator only, because the term $p_h-p_{\eps}^{st}$ is often included in the constant $k$, e.g., when the PT does not occur under hydrostatic conditions and $p_h\rightarrow \infty$. 
Then, the strain rate affects the PT kinetics in the following ways:

(a) It reduces the PT nucleation pressure $p_{\eps}^{dyn}\vbr{\dot{q}}$.

(b) It accelerates the PT kinetics due to the factor $p-p_{\eps}^{dyn}\vbr{\dot{q}}>0$.

(c) Due to the term $\beta^{dyn}\vbr{\dot{q}}$, it accelerates the PT kinetics for $\frac{R_{v2}\vbr{\dot{q}}}{R_{v1}\vbr{\dot{q}}}>1$, decelerates for $\frac{R_{v2}\vbr{\dot{q}}}{R_{v1}\vbr{\dot{q}}}<1$, and does not change for $\frac{R_{v2}\vbr{\dot{q}}}{R_{v1}\vbr{\dot{q}}}=1$, i.e., for the same viscoplastic properties of both phases.

\subsection{Material model for diamond anvil}
\label{subsec:Material model for diamond anvil}
The elasticity rule for an anisotropic diamond anvil is defined as 
\begin{equation}
    \bsig=\frac{1}{J}\bs{F}_e\cdot\tilde{\bs{T}}\vbr{\bs{E}_e}\cdot \bs{F}_e^T \msemi  \tilde{\bs{T}}=\frac{\pd \Psi_d\vbr{\bs{E}_e}}{\pd \bs{E}} \; , \label{eqn:diamond_anvil_elasticity_rule}
\end{equation}
where $\tilde{\bs{T}}$ is the second Piola-Kirchhoff stress tensor and $\Psi_d\vbr{\bs{E}_e}$ is the 4th-order Murnaghan potential energy for diamond with cubic symmetry. The energy function is obtained from \cite{telichko2017diamond} as follows
\begin{align}
    \Psi\vbr{\bs{E}_e}  &=\Psi_{d\rbr{2}}\vbr{\bs{E}_e}+\Psi_{d\rbr{3}}\vbr{\bs{E}_e}+\Psi_{d\rbr{4}}\vbr{\bs{E}_e} \; , \label{eqn:diamond_anvil_potential_energy}\\
    \Psi_{d\rbr{2}}\vbr{\bs{E}_e}&=\frac{1}{2} c_{11}\rbr{\eta_1^2+\eta_2^2+\eta_3^2}+c_{12}\rbr{\eta_1 \eta_2+\eta_2 \eta_3+\eta_1 \eta_3}+\frac{1}{2} c_{44}\rbr{\eta_4^2+\eta_5^2+\eta_6^2}\nn \nn \\
    \Psi_{d\rbr{3}}\vbr{\bs{E}_e}&=  \frac{1}{6} c_{111}\rbr{\eta_1^3+\eta_2^3+\eta_3^3}+\frac{1}{2} c_{112}\left[\eta_1^2\rbr{\eta_2+\eta_3}+\eta_2^2\rbr{\eta_1+\eta_3}+\eta_3^2\rbr{\eta_1+\eta_2}\right]  \nn \\
    & +c_{123} \eta_1 \eta_2 \eta_3+c_{456} \eta_4 \eta_5 \eta_6+\frac{1}{2} c_{144}\rbr{\eta_1 \eta_4^2+\eta_2 \eta_5^2+\eta_3 \eta_6^2}  \nn \\
    & +\frac{1}{2} c_{155}\left[\eta_4^2\rbr{\eta_2+\eta_3}+\eta_5^2\rbr{\eta_1+\eta_3}+\eta_6^2\rbr{\eta_1+\eta_2}\right]  \nn \nn \\
    \Psi_{d\rbr{4}}\vbr{\bs{E}_e}&=  \frac{1}{24} c_{1111}\rbr{\eta_1^4+\eta_2^4+\eta_3^4}+\frac{1}{6} c_{1112}\left[\eta_1^3\rbr{\eta_2+\eta_3}+\eta_2^3\rbr{\eta_1+\eta_3}+\eta_3^3\rbr{\eta_1+\eta_2}\right] \nn \\
    & +\frac{1}{4} c_{1122}\rbr{\eta_1^2 \eta_2^2+\eta_2^2 \eta_3^2+\eta_1^2 \eta_3^2}+\frac{1}{4} c_{1144}\rbr{\eta_1^2 \eta_4^2+\eta_2^2 \eta_5^2+\eta_3^2 \eta_6^2}  \nn \\
    & +\frac{1}{2} c_{1123} \eta_1 \eta_2 \eta_3\rbr{\eta_1+\eta_2+\eta_3}+\frac{1}{4} c_{1155}\left[\eta_1^2\rbr{\eta_6^2+\eta_5^2}+\eta_2^2\rbr{\eta_6^2+\eta_4^2}\right.  \nn \\
    & \left.+\eta_3^2\rbr{\eta_5^2+\eta_4^2}\right]+\frac{1}{2} c_{1255}\sbr{\eta_1 \eta_2\rbr{\eta_4^2+\eta_5^2}+ \eta_3 \eta_2\rbr{\eta_6^2+\eta_5^2}+\eta_1 \eta_3\rbr{\eta_6^2+\eta_4^2}}  \nn \\
    & +\frac{1}{2} c_{1266}\rbr{\eta_1 \eta_2 \eta_6^2+\eta_2 \eta_3 \eta_4^2+\eta_1 \eta_3 \eta_5^2}+c_{1456}\eta_4\eta_5\eta_6 \rbr{\eta_1+\eta_2+\eta_3} \; . \nn \\
    & +\frac{1}{24} c_{4444}\rbr{\eta_4^4+\eta_5^4+\eta_6^4}+\frac{1}{4} c_{4455}\rbr{\eta_4^2 \eta_5^2+\eta_6^2 \eta_5^2+\eta_4^2 \eta_6^2} \nn
\end{align}
Here, $\eta_i$ are the elastic Lagrangian strains in Voigt notation defined as $\eta_1=E_{e 11}, \eta_2=E_{\mathrm{e} 22}, \eta_3=E_{\mathrm{e} 33}, \eta_4=2 E_{\mathrm{e} 23}, \eta_5=2 E_{\mathrm{e} 31}, \eta_6=2 E_{\mathrm{e} 12}$. Sample calculation for getting stress components is provided in \ref{eqn:dpsideta1}.

\subsection{Material properties}
\label{subsec:Material properties}
For the current simulation, we consider Zr sample which undergoes a phase transformation from $\alpha$-Zr to $\omega$-Zr due to viscoplastic strains under high pressure. 
\begin{table}[h!]
\centering
\caption{Elastic, viscoplastic and phase transformation properties for $\alpha$Zr and $\omega$Zr }
\begin{tabular}[t]{l|l|l}
\hline 
\multicolumn{1}{c|}{\textbf{Material Property}} 
& \multicolumn{1}{|c|}{\textbf{$\alpha$-Zr}} 
& \multicolumn{1}{|c}{\textbf{$\omega$-Zr}} 
\\ 
\hline Murnaghan constants 
& $\begin{aligned} 
    & \lambda_1=68.11 \;\mathrm{GPa} ;\\
    & G_1=36.13 \;\mathrm{GPa} ; \\
    & l_1=-147.01 \;\mathrm{GPa} ; \\
    & m_1=-122.75 \;\mathrm{GPa} ;\\
    & n_1=-100 \;\mathrm{GPa}
\end{aligned}$ 
& $\begin{aligned}
    & \lambda_2=72.33 \;\mathrm{GPa} ;\\
    & G_2=45.1 \; \mathrm{GPa} ; \\
    & l_2=-149.56 \;\mathrm{GPa} ; \\
    & m_2=-176.53 \;\mathrm{GPa} ;\\
    & n_2=-4 \;\mathrm{GPa}
\end{aligned}$ 
\\ 
\hline Yield strength parameters  
& $\begin{aligned} 
    & \sigma_{y p 01}=823.31 \;\mathrm{MPa} ;\\
    & b_{p 1}=0.19 ; \\
    & n_1=0.09
\end{aligned}$ 
& $\begin{aligned} 
    & \sigma_{y p 02}=1668.85 \;\mathrm{MPa} ;\\
    & b_{p 2}=0.083 ; \\
    & n_2=0.09
    \end{aligned}$ 
\\ 
\hline PT parameters  
& \multicolumn{2}{|l}{$p_{\varepsilon}^{st}=2.7 \;\mathrm{GPa} ; p_h=5.4 \;\mathrm{GPa} ; k=5.87$} \\
\hline
\end{tabular}
\end{table}
The Murnaghan constants and yield strength parameters for $\alpha-$Zr and $\omega-$Zr are collected from \cite{Levitas-etal-NatCom-23}. The third-order Murnaghan constants were found using pressure derivatives of bulk modulus and shear modulus at ambient conditions. Bulk modulus pressure derivatives were obtained from hydrostatic DAC experiments, and shear modulus pressure derivatives were obtained from \cite{liu2007elasticity,liu2008simultaneous}. The yield strength parameters were found experimentally using the peak broadening method. Static plastic strain-induced phase transformation pressure $p_\eps^{st}$ and PT kinetic coefficient $k$ were found using the coupled experimental-analytical approach in \cite{Levitas-etal-NatCom-23}. The hydrostatic PT pressure was found in \cite{Pandey-Levitas-ActaMat-20}. 
Since we are interested in generic viscoplastic response, generic parameters $n_1=n_2$ were accepted.
\par
The elastic constants in $\mathrm{GPa}$ for the diamond  potential energy function \cref{eqn:diamond_anvil_potential_energy} are obtained in GPa from \cite{telichko2017diamond}
\begin{equation}
\begin{aligned}
\text{2nd order:}\quad& c_{11}=1081.9,\, c_{12}=125.2,\, c_{44}=578.6 \,, \\
\text{3rd order:}\quad& c_{111}=-7611,\, c_{112}=-1637,\, c_{123}=604,\, c_{144}=-199,\, c_{166}=-2799, \\
    & c_{155}=-2799,\,  c_{456}=-1148\,, \\
\text{4th order:}\quad & c_{1111}=26687,\, c_{1112}=9459,\, c_{1122}=6074,\, c_{1123}=-425,\\
    & c_{1144}=-1385,\,c_{1155}=10741,\, c_{1255}=-264,\, c_{1266}=8192,\\
    &  c_{1456}=487,\,c_{4444}=11328,\, c_{4455}=528 . 
\end{aligned}\label{eqn:diamond_4thoMurnaghan_elastic_constants}
\end{equation}

\section{Numerical implementation}
\label{sec:Numerical implementation}
Simulations for dRDAC at different rotation rates of the anvil are performed with FEM in the commercial software Abaqus (\cite{abaqus2024}) using a user-defined material subroutine UMAT. UMAT requires updating of stress and tangent stiffness for the current increment to proceed with the simulation. The numerical algorithm for stress update, tangent stiffness, and the FEM model is discussed in this section. For the current formulation, we assume stresses due to inertia effects to be negligible and use a static general implicit solver.  

\subsection{Numerical algorithm for solution of system of equations for sample}
\label{subsec:Numerical algorithm for solution of system of equations for sample}
The converged solution from the previous increment at time $t$ is denoted by a superscript $\tn$, whereas variables without a superscript are assumed to be in the current increment $t+\Delta t$ unless specified as $\tdtnpone$ for clarity. This is true for all following algorithmic equations and derivations. At the beginning of the increment, the total deformation gradient $\bs{F}\tdtnpone$ resulting from the global equilibrium iteration is known (which still does not satisfy the constitutive equations) along with the converged values of deformation gradient $\bs{F}\tn$ and all required field variables such as stress $\bsig\tn$, volume fraction of $\omega$-Zr $c\tn$, etc. at time $t$. The aim is to calculate the stress in the current increment $\bsig\tdtnpone$ which satisfies the constitutive equations. These stresses are used to check for  global equilibrium convergence $\nabla\cdot\bsig=0$.\par
First, the trial elastic deformation gradient is calculated using the elastic predictor 
\begin{equation}
    \bs{F}_e^0=\bs{F}\tdtnpone\cdot\rbr{\bs{U}_i\tn}^{-1} .
\end{equation}
Utilizing the trial elastic deformation gradient, trial stress $\bsig^0$ is calculated using the elasticity rule \Cref{eqn:sample_elasticity_rule} and then the yield criterion \Cref{eqn:stress_qdot_relation} is checked. If $\phi\vbr{\bsig^0,0,\ct}<0$, then the material is in the elastic region and the stress is updated to $\bsig\tdtnpone=\bsig^0$. Since there is no plasticity, $c$ and $q$ do not change, i.e.,  $c\tdtnpone=c\tn$ and $\dot{q}\tdtnpone=0$. All other field variables can then be updated using the respective equations.
\par
If $\phi\vbr{\bsig^0,0,\ct}>0$, we need to solve the complete system of equations for the sample given by the deformation rate equation \Cref{eqn:deformation_rate_decomposition}, the elasticity rule \Cref{eqn:sample_elasticity_rule}, the yield condition along with the flow rule \Cref{eqn:stress_qdot_relation} and  \Cref{eqn:flow_rule}, and the PT kinetic equation \Cref{eqn:PT_kinetics}. These equations are time-integrated using the fully implicit Backward Euler's method and expressed in residual functional form to be solved by the Newton-Raphson method. Since we use Backward Euler's method, the equations and derivatives are all in the current increment $t+\Delta t$.  The solution variables are chosen as $\bs{z}\tdtnpone=\sbr{\bs{B}_e\tdtnpone,\bsig\tdtnpone,\dot{q}\tdtnpone,c\tdtnpone}$ or, equivalently, $\bs{z}=\sbr{\bs{B}_e,\bsig,\dot{q},c}$.
\par
For the chosen solution variables, we only need to integrate the objective rate of $\Betdt$ and $\dot{c}$ from \Cref{eqn:deformation_rate_decomposition} and \Cref{eqn:PT_kinetics}, respectively, in the current time increment. For finite-strain problems in Abaqus, the stress tensor has already been rotated to account for rigid body motion in the increment before UMAT is called, so that only the corotational part of the stress integration needs to be done in UMAT (\cite{abaqusdoc2024}). Hence, we do not need to consider spin terms for the objective rate of $\Betdt$. Time integration is carried out as 
\begin{align}
    &\stackrel{\nabla}{\bs{B}}_e\tdtnpone= \frac{\rbr{\bs{B}_e\tdtnpone-\Bet}}{\Delta t} \qtex{and}\dot{c}\tdtnpone=\frac{\rbr{c\tdtnpone-\ct}}{\Delta t} \;,\label{eqn:Be_c_TInt_BE} 
\end{align}
in respective equations. The time-integrated residual functions of the system of equations are as follows: 
\begin{equation}
    \begin{aligned}    
        \text{Kinematics}\quad & \stackrel{\nabla}{\bs{B}}_e-\bs{d}-2\rbr{\bs{d}\cdot\bs{B}_e}_s +\rbr{2\bs{B}_e+\iden}\cdot\bs{D}_i=0 \;\rightarrow \\ 
          \bs{g}_1\vbr{\Betdt,\bsigtdt,\qdottdt,\ctdt}&=\Betdt-\Bet-\defrtdt \Delta t-2 \Delta t\rbr{\defrtdt \cdot \Betdt}_s \\ 
        &+ \rbr{2 \Betdt+\iden}\cdot\rbr{\sqrt{\frac{3}{2}}\qdottdt\; \bs{n}\;\tdtnp  \Delta t+\frac{1}{3} \bar{\eps}_{t 0} \bs{I} \rbr{\ctdt-\ct}}=0  \; ,  \\
        \text{Elasticity rule} \quad  &\bs{g}_2\vbr{\bsigtdt,\Betdt, \ctdt}=\bsigtdt-J^{-1}\rbr{2 \Betdt+\bs{I}} \cdot\frac{\pd \Psi\vbr{\Betdt, \ctdt}}{\pd \Betdt}=0  \; ,  \\ 
        \text{Viscoplasticity  condition} \quad & g_3\vbr{\bsigtdt, \ctdt, \qdottdt}=\sqrt{\frac{3}{2} \bsigdevtdt: \bsigdevtdt}-\sig_y\vbr{p\tdtnp,\ctdt,\qdottdt}=0  \; ,  \\ 
        \text{PT kinetics} \quad  &  \dot{c}\tdtnp-\qdottdt k \beta^{dyn}\vbr{\qdottdt} \frac{(1-\ctdt)}{\ctdt+(1-\ctdt) \beta^{dyn}\vbr{\qdottdt}}\rbr{\frac{p\tdtnp-p_{\eps}^{dyn}\vbr{\qdottdt}}{p_h-p_{\eps}^{st}}}=0 \; \rightarrow  \\
         g_4\vbr{\bsigtdt, \ctdt, \qdottdt} =\rbr{\ctdt-\ct}&-\qdottdt k \beta^{dyn}\vbr{\qdottdt} \Delta t \frac{(1-\ctdt)}{\ctdt+(1-\ctdt) \beta^{dyn}\vbr{\qdottdt}}\rbr{\frac{p\tdtnp-p_{\eps}^{dyn} \vbr{\qdottdt}}{p_h-p_{\eps}^{st}}}=0   \; .
    \end{aligned}
    \label{eqn:sample_system_of_equations}
\end{equation}
Note that in above equations, all variables without superscripts are evaluated at the current time step $t+\Delta t$.
For iterations within a Newton-Raphson increment, $^{\rbr{k}}$ and $^{\rbr{k+1}}$ are used in superscript for the previous and current iteration respectively. If both increment and iteration are specified, then they are comma-separated in parentheses.\par
Since all variables in time $t$ are known from the previous converged increment, they are treated as constant, whereas all variables in $t+\Delta t$ are considered as variables.
Residual system of equations $\bs{g}\rbr{\bs{z}\tdtnp}=0$ are solved for the variables $\bs{z}$ using bounded Newton-Raphson technique ($\qdottdt \geq 0, \dot{c} \geq 0, \mathrm{det}\rbr{ \bs{F}_e\tdtnp}>0$):
\begin{equation}
\begin{gathered}
    \bs{z}^{\rbr{n+1,k+1}}=\bs{z}^{\rbr{n+1,k}}-\rbr{J_{N R}^{\rbr{n+1,k}}}^{-1}\bs{g}\vbr{\bs{z}^{\rbr{n+1,k}}} \\
    \qtex{with the Jacobian} J_{N R}^{\rbr{n+1,k}}=\frac{\pd \bs{g}\vbr{\bs{z}^{\rbr{n+1,k}}}}{\pd \bs{z}^{\rbr{n+1,k}}} \; .
\end{gathered} \label{eqn:Newton_Raphson}
\end{equation}
The derivatives of the residual functions $\bs{g}$ with respect to the solution variables $\bs{z}$ are calculated analytically in \ref{subsec:Sample system of equations derivatives for Jacobian}. Assembly and definition of matrices in \Cref{eqn:Newton_Raphson} are discussed in \ref{subsubsec:Consistent tangent evaluation}.

\subsection{Tangent stiffness for sample}
\label{subsec:Tangent stiffness for sample}
The consistent tangent stiffness required by Abaqus has the following form
\begin{equation}
    \bs{C} = \frac{1}{J} \frac{\pd \Delta\rbr{J \bsig}}{\pd \Delta \beps}\, ,
     \label{eqn:abaqus_consistent_tangent_stiffness}
\end{equation}
where $J \bsig$ is the Kirchhoff stress.
Note that the total strain $\beps$ here, and total viscoplastic strain $\beps_{vp}$ used below, are determined by the time integration of the corresponding  deformation rate 
\begin{equation}
    \dot{\beps}=\bs{d} \, ; \qquad     \dot{\beps}_{vp}=\bgam  \quad \rightarrow \quad
    \Delta \beps=\bs{d}\Delta t \qtex{and} \Delta \beps_{vp}=\bgam\Delta t. 
    \label{eqn:total_strain_rate}
\end{equation}
Strain $\beps_{vp}$ was first defined in \cite{levitas1996large} as  the non-holonomic plastic strain measure, necessary for generalization of Ilyushin's theory of elastoplastic processes for finite strains.

Using the Jacobi formula and some other simplifications, the consistent tangent stiffness can be expressed as
\begin{equation}
    \bs{C}\tdtnp = \bsigtdt \otimes \iden+\left.\frac{\pd \bsigtdt}{\pd \bepstdt} \right|_{\rbr{n+1}}\;,\label{eqn:consistent_tangent_stiffness_form}
\end{equation}
where $\bsig \otimes \iden$ is the geometric component and $\frac{\pd \bsigtdt}{\pd \bepstdt} $ is the material component of the tangent stiffness similar to the one in Eq. (4.5) from \cite{simo1985consistent}. For the stiffness matrix to be consistent, the material component needs to be derived based on the same integration scheme used to solve the system of equations for stresses and other solution variables. This is essential to preserve the quadratic rate of convergence of the iterative solution of the equilibrium equation (\cite{simo1985consistent}).
\par
For the elastic region, the consistent tangent stiffness is taken directly from \cite{feng2017coupled}
\begin{equation}
    \bs{C}\tdtnp = \bsigtdt \otimes \iden+\frac{\pd \bsigtdt\vbr{\Betdt,\ctdt}}{\pd \Betdt}\cdot \rbr{\bs{V}_e\tdtnp}^2 \,. \label{eqn:sample_elastic_consistent_tangent}
\end{equation}
In the current model for a viscoplastic material undergoing phase transformation, the accumulated plastic strain rate $\dot{q}$ and stress $\bsig$ are directly related through the flow rule \Cref{eqn:stress_qdot_relation,eqn:flow_rule}, 
i.e., stress--deformation rate relationships are used instead of the stress rate--deformation rate relation for the rate-independent material.
Hence, the same method as used in previous works (\cite{feng2017coupled}), where stress and $q$ were related using the consistency condition $d\phi=0$, cannot be used (\cite{ju1990consistent}). Tangent stiffness obtained from rate constitutive equations without time integration is termed as continuum tangent stiffness in \cite{ju1990consistent}; as discussed, it does not exist for viscoplasticity theories.
Two methods are described in subsequent sections to derive the material component of the tangent stiffness for the viscoplastic regime. 
\cite{szabo1990tangent,ju1990consistent}  used the time-integrated form of rate constitutive equations to derive the tangent stiffness for elastic-viscoplastic solids for small strains. In \cite{simo1985consistent}, consistent tangent stiffness is developed for {\it rate-independent} plasticity. In this paper, it was shown that to obtain a quadratic rate of convergence of the global equilibrium solution using the Newton-Raphson method, the consistent tangent stiffness needs to be derived utilizing the same integration scheme used to solve the system of equations for stresses and other solution variables. 
We first derive the  consistent tangent stiffness  using the time-integrated system of equations \Cref{eqn:sample_system_of_equations}, thus generalizing the method suggested in  \cite{simo1985consistent} for {\it  viscoplasticity} coupled to PT. An alternative approach used initially in this work to derive the tangent stiffness is based on a generalization of the approach  by \cite{szabo1990tangent} for large strains and coupling with PTs. This method uses an explicit relation between $\dot{q}$ and $\bsig$ obtained by applying some simplification in the incremental form of the rate constitutive equations for our model. Taylor's series approximation is then used for linearization of the integrated rate variables. 

\subsubsection{Consistent tangent stiffness}
\label{subsubsec:Consistent tangent stiffness}
For the viscoplastic region, the residual system of equations \Cref{eqn:sample_system_of_equations} needs to be expressed in terms of the total strain $\beps$ to derive the material component of the tangent stiffness. Hence, we substitute $\bs{d}=\rbr{\beps-\beps^{t}}/\Delta t$ in $\bs{g}_1$ expression to get
\begin{align}
    \bs{g}_1\vbr{\Betdt,\bsigtdt,\qdottdt,\ctdt,\bepstdt}&=\Betdt-\Bet-\rbr{\bepstdt-\bepst}-2 \rbr{\rbr{\bepstdt-\bepst} \cdot \Betdt}_s \nn \\ 
     & +\rbr{2 \Betdt+\iden}\rbr{\sqrt{\frac{3}{2}} \qdottdt \,\bs{n}\,\tdtnp\Delta t+\frac{1}{3} \bar{\eps}_{t 0} \bs{I} \rbr{\ctdt-\ct}}=0 \; . \label{eqn:g1_z-eps}
\end{align}
The deformation rate $\bs{d}$ is calculated by applying Backward Euler's method to \Cref{eqn:velocity_gradient} using the total deformation gradient $\bs{F}$ at time $t+\Delta t$ and $t$. \par
The residual system of equations can now be expressed as $\bs{g}\rbr{\bs{z}\tdtnp,\bepstdt}=0$.\par
To get the consistent tangent stiffness, we calculate the total derivative of the residual system of equations with respect to the total strain $\beps$ as follows
\begin{equation}
    d \bs{g}\vbr{\bs{z}\tdtnp, \bepstdt}=\frac{\pd \bs{g}\vbr{\bs{z}\tdtnp, \bepstdt}}{\pd \bs{z}\tdtnp} d \bs{z}\tdtnp+\frac{\pd \bs{g}\vbr{\bs{z}\tdtnp, \bepstdt}}{\pd \bepstdt} d \bepstdt=J_{N R} d \bs{z}\tdtnp+\frac{\pd \bs{g}\vbr{\bs{z}\tdtnp, \bepstdt}}{\pd \bepstdt} d \bepstdt=0\,.
\end{equation}
Note that all terms in the above equation are evaluated at the current time step. The Jacobian $J_{NR}$ is calculated using the same system of residual equations developed in \Cref{eqn:sample_system_of_equations} and solved using the Newton-Raphson method \Cref{eqn:Newton_Raphson} at the end of the converged iteration. Rearranging we have 
\begin{equation}
    \frac{d \bs{z}\tdtnp}{d \bepstdt}=\left.\frac{\pd \bs{z}\tdtnp}{\pd \bepstdt}\right|_{\rbr{n+1}}=-J_{N R}^{-1}{ }\rbr{\frac{\pd \bs{g}\vbr{\bs{z}\tdtnp, \bepstdt}}{\pd \bepstdt}} \; . \label{eqn:dz_deps}
\end{equation}
To extract the material component of the tangent stiffness from $\frac{\pd \bs{z}\tdtnp}{\pd \bepstdt}$ we use the projection matrix $\bs{P}$ as follows
\begin{equation}
    \bs{C}\tdtnp = \bsigtdt \otimes \iden+\left.\frac{\pd \bsigtdt}{\pd \bepstdt}\right|_{\rbr{n+1}}= \bsigtdt \otimes \iden+\bs{P}\left.\frac{\pd \bs{z}\tdtnp}{\pd \bepstdt}\right|_{\rbr{n+1}} \; \label{eqn:consistent_tangent_final} .
\end{equation}
The advantage of using this method is that we only need to calculate $\frac{\pd \bs{g}\vbr{\bs{z},\beps}}{\pd \beps}$, which is straightforward since $\bs{g}_1$ is the only residual function that depends on $\beps$. The Jacobian $J_{NR}$ can be calculated using the same derivatives like for the stress solution utilizing converged values of $\bs{z}$ (you can give an equation here). This simplifies the implementation considerably. 

\subsubsection{Alternative tangent stiffness}
\label{subsubsec:Alternative tangent stiffness}
Explicit relationship for $\dot{q}$ and stress $\bsig$ is obtained using simplification 
\begin{align}
    &n_{av}=\frac{n_1+n_2}{2} \; , \label{eqn:n_avg}
\end{align}
\begin{align}
     &\dot{q} = \rbr{ \frac{ \sqrt{\frac{3}{2}\bs{s}:\bs{s}}  } { \rbr{ (1-c)(\sig_{y01}+b_{p1}p) +c(\sig_{y02}+b_{p2}p)} } }^{1/n_{av}}=Q\vbr{\bsig,c}\; .  \label{eqn:stress_qdot_relation_simplified}
\end{align}
Note that the approximation of the hardening exponent will only affect the rate of convergence and not the accuracy of the solution obtained for global equilibrium.
The rate form of constitutive  Eq. (\ref{eqn:sample_elasticity_rule}) (\cite{feng2017coupled})  is
\begin{align}
    &\stackrel{\nabla}{\bsig} =\frac{\pd \bs{f}}{\pd \bs{B}_e}: \stackrel{\nabla}{\bs{B}}_e+\frac{\pd \bs{f}}{\pd c} \dot{\bs{c}}
    \, . \label{eqn:rate_constitutive}
\end{align}
The first term can be elaborated using Eq. (\ref{eqn:Be_Obj_rate}):
\begin{equation}
    \frac{\pd \bs{f}}{\pd \bs{B}_e}:\stackrel{\nabla}{\bs{B}}=\left(\frac{\pd \bs{f}}{\pd \bs{B}_e}\cdot\bs{V}_e^2\right):\left(\bs{d}-\bs{D}_i\right)-2\frac{\pd \bs{f}}{\pd \bs{B}_e}:\left(\bs{B}_e\cdot\bs{d}\right)_a=\bs{Y}:\left(\bs{d}-\bs{D}_i\right); \quad \bs{Y}=\frac{\pd \bs{f}}{\pd \bs{B}_e}\cdot\bs{V}_e^2,
    \label{eqn:stress_Obj_rate_Be_term}
\end{equation}
where symmetry of the tensor $\frac{\pd \bs{f}}{\pd \bs{B}_e}$ with respect to third and forth indices was used.  Using  \Cref{eqn:stress_Obj_rate_Be_term}, the deformation rate decomposition  \Cref{eqn:deformation_rate_decomposition}, and the PT kinetic  \Cref{eqn:PT_kinetics}, we finalize
\begin{align}
       &\stackrel{\nabla}{\bsig}= \bs{Y} : \rbr{\bs{d}- \rbr{\bgam+\frac{1}{3}\bar{\eps}_{t 0} \bs{I}A  \dot{q}} }+\frac{\pd \bs{f}}{\pd c} A \;\dot{q}\, . 
       \label{eqn:rate_constitutive_final}
\end{align}
Incremental form of \Cref{eqn:rate_constitutive_final} with allowing for Eq. (\ref{eqn:total_strain_rate}) is
\begin{align}
    &\Delta \bsig=\bs{Y}:  \rbr{\Delta \beps-\rbr{\Delta \beps_{vp}+\frac{1}{3} \bar{\beps}_{t 0} \bs{I} A \Delta q}}+\frac{\pd \bsig}{\pd c} A \Delta q \; . 
    \label{eqn:constitutive_incremental_form}  
\end{align}
\par
Since for geometrically nonlinear analysis, UMAT is performed  in the co-rotated frame, the objective stress rate can be replaced by the material stress rate, and  $\Delta \bsig=\stackrel{\nabla}{\bsig}\Delta t$.
Integration scheme for $\Delta q$ and $\Delta \beps_{vp}$  is 
\begin{align}
    &\Delta q=\Delta t\rbr{ (1-\alpha)\qdott + \alpha \qdottdt } \; , \label{eqn:qdot_time_integration}\\
    & \Delta \beps_{vp}=\Delta t\rbr{(1-\alpha) \dot{\beps}\tn_{vp}+\alpha \dot{\beps}\tdtnp_{vp}} \; , \label{eqn:gamma_time_integration}
\end{align}
where the parameter $\alpha$ controls the  implicitness of time integration. Substituting \Cref{eqn:qdot_time_integration,eqn:gamma_time_integration} in the incremental constitutive  \Cref{eqn:constitutive_incremental_form}, we have
\begin{align}
    \Delta \bsig =&\bs{Y}:  \sbr{\Delta \beps-\rbr{\Delta t\rbr{(1-\alpha) \dot{\beps}\tn_{vp}+\alpha \dot{\beps}_{vp}} + \frac{1}{3} \bar{\beps}_{t 0} \bs{I}  A \Delta t\rbr{(1-\alpha) \dot{q}\tn+\alpha \qdottdt}}} \nn \\ 
    &+\frac{\partial \bsigtdt}{\partial c} A \Delta t\left((1-\alpha) \qdott+\alpha \qdottdt\right) \; .
 \label{eqn:Delta_sig}
 \end{align}
\par
According to the flow rule Eqs. (\ref{eqn:stress_qdot_relation})-(\ref{eqn:yield_strength}), rates $\dot{\beps}_{vp}$ and $\dot{q}$ depend on $\bsig$ and $c$.
Using the first-order Taylor's series approximation about the current state ($t+\Delta t$), we have 
\begin{align}
    \text{} \quad  & \qdottdt = \qdott + \frac{\pd \dot{q}}{\pd\bsig}: \Delta\bsig+\frac{\pd \dot{q}}{\pd c} \Delta c \label{eqn:dot_q_Taylors_approx} \; , \\
     & \dot{\beps}_{vp}=\dot{\beps}\tn_{vp}+\frac{\pd \dot{\beps}_{vp}}{\pd \bsig}: \Delta \bsig+\frac{\pd \dot{\beps}_{vp}}{\pd c} \Delta c  =\dot{\beps}\tn_{vp} + \sqrt{\frac{3}{2}}\rbr{ \frac{\pd\dot{q}\, \bs{n} }{\pd \bsig}: \Delta \bsig+\frac{\pd \dot{q}\, \bs{n} }{ \pd c } \Delta c} \; . \label{eqn:gamma_Taylors_approx} 
\end{align}
Note that in \cite{szabo1990tangent}, the Taylor's series approximation is done about the previous state at time $t$ rather than the current state at $t+\Delta t$. We use Taylor's series centered at the current increment ($t+\Delta t$), since for the stress solution we solve an incremental nonlinear problem by fixing the previous increment converged variables. Hence, the derivatives in \Cref{eqn:dot_q_Taylors_approx,eqn:gamma_Taylors_approx} are in the current increment.

\par
Next, substituting Eqs. (\ref{eqn:dot_q_Taylors_approx}) and (\ref{eqn:gamma_Taylors_approx}) in \Cref{eqn:Delta_sig}, 
collecting $ \Delta \bsig$ terms, and resolving for $ \Delta \bsig$, one gets
\begin{align}
    &\Delta \bsig=\sbr{\bs{Y}^{-1}+\alpha \Delta t\rbr{\frac{\pd \dot{\beps}_{v p}}{\pd \bsig}+\frac{1}{3} \bar{\eps}_{t 0} \bs{I} A \frac{\pd \dot{q}}{\pd \bsig}-A \bs{Y}^{-1}: \frac{\pd \bsig}{\pd c}  \frac{\pd \dot{q}}{\pd \bsig}}}^{-1}: 
   \nn\\
& \quad\quad\quad\quad\left[\Delta \beps - \Delta t \rbr{ \dot{\beps}\tn_{v p}+\alpha \frac{\pd \dot{\beps}_{v p}}{\pd c} \Delta c }-\frac{1}{3} \bar{\eps}_{t 0} \bs{I} A \Delta t\rbr{\dot{q}\tn+\alpha\frac{\pd \dot{q}}{\pd c} \Delta c}
\right. \nn\\
& \quad\quad\quad\quad\left. +A \bs{Y}^{-1}: \frac{\pd \bsig}{\pd c} \Delta t\rbr{\dot{q}\tn+\alpha \frac{\pd \dot{q}}{\pd c} \Delta c}\right] \; .  \label{eqn:Delta_sig-1} 
\end{align}
Then the tangent stiffness is
\begin{equation}
     \bs{C} =  \bsig \otimes \iden+\frac{\pd \Delta \bsig}{\pd \Delta \beps}= \bsig \otimes \iden +\sbr{\bs{Y}^{-1}+ \alpha \Delta t\rbr{\frac{\pd \dot{\beps}_{v p}}{\pd \bsig}+\frac{1}{3} \bar{\eps}_{t 0} \bs{I} A \frac{\pd \dot{q}}{\pd \bsig}-A \bs{Y}^{-1}: \frac{\pd \bsig}{\pd c}  \frac{\pd \dot{q}}{\pd \bsig}}}^{-1} \; . 
     \label{eqn:alternate_tangent_stiffness}
\end{equation}
Numerical implementation and derivatives are provided in \ref{subsec:Numerical implementation for alternateive sample tangent stiffness} \par
In the above derivation, we use the simplification $n=\frac{n_1+n_2}{2}$ and  integration for $\dot{q}$ and $\Delta \dot{\beps}_{vp}$ instead of $\stackrel{\nabla}{\bs{B}}_e$ and $\dot{c}$ as we do in the system of equations solution for stresses \Cref{eqn:sample_system_of_equations}. Although this method is not consistent with the system of equations used for stress solution, it gives good convergence for the global equilibrium solution similar to the consistent tangent stiffness \Cref{eqn:consistent_tangent_final}. Also, it is important to note that tangent stiffness only affects the rate of convergence of the global equilibrium solution and not the accuracy of the solution.

\subsection{Consistent tangent stiffness for diamond anvil}
\label{subsec:Consistent tangent stiffness for diamond anvil}
The consistent tangent stiffness for the anvil uses the elasticity rule defined using the Lagrangian elastic strain $\bs{E}_e$  (\cite{lubarda2001elastoplasticity})
\begin{equation}
    \bs{C}=J^{-1}(\bs{L}+2 \bs{K}) \;, \label{eqn:anvil_consistent_tangent_stiffness}
\end{equation}
\begin{equation}
    \bs{L}=\rbr{\bs{F}_e \cdot \bs{F}_e \cdot \frac{\pd^2 \Psi_d\vbr{\bs{E}_e}}{\pd \bs{E}_e \pd \bs{E}_e} \cdot \bs{F}^T_e \cdot \bs{F}^T_e} ; \quad K_{i j k l}=\frac{1}{4}\rbr{T_{i k} \delta_{j l}+T_{j k} \delta_{i l}+T_{i l} \delta_{j k}+T_{j l} \delta_{i k}} \; .
\end{equation}
Examples of second derivatives for $\Psi_d\vbr{\bs{E}_e}$ with respect to Lagrangian elastic strains are provided in \ref{subsec:Diamond energy derivative example}.

\subsection{Geometry, mesh, and boundary conditions for dRDAC simulation}
\label{subsec:Geometry mesh and boundary conditions for dRDAC simulation}
\begin{figure}[h!]
    \centering
    \includegraphics[width=15cm,trim={0cm 0.0cm 0cm 1.0cm},clip]{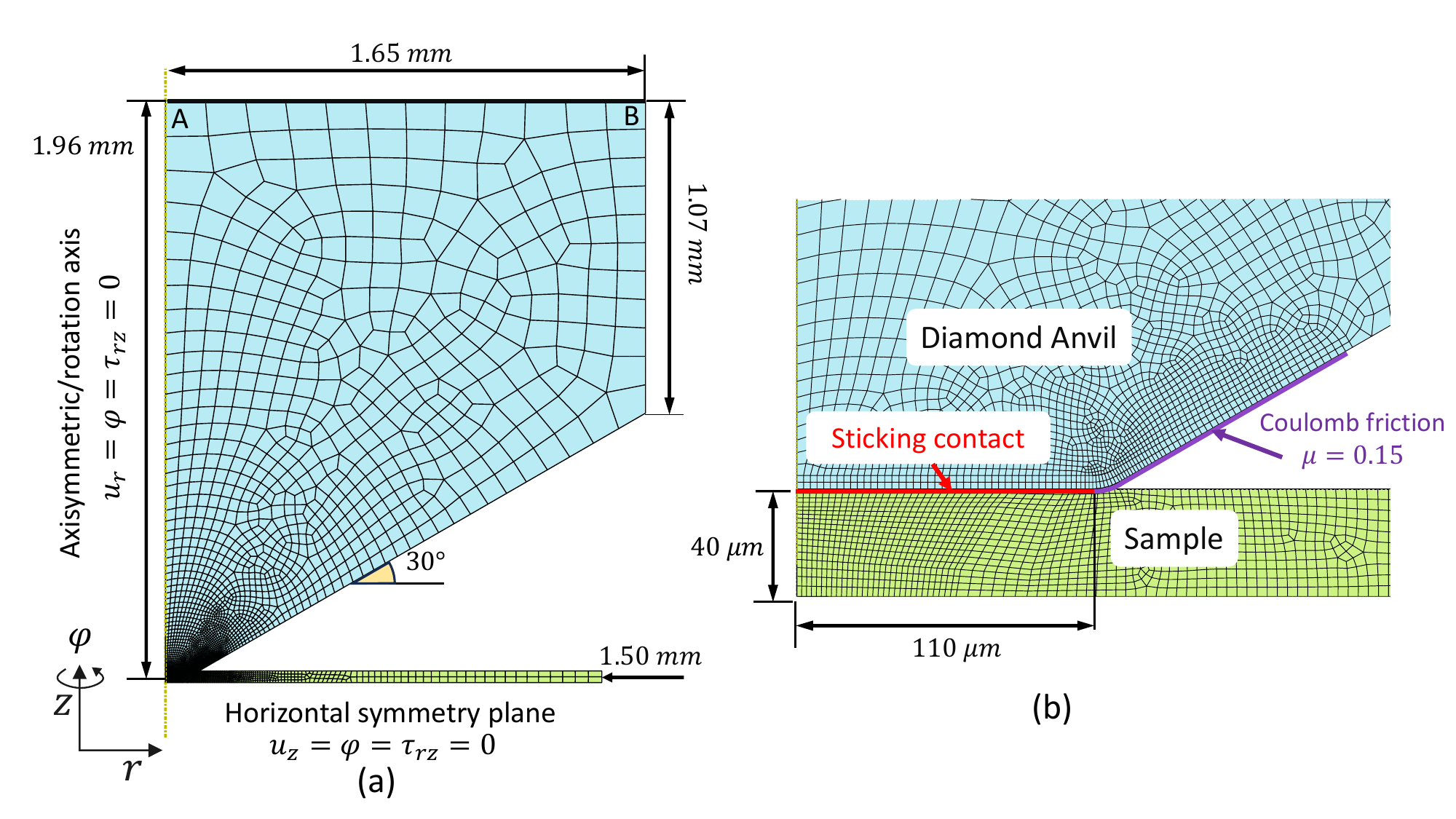}
    \caption{(a) Quarter of a sample-anvil assembly with boundary conditions. (b) Magnified region near the anvil-sample contact region with Contact conditions for rough anvils. 
    }
    \label{fig:geom_mesh_BC}
\end{figure}

To reduce the number of nodes by a factor of 2, we consider half of a sample above the symmetry plane. An axisymmetric meshed quarter sample and anvil assembly is shown in \Cref{fig:geom_mesh_BC}. Note that for dRDAC, the lateral
surface is indeed conical, in contrast to multifaceted lateral surfaces for DAC and RDAC.
\subsubsection{Contact conditions for rough anvil}
\label{subsubsec:Contact conditions for rough anvil}
Since we model rough anvils, we keep a no-slip condition for the culet sample contact as indicated in \Cref{fig:geom_mesh_BC} (b). For the inclined portion of the anvil, an isotropic Coulomb friction model is used with friction coefficient $\mu=0.15$.

\begin{align}
 \bs{v}_{s}=  \frac{| \bs{v}_{s}|}{| \bs{\tau}_c|}  \bs{\tau}_c \quad  \rm{for} \quad  | \bs{\tau}_c|=\mu \sigma_ n;  \quad | \bs{\tau}_c| = \sqrt{{\tau}_{cr}^2+{\tau}_{c \theta}^2};
 \label{eqn:frictional_rule}\\
 \bs{v}_{s}= 0 \quad  \rm{for} \quad  | \bs{\tau}_c|<\mu \sigma_ n, 
\nonumber
\end{align}
where $\bs{v}_{s}$ is the slip velocity, $\bs{\tau}_c$ is the resultant contact shear stress, ${\tau}_{cr}$ and ${\tau}_{c \theta}$ are its radial and circumferential components, and $\sigma_n$ is the stress normal to the contact surface.

\subsubsection{Loads and boundary conditions}
\label{subsubsec:Loads and boundary conditions}

For the first loading step, the sample is compressed by applying a vertical displacement $u_z=25\%$ of half the initial sample thickness to the surface $AB$, i.e., 10 $\mu m$, which resulted in a reduction of the sample thickness from 80 to 62 $\mu m$
and deformation of both diamonds by 2 $\mu m$. The time for compression is kept long enough such that viscoplastic effects are negligible in  the entire specimen (i.e., $\dot{q}<1$). Practically, in experiments, force is applied to the surface $AB$ of the anvil. However, since the sample is far away from the surface $AB$, results with increasing displacements and force are practically the same, but the displacement boundary condition has better convergence. Once compression is complete, uniform normal stress is applied on the face $AB$ the same  as the total force  at the end of compression and the vertical displacement boundary condition is removed. This leads to redistribution of stresses close to  surface $AB$ but does not affect stresses close to and in the sample. Then torsion is applied with the desired rotation rate of an anvil. In the current study, simulations are performed for three rotation rates $5,500$ and $4,000\; \mathrm{RPM}$ for a total rotation angle of $0.6\;\mathrm{rad}\approx 34^\circ$ of the anvil with respect to a symmetry plane. In the experiment, one of the anvils is fixed, and  another rotates with respect to it. 
Since the symmetry plane implies that the lower anvil rotates with the same speed but in the opposite direction, 
actual rotation speed and angle of one anvil with respect to another are doubled. Therefore, we will report results for experimentally meaningful relative rotation of anvils, i.e.,   for three rotation rates $10,\, 1,000$, and $8,000\; \mathrm{RPM}$ for a total rotation angle of $\varphi=1.2\;\mathrm{rad}\approx 68^\circ$.
Such a rotation angle is sufficient to cause almost complete PT in the entire sample. For a much larger angle,  excessive distortion of the sample contact elements is observed in the contact region near the stick-to-slip transition, {which cause convergence problems}.

\subsubsection{Meshing and element selection}
\label{subsubsec:Meshing and element selection}

A combination of linear and quadratic axisymmetric elements with twist is used in the anvil and sample mesh. These elements have three degrees of freedom $r,z$, and $\theta$ indicated in \Cref{fig:geom_mesh_BC}.
 The sample below the culet region undergoing large deformation uses 8-node serendipity quadratic elements with reduced integration (CGAX8R) with a structured mesh. The partitioning for the structured mesh is done such that the elements maintain a good aspect ratio even after deformation of the sample due to compression and shear. The remaining sample uses linear elements with reduced integration (CGAX4R) since there is relatively low deformation and gradients in solution fields. Using quadratic elements with reduced integration has several advantages over linear elements with reduced and full integration and some advantages over quadratic elements with full integration. Linear elements with full integration have a shear locking problem due to artificial shears when subjected to bending loads. Hence, for complex loading such as in our case, linear elements with reduced integration are preferred. These elements do not have a shear locking problem, but they do not offer any resistance to bending loads. Hence, when using this mesh, high refinement is required to handle complex loading. Even with a refined mesh, however, there is a possibility of hourglass modes which can propagate easily through the mesh. In the current simulations, linear elements showed good convergence for compression but very poor convergence for torsion due to distortion of elements. Quadratic elements with full integration showed much better convergence in torsion compared to linear elements. However, spikes were observed in pressure contours of the sample. Volumetric or shear locking was suspected to cause this problem. To verify this, 8-node full integration hybrid elements were used, but with no improvements in the pressure contours, indicating that volumetric locking was not the problem. When quadratic elements with reduced integration were used, smooth pressure contours were obtained. This indicated that under complex loading, quadratic elements with full integration show shear locking behavior, which is not present when reduced integration is used. Using reduced integration showed zero-energy modes near the stick-slip transition region near the culet end where the loading is even more complex along with larger deformation; however, these energy modes do not propagate through the mesh and hence affect the accuracy of the solution in the localized region only. Also, the computational cost is lower for reduced integration compared to full integration.\par

 In the anvil, quadratic elements CGAX8R are used for the anvil contact region. This helps in capturing the gradients in the contact stresses. The remaining anvil uses linear elements CGAX4R since there are low gradients in solution fields. \par 

\section{Transient thermal analysis for dRDAC}
\label{sec:Transient thermal analysis for dRDAC}
Due to high strain rates  in dRDAC, it becomes important to consider the effects of heating due to viscoplastic deformations in the sample and frictional heating due to relative sliding between sample and anvil contact surfaces. The heat rate due to viscoplastic deformation is given by
\begin{align}
   &{Q}_p=\eta_p \sig_y \dot{q} \,,
   \label{eqn:plastic_heat_rate} 
\end{align}
where  the factor $\eta_p=0.9$ takes into account that not the entire stress power dissipates into heat, and the portion $1-\eta_p=0.1$ of the stress power accumulates in a material as the energy of different defects. The frictional heat rate due to slip at the sample-anvil interface on the inclined anvil face is calculated as
\begin{align}
   {Q}_f= \bs{\tau}_c\cdot \bs{v}_{s}= |\bs{\tau}_c|| \bs{v}_{s}|   \quad  {\rm for} \quad  | \bs{\tau}_c|=\mu \sigma_ n; 
\qquad       {Q}_f=0 \quad  {\rm for} \quad  | \bs{\tau}_c|<\mu \sigma_ n    \,, 
   \label{eqn:frictional_heat_rate}
\end{align}
where Eq. (\ref{eqn:frictional_rule}) was used. 
\par
\begin{figure}[h]
   \centering
   \includegraphics[width=7cm,trim={0cm 0cm 0cm 0cm},clip]{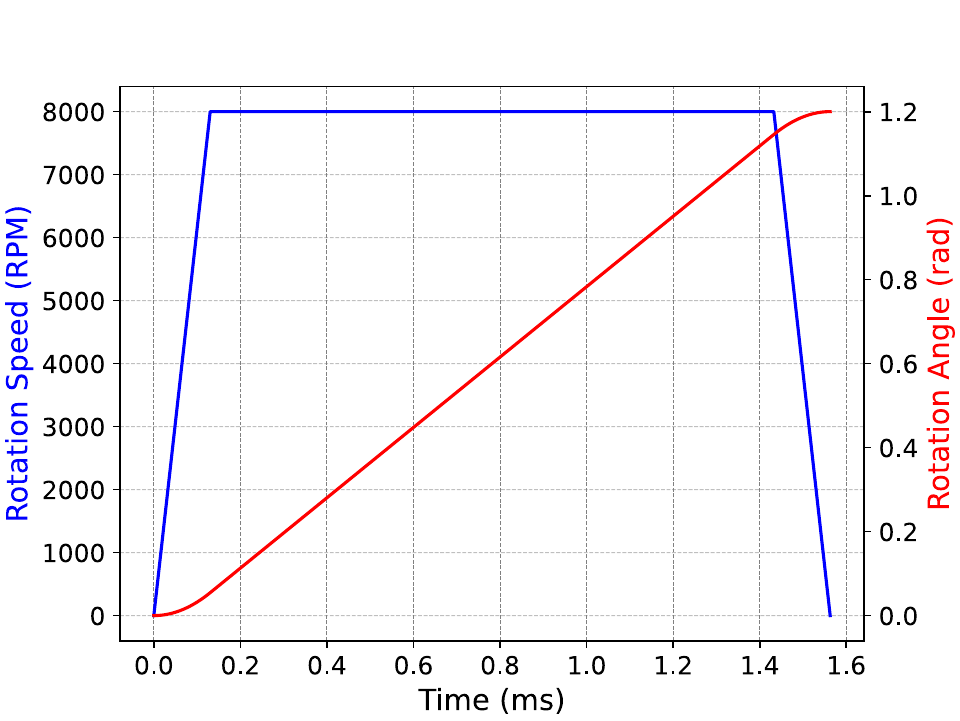}
   \caption{Rotation speed and angle of anvil vs time}
   \label{fig:rotation_speed_angle}
\end{figure}

Since simplified estimates showed a small temperature increase, the thermal dependence of all properties is neglected, and mechanical and thermal problems are uncoupled. To obtain an upper bound for the temperature,   we performed a thermal simulation for the final  deformed geometry obtained at the end of the torsion step, where strain rates are maximum due to the smallest thickness. All field and contact variables required for calculation of respective heats are stored at the end of the torsion step and used for the thermal analysis of the deformed sample anvil assembly. A trapezoidal variation for $Q_p$ and $Q_f$, like  in \Cref{fig:rotation_speed_angle} for an 8,000 RPM anvil rotation speed, similar to that  applied in experiments in \cite{Yesudhas-rDAC-arxiv-26}, is used to include acceleration and deceleration stages. Ramp-up and ramp-down times are kept at $10\%$ of the maximum rotation rate time. The total simulation time is kept much higher than the actual loading time of $50 \; \mathrm{ms}$ to observe temperature decay after heating due to dynamic torsional loading ceases.

\begin{figure}[h!]
   \centering
   \includegraphics[width=15cm,trim={0cm 0cm 0cm 0cm},clip]{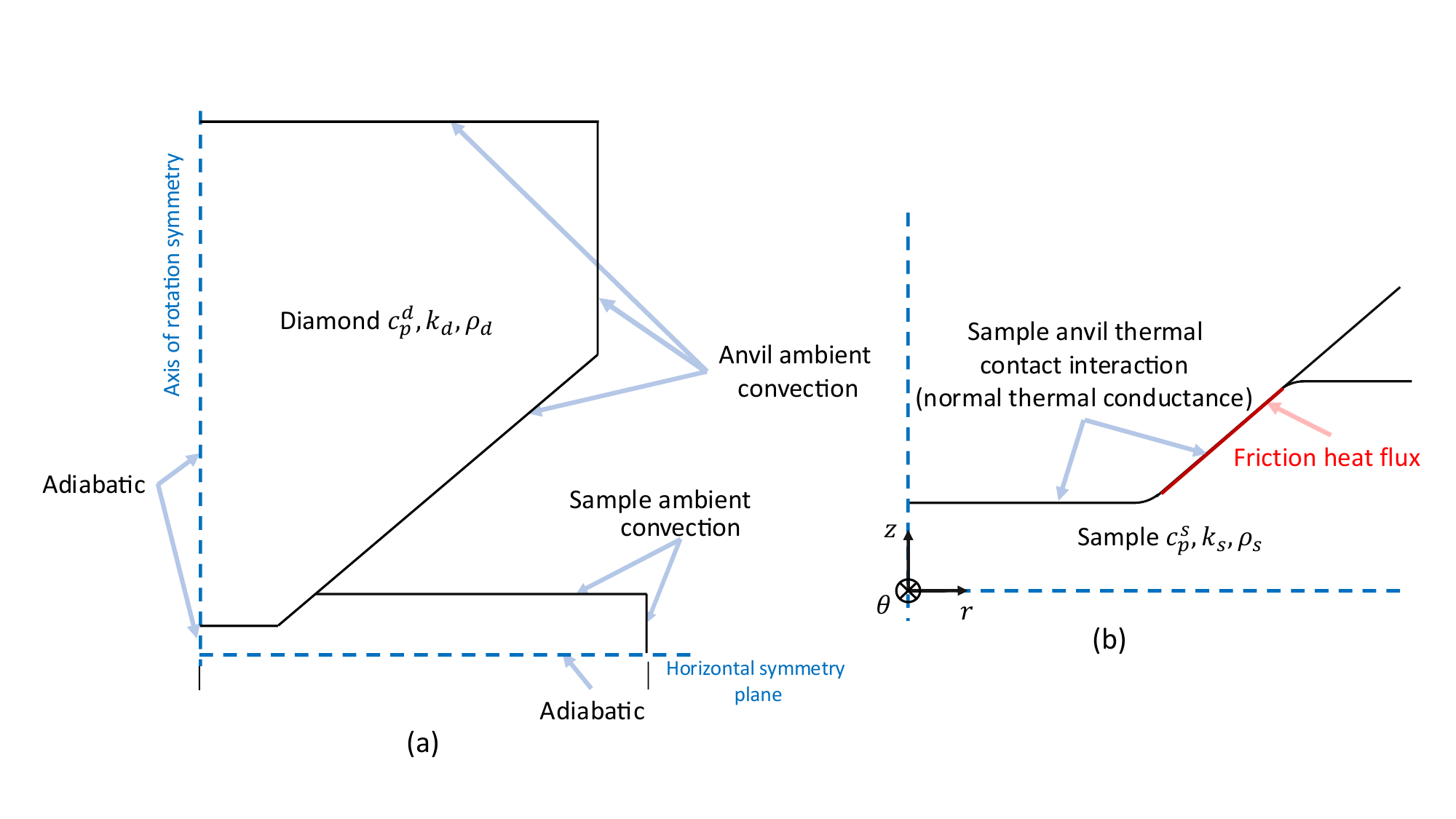}
   \caption{Thermal boundary conditions of the deformed quarter sample at the end of torsion and anvil assembly for axisymmetric transient thermal simulation for (a) the entire system and (b) the sample-anvil contact region.}
   \label{fig:thermal_BC}
\end{figure}

The transient heat conduction equation for the sample and anvil is as follows
\begin{align}
   &\frac{\partial T}{\partial t}=\frac{k}{\rho c_p} \nabla^2 T+\frac{{Q}}{\rho c_p},
   \label{eqn:heat_conduction}
\end{align}
where $T$ is the temperature, $t$ is time, $k$ is thermal conductivity, $\rho$ is mass density, and $c_p$ is specific heat capacity at constant pressure. For the sample, the heat source term has $Q= Q_p$, whereas for the anvil, $Q= 0$. The friction heat rate $Q_f$ is applied as a heat flux boundary condition at the sample-anvil contact interface (\Cref{fig:thermal_BC} (b)). 

The thermal boundary conditions applied to the deformed sample anvil assembly at the end of the torsion step are shown in \Cref{fig:thermal_BC}.  
After completion of the torsion step, the anvil is held fixed for all viscoplastic effects to decay and to decouple mechanical effects at the beginning of the thermal step. In the thermal step, plastic heat and frictional heat are applied to the deformed geometry by updating the respective thermal variables in the UMAT and FRIC subroutines, respectively.
Due to symmetry, there is no heat flow through the symmetry axis and the horizontal symmetry plane, resulting in the adiabatic boundary condition. The normal thermal conductance value is provided for the sample and anvil contact interface. For all surfaces exposed to ambient air, the convective heat transfer coefficient is provided.\par

Thermal properties at ambient conditions used for the $\alpha$-Zr sample, diamond anvil, and interfaces are presented in \Cref{table:thermal_properties}. The thermal conductivity of the anvil is  assumed to be isotropic. 
\begin{table}[h!]
\centering
\caption{Properties for thermal simulation.}
\label{table:thermal_properties}
\begin{tabular}{lll}
\hline
                            & \textbf{Sample, $\bs{\alpha} $-Zr}               & \textbf{Anvil, diamond} \\
\hline
Thermal conductivity        &  $2.27\times10^{-2}\; \mathrm{W\,mm^{-1}}\;  $   & $2.0 \;\mathrm{W\;mm^{-1}\,K^{-1}}$  \\
                            & (\cite{ho1972thermal})                           &(cite{anthony1990thermal})   \\
Mass density \newline       &  $6.52 \times10^{-6}\; \mathrm{kg\;mm^{-3}}$                             & $3.515 \times10^{-6}\;  \mathrm{kg\;mm^{-3}}$  \\
(\cite{Swanson1953NBS539})  & & \\
Specific heat               &   $ 276.137\; \mathrm{J\;kg^{-1}\,K^{-1}}$  \;   &   $509.3\; \mathrm{kg^{-1}\,K^{-1}}$\;     \\
                            & (\cite{Chase1998JANAF})                          &(\cite{victor1962heat}) \\
\hline
\multicolumn{3}{c}{\textbf{Interface thermal properties}}            \\
\hline
\multicolumn{2}{l}{Convection coefficient}                   &  $ 10^{-5} \;\mathrm{W\;mm^{-2}\,K^{-1}}$     \\
\multicolumn{2}{l}{Zr-dimaond interface contact conductance }&   $100-200 \; \mathrm{W\;mm^{-2}\,K^{-1}}$    \\
\multicolumn{2}{l}{(\cite{hohensee2015thermal})}             &     \\
\hline    
\end{tabular}
\end{table}

The interface contact conductance for the Zr-diamond contact is estimated based on the similarity of the phonon cutoff frequencies and Debye temperatures of Zr and Pt. We note that reference \cite{hohensee2015thermal} uses the time-domain thermoreflectance  technique for measuring contact conductance between diamond and Pb, Au, Pd, Pt, and Al. The contact conductance is shown to have a strong dependence on the Debye temperature or the phonon cutoff frequency, which is very similar for Pt  ($\approx 245\; \mathrm{K} $ and $\approx 5.0\; \mathrm{THz} $) and Zr ($\approx 270\; \mathrm{K} $ and $\approx 5.6\; \mathrm{THz}$ (\cite{weck2015mechanical})). A higher Debye temperature indicates higher contact conductance. Since the contact conductance measured for Pt is $\approx155\;\mathrm{W\;mm^{-2}\,K^{-1}}$, the Zr-diamond interface is estimated to be in the range $170-200\; \mathrm{W\;mm^{-2}\,K^{-1}}$. For the presented simulation results, we used $200\; \mathrm{W\;mm^{-2}\,K^{-1}}$; the reduction of contact conductance to $100\; \mathrm{W\;mm^{-2}\,K^{-1}}$ resulted in $\approx 1\%$ reduction in maximum temperature in the sample.

\section{dRDAC simulation results}
\label{sec:dRDAC simulation results}
Simulations are performed for a Zr sample undergoing an $\alpha$ to $\omega$ phase transformation at three rotation rates: 10 RPM, 1000 RPM, and 8,000 RPM. 
Both rate-dependent and rate-independent PT kinetics cases are studied in \Cref{subsec:Rate independent PT kinetics} and \Cref{subsec:Rate dependent PT kinetics}, respectively. Rate-independent PT kinetic simulations allow us to study the effects of viscoplasticity alone and serve as a benchmark for comparison with rate dependent cases.
\par
Contour plots of different solution fields for six  torsion steps are presented, and their evolution, important features, and relationships are discussed in this section. All contour plots are presented for a quarter sample from $r=0$ (symmetry  axis) to $r=100\; \mathrm{\mu m}$ (called sample periphery) in the deformed configuration. Radial profile plots are constructed from the solution fields by averaging over the thickness of a sample, also  in the deformed configuration. The averaging is performed for all data points along a path crossing the thickness of the sample at a given radial location. Results for $\varphi=0$ show fields at the end of compression.

\subsection {Rate-independent PT kinetics}
\label{subsec:Rate independent PT kinetics}
The rate-independent PT kinetics \Cref{eqn:PT_kinetics-0} is used in this subsection.
\begin{figure}[h!]
   \centering
   \includegraphics[width=16cm,trim={0cm 0cm 0cm 0cm},clip]{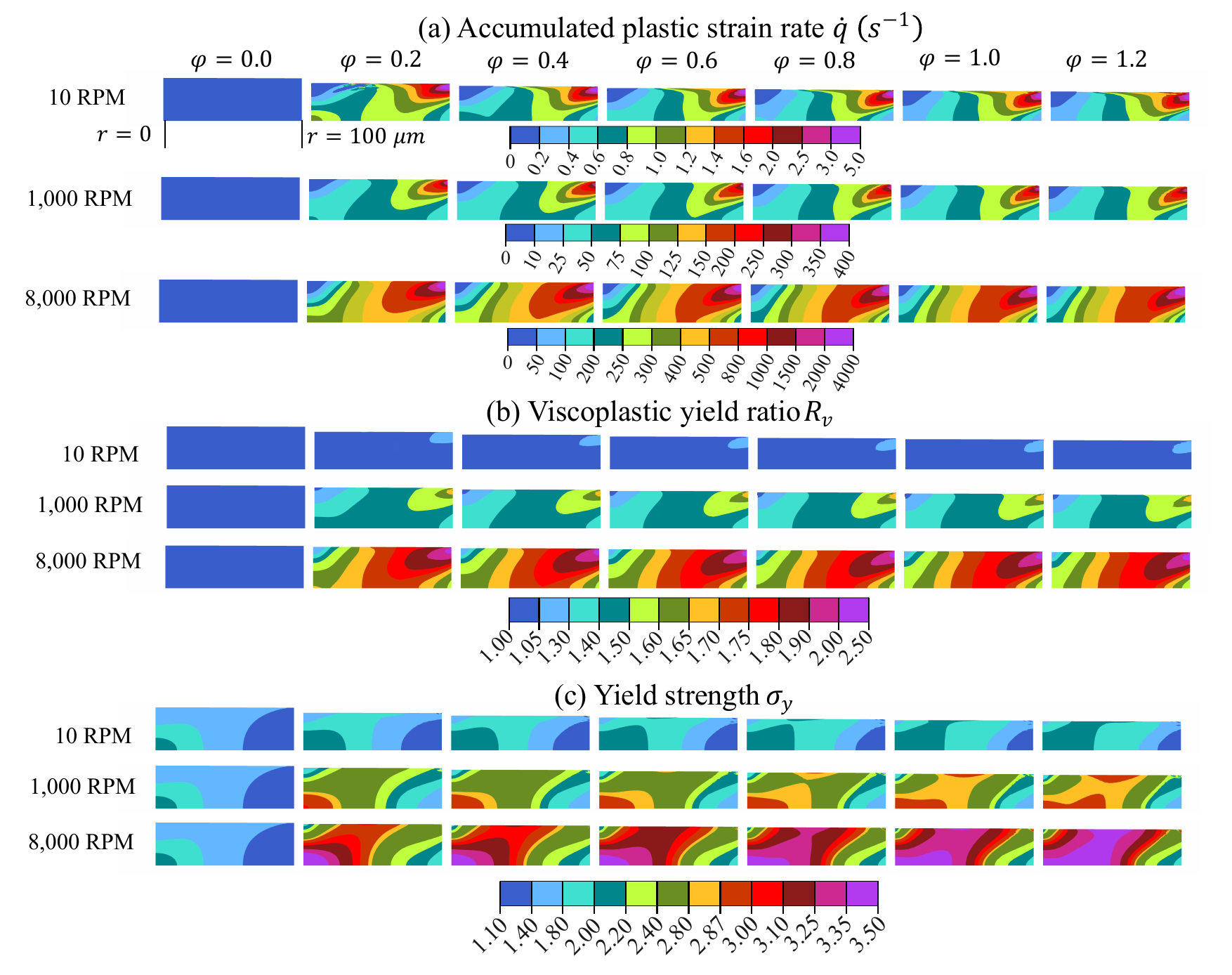}
   \caption{Contour plots for different rotation rates and angles for rate-independent PT kinetics for (a) accumulated plastic strain rate $\dot{q}$, (b) viscoplastic yield ratio $R_v$, and (c) yield strength $\sigma_y$. }
   \label{fig:qdot-Rv-sigy_contour_rate-ind}
\end{figure}

The viscoplastic effects are governed by accumulated plastic strain rate fields in \Cref{fig:qdot-Rv-sigy_contour_rate-ind} (a). Material close to the symmetry axis and in contact with the anvil zone experiences stagnation with low accumulated plastic strain rate $\dot{q}$. From the stagnation zone, $\dot{q}$ increases along the sample axis towards the sample center and, especially,  along the radial direction and reaches its maximum in the right upper corner. In this region,  $\dot{q}$ exceeds  $3\;\mathrm{s^{-1}}$, $350\;\mathrm{s^{-1}}$ and $3,000\;\mathrm{s^{-1}}$ for 10, 1,000 and 8,000 RPM, respectively. At the periphery, $\dot{q}$ significantly decreases toward the sample midsection. For $\varphi>0$,  there is significant similarity in the geometry of the level curves of $\dot{q}$ for different rotation rates and angles; still, some differences are visible as well. Usual assumption of a simplified theory of torsion that the solution is independent of the $z$-coordinate, and shear strain rate (and $\dot{q}$) is linear function of $r$ are violated due to the effect of the symmetry axis and periphery. Also, due to the reduction in thickness, there is radial material flow. With increasing rotation rate and angle, $z$-dependence is reduced in the middle part of the quarter of a sample. 

Since the viscoplastic yield ratio $R_v=\dot{q}^{0.09}$, the  geometry of the level curves of $R_v$ is very similar to that for $\dot{q}$ in \Cref{fig:qdot-Rv-sigy_contour_rate-ind} (b). For 10 RPM,  $R_v<1.05$ everywhere except the upper right corner,  indicating that the solution is practically quasi-static. For 1,000 and 8,000 RPM, the maximum  $R_v$ reaches 1.7 and 2.5, respectively. The yield strength  $\sigma_y$ in \Cref{fig:qdot-Rv-sigy_contour_rate-ind} (c) results from the combined effect of pressure $p$, accumulated plastic strain rate $\dot{q}$, and volume fraction of high-pressure phase $c$ according to \Cref{eqn:yield_strength}.
\par
\begin{figure}[h!]
   \centering
   \includegraphics[width=16cm,trim={0cm 0.5cm 0cm 1.0cm},clip]{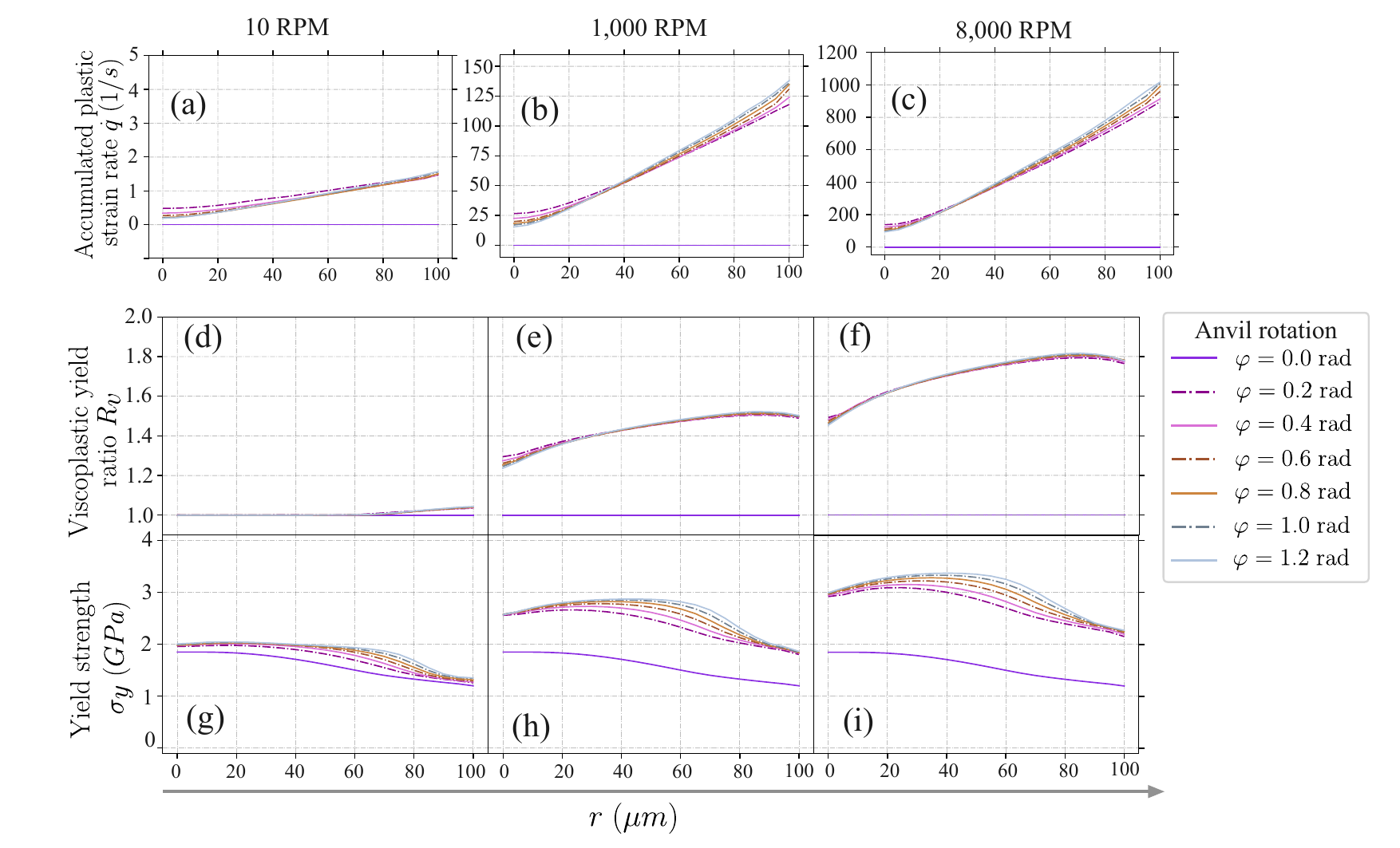}
   \caption{Averaged over the thickness radial profiles  for (a-c) accumulated plastic strain rate $\dot{q}$, (d-f) viscoplastic yield ratio $R_v$, and (g-i) yield strength $\sigma_y$ for rate-independent PT kinetics.}
   \label{fig:qdot-Rv-sy_profile_rate-ind}
\end{figure}
\begin{figure}[h!]
   \centering
   \includegraphics[width=16cm,trim={0cm 0cm 0cm 0cm},clip]{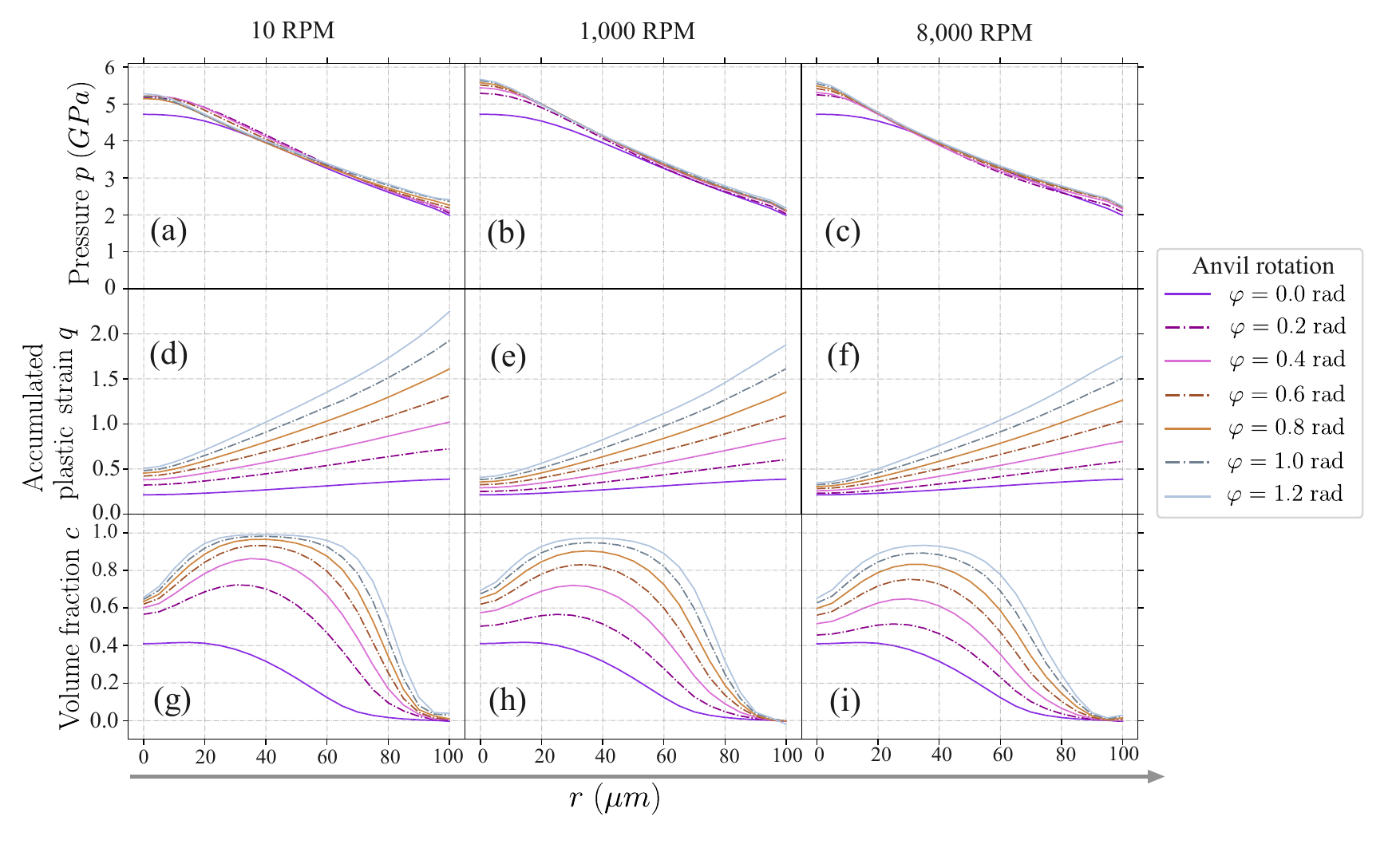}
   \caption{Averaged over the thickness radial profiles  for (a-c) pressure $p$, (d-f) accumulated plastic strain $q$, and (g-i) volume fraction of $\omega$-Zr $c$ for rate-independent PT kinetics.}
   \label{fig:p-q-c_profile_rate-ind}
\end{figure}

\Cref{fig:qdot-Rv-sy_profile_rate-ind} (a-c) and (d-f) show the  averaged over the  thickness $\dot{q}$ and $R_v$ profiles along the sample radius. Since the geometry of the contour lines for $\dot{q}$ and $R_v$ do not change essentially with rotation angle and rate, the averaged radial profiles $\dot{q}$ and $R_v$  practically coincide for all rotation angles $\varphi>0$. The profiles of $\dot{q}$ show slight deviation from the  proportional increase with both radial distance and rotation rate of the anvil. 
For 10 RPM, the average $\dot{q}$ is  below 2/s and the viscoplastic yield ratio $R_v\approx 1$.  The profiles of $R_v$  for 8,000 RPM in \Cref{fig:qdot-Rv-sy_profile_rate-ind} (f) indicate up to an $~80\%$ increase in the yield strength due to viscoplastic effects alone.  The yield strength for 10 RPM  in \Cref{fig:qdot-Rv-sy_profile_rate-ind} (g) is practically constant at 2 GPa for $r<60 \, \mu m$ and then reduces due to a reduction in pressure and volume fraction of $\omega$-Zr, since the effect of strain rate is very small. 
The maximum deviation from the yield strength after compression is for $60 \leq r \leq 80 \, \mu m$, mostly due to an increase in the volume fraction of $\omega$-Zr. 
For 1,000 and 8,000 RPM simulations in  \Cref{fig:qdot-Rv-sy_profile_rate-ind} (h) and (i), 
the yield strength for all rotation angles remains practically the same  at the symmetry  axis $r=0\; \mathrm{\mu m} $ and periphery $r=100\; \mathrm{\mu m} $ (due to small variation in $p$ and $c$ in \Cref{fig:p-q-c_profile_rate-ind}) and varies non-monotonously along the radius. Although $\dot{q}$ and hence $R_v$ are higher  away from the sample center, pressure reduces with increasing $r$ 
and the volume fraction of high-strength $\omega$-Zr has a maximum in the middle of the quarter of a sample. As a result, the yield strength is maximized around $r=50\; \mathrm{\mu m}$. Maximum yield strength in the sample increases from 2 to 2.9 and 3.3 GPa 
when the rotation rate increases from 10 to 1,000 and 8,000 RPM, respectively.
\par
\begin{figure}[h!]
   \centering
   \includegraphics[width=16cm,trim={0cm 0cm 0cm 0cm},clip]{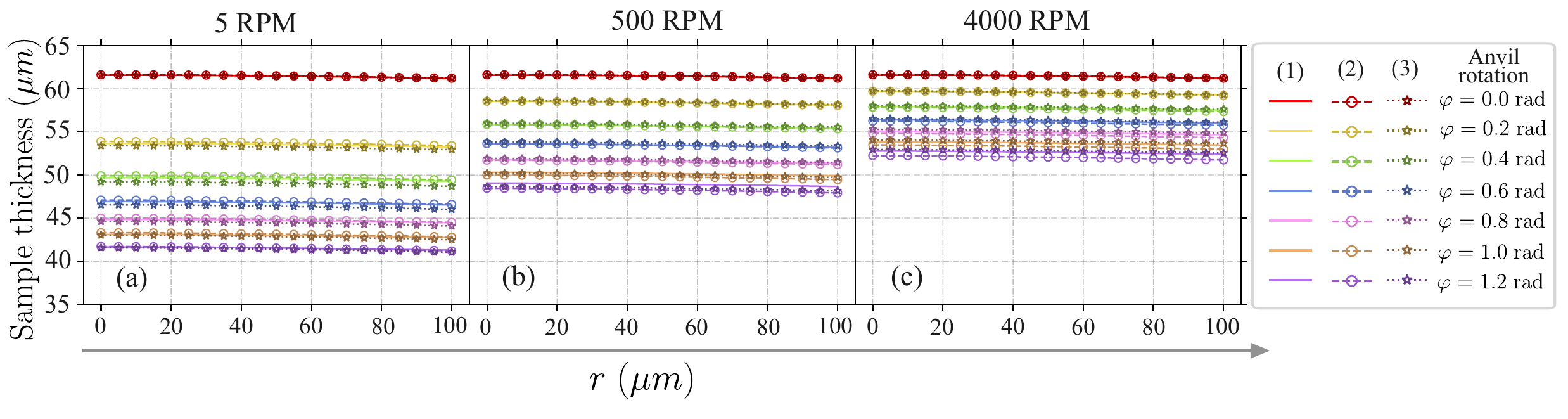}
   \caption{Thickness profiles for  (a) 10, (b) 1,000, and (c) 8,000 RPM for (1) without  PT, (2) PT with rate-independent kinetics, and (3) PT with rate-dependent kinetics.}
   \label{fig:Thickness_profiles}
\end{figure}

Due to the constant applied force, the increase in the yield strength leads to an increase in the  thickness of a sample for higher rotation rates of the anvil during and at the end of torsion in \Cref{fig:Thickness_profiles}. The higher thickness results in a reduction in axial and shear plastic strains due to viscoplastic hardening with increased anvil rotation rate. The final thickness of sample for 8,000 RPM is $\approx52\; \mathrm{\mu m}$, which is $\approx 25\%$ higher than $\approx41\; \mathrm{\mu m}$ for 10 RPM. All thickness profiles  are approximately horizontal, indicating negligible bending of the anvil contact surface.
Reduction in $q$ plays an important role in volume fraction evolution, which is discussed subsequently.
\par

\begin{figure}[h!]
   \centering
   \includegraphics[width=16cm,trim={0cm 0cm 0cm 0cm},clip]{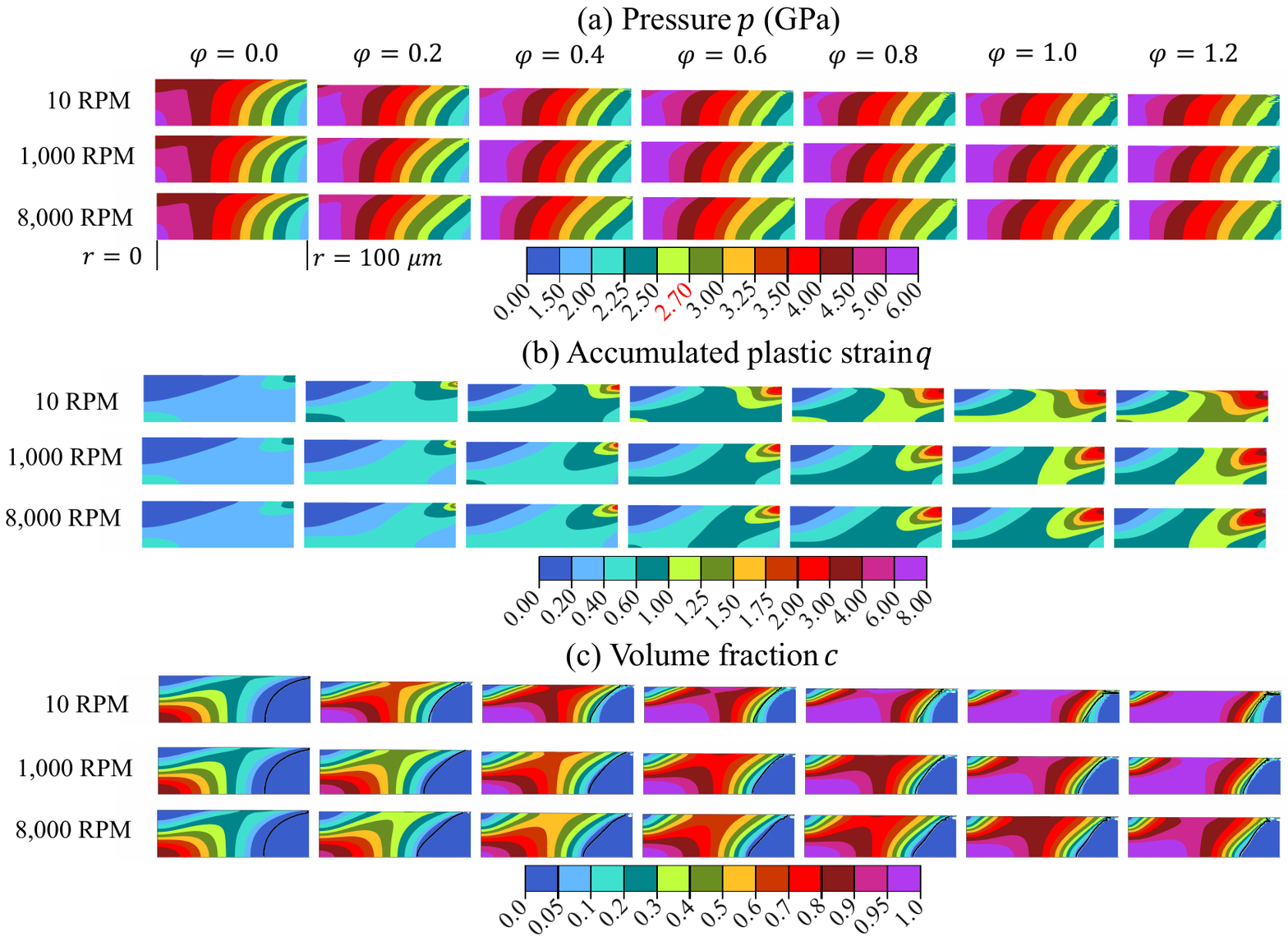}
   \caption{Contour plots for different rotation rates and angles for the rate-independent PT kinetics for (a) pressure $p$, (b) accumulated plastic strain $q$, and (c) volume fraction of $\omega$-Zr $c$. The black line indicates $p=p_\eps^{st} $. Strain-induced PT occurs in the region between the symmetry axis and this line. }
   \label{fig:p-q-c_contour_rate-ind}
\end{figure}

Pressure distributions in \Cref{fig:p-q-c_contour_rate-ind} (a) weakly depend on the rotation rates and angles. Pressure is maximum at the center of the sample and decreases with increasing radius towards the periphery. For $r<30\; \mathrm{\mu m}$, pressure decreases from the sample midsection towards the contact surface, whereas for $r>30\; \mathrm{\mu m}$ the reverse trend is observed. 
The accumulated plastic strain fields  in \Cref{fig:p-q-c_contour_rate-ind} (b) are similar to $\dot{q}$ fields in \Cref{fig:qdot-Rv-sy_profile_rate-ind} (a), and the magnitudes increase with rotation angle. With increasing rotation rate, there is a slight decrease in $q$, which is observed as an increase in sample thickness profiles in \Cref{fig:Thickness_profiles} (2). 

The evolution of the volume fraction of $\omega$-Zr $c$ is presented in \Cref{fig:p-q-c_contour_rate-ind} (c).
When the PT criterion $p>p_\eps^{st}$ is satisfied, the volume fraction of $\omega$-Zr $c$ in \Cref{eqn:PT_kinetics} increases due to PT, and increases in proportion to $p-p_\eps^{st}$ (which changes weakly during rotation and for different rotation rates) and plastic strain increment.  
Pressures at the symmetry  axis are the greatest, but due to the stagnation region close to  the contact and symmetry axis, there are low plastic strains and hence low $c$. This stagnation zone reduces with the increase in rotation angle. Significant PT occurs already during compression, with maximum $c\simeq 0.9$ in the central region, where both pressure and plastic strain are maximum.
Even a small rotation by $\varphi=0.1$ significantly increases the volume fraction of $\omega$-Zr, more for lower rotation rates and less for the higher ones (due to reduction in plastic strain with increasing rotation rates), with the largest increase within an inclined band with the largest $q$. For 10 RPM, the PT already completes at the center, and it is close to completion for higher rotation rates. Within  this band, there is an inclined line with the maximum
$c$, and $c$ reduces from it toward the center due to lower plastic strain (despite the higher pressure) and toward the periphery due to lower pressure (despite the larger plastic strain). For all rotation rates, the fully transformed region grows from the center toward the contact surface with increasing rotation angle, and spreads in both directions. Again, with increasing rotation rate, $c$ reduces, but the difference is getting smaller with increasing $\varphi$ due to completion of the PT in the growing material regions. 
By increasing the rotation angle at a higher rotation rate, the same level of $c$ can be reached.  

While to the right of the black line  $p=p_\eps^{st}$ the PT cannot occur, one can see some volume fraction of  $\omega$-Zr, increasing with a reduced rotation rate. This $\omega$-Zr appeared due to the PT in the region to the left of the $p=p_\eps^{st}$ line and then was brought by convective radial flow to the region where PT is impossible. The greater the reduction in thickness is during the rotation, the larger the amount of $\omega$-Zr  is moved to the region with $p<p_\eps^{st}$.
\par
The above analysis directly transfers to the analysis of the same parameters averaged over the sample thickness in \Cref{fig:p-q-c_profile_rate-ind}. In the major external part of the sample, for all rotation rates, pressure distributions weakly depend on the rotation angle and are very close to those after compression. This corresponds to the experiments in \cite{Yesudhas-rDAC-arxiv-26} for selected points.  Closer to the center, for $r< 30-40 \, \mu m$, the deviation from the pressure after compression increases, but the change in pressure during the torsion is still small.
This deviation is due to a reduction in the stagnation region during rotation. 
The highest average pressure is in the center, and it is $\approx5\; \mathrm{GPa}$ for 10 RPM and $\approx5.5\; \mathrm{GPa}$ for both 1,000 and 8,000 RPM (\Cref{fig:p-q-c_profile_rate-ind} (a)).
The lowest pressure at $r=100\; \mathrm{\mu m}$ is $~2 \;\mathrm{GPa}$ for all rotation rates. This leads to nearly equal pressure gradients for different rotation rates. 
Average pressures   fall below $p_\eps^{st}$ for all rotation rates and angles at $r\approx 80\; \mathrm{\mu m} $.  
Still, a small volume fraction of $\omega$-Zr is observed for $r> 80\; \mathrm{\mu m} $, brought by radial flow (\Cref{fig:p-q-c_profile_rate-ind} (g-i)).

Average accumulated plastic strain in \Cref{fig:p-q-c_profile_rate-ind} (d-f) exhibits 
parabolic increase along the radius and a monotonous  decrease with increased rotation rate. Maximum $q$ at $\varphi=0.6\;\mathrm{rad}$ and $r=100 \;\mathrm{\mu m}$ decreases from $2.25$ for 10 RPM  to $1.75$ for 8,000 RPM. As a result of the decrease in $q$, the volume fraction of $\omega$-Zr also decreases with increasing rotation rate (\Cref{fig:p-q-c_contour_rate-ind} (g-i)). For $r>70-80\; \mathrm{\mu m}$ and for all rotation rates and angles, the volume fraction of $\omega$-Zr reduces most rapidly due to low $p-p_\eps^{st}$. Even for $r> 80\; \mathrm{\mu m} $, where $p<p_\eps^{st}$, the gradient of $c$ is getting smaller due to 
convective transport from the region with $r> 80\; \mathrm{\mu m} $.
\begin{figure}[h]
   \centering
   \includegraphics[width=16cm,trim={0cm 0cm 0cm 0cm},clip]{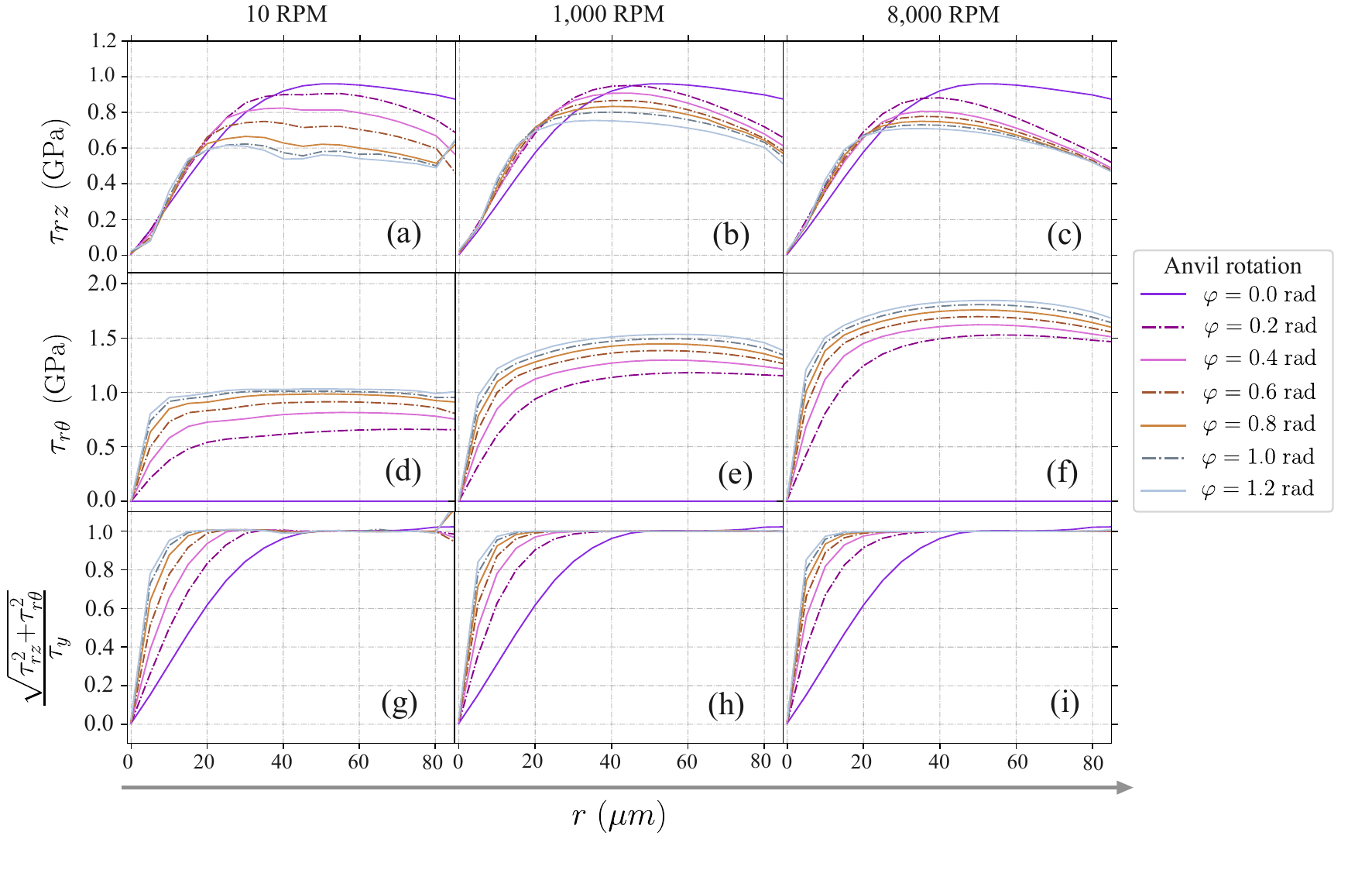}
   \caption{Contact friction shear stress for rate-independent PT kinetic simulations in (a-c) the $r-z$ plane $\tau_{rz}$,  (d-f) the $r-\theta$ plane $\tau_{r\theta}$, which produces torsion, and (g-i) the magnitude of the resultant  shear stresses normalized by the local yield strength ${\sig}_{y}\vbr{p,c, \dot{q}}$. 
   }
   \label{fig:shear_stress_rate-ind}
\end{figure}
Friction shear stresses at the sample-anvil contact play a crucial role:   $\tau_{rz}$ resists to radial flow and produce pressure gradient and high pressure at the center, and  $\tau_{r\theta}$ produces torsion (\Cref{fig:shear_stress_rate-ind} (a-f)). The magnitude of the resultant shear stress $|\tau_{r}|=\sqrt{\tau_{rz}^2+\tau_{r\theta}^2}$ is limited by the local { yield strength in shear $\tau_y={\sig}_{y}\vbr{p,c, \dot{q}}/\sqrt{3}$} due to the flow condition \Cref{eqn:stress_qdot_relation} (\Cref{fig:shear_stress_rate-ind} (g-i)). 
Therefore, for the  points where $|\tau_{r}|={{\tau}}_{y}\vbr{p,c, \dot{q}}$, all normal stresses are equal and equal to $-p$.
Even during compression, for which $\tau_{r\theta}=0$, $\tau_{rz}$ reaches { $\tau_y$} in the external part of the sample due to adhesion conditions.
Since both  contact shear stresses at the symmetry axis are zero, they sharply grow  within the stagnation zone until $|\tau_{r}|$ reaches ${{\tau}}_{y}\vbr{p,c, \dot{q}}$. The stagnation zone reduces with increased torsion angle and reduced sample thickness, especially for  $\tau_{r\theta}$.   Twisting stress $\tau_{r\theta}$ increases with the rotation angle due to the viscoplastic effects at higher rotation rates. 
In order to not violate the flow condition, $\tau_{rz}$ reduces during rotation. While the reduction in  $\tau_{rz}$ is approximately uniform for 10 RPM, with increasing strain rate, the reduction is proportional to $ R_{vi}\vbr{\dot{q}}$, i.e., increases with rotation rate and radius (\Cref{fig:qdot-Rv-sy_profile_rate-ind} (g-i)). Shear stresses  $\tau_{rz}$ at $r=80\, \mu m$ at the end of rotation are approximately the same for different strain rates. Reduction in $\tau_{rz}$ during torsion at constant applied force leads to a reduction in sample thickness, larger for smaller yield strength, i.e., lower rotation rate and volume fraction of $\omega$-Zr.

\subsection{Strain rate-dependent PT kinetics}
\label{subsec:Rate dependent PT kinetics}

 \begin{figure}[h!]
   \centering
   \includegraphics[width=16cm,trim={0cm 0cm 0cm 0cm},clip]{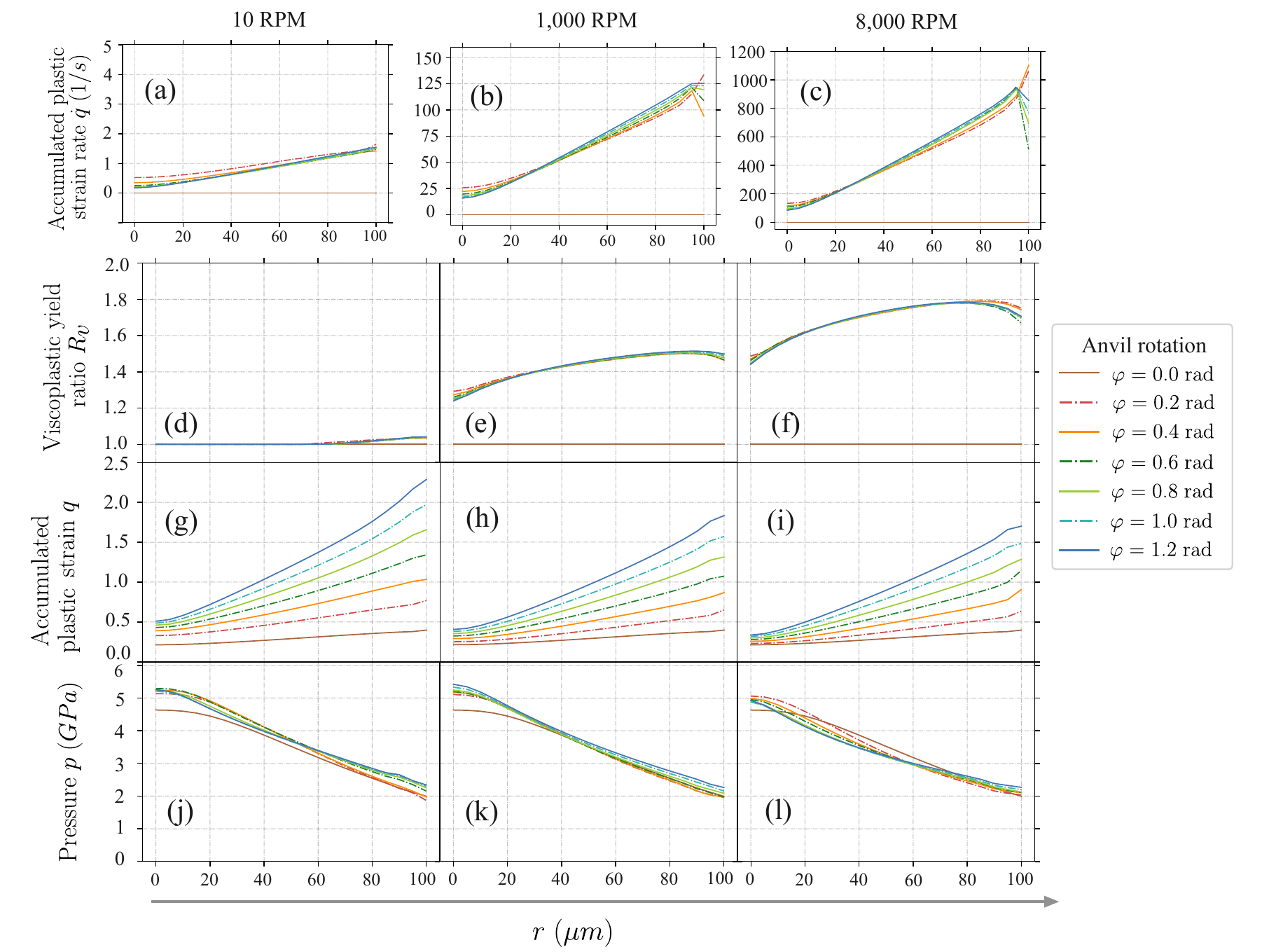}
   \caption{Averaged over the thickness profiles for rate-dependent PT kinetics for (a-c) accumulated plastic strain rate $\dot{q}$, (d-f) viscoplastic yield ratio $R_v$, (g-i) accumulated plastic strain $q$, and (j-l) pressure $p$ for the anvil rotation rates of 10, 1,000, and 8,000 RPM.}
   \label{fig:qdot-Rv-q-p_rate-dep}
\end{figure}
For rate-dependent kinetics, \Cref{eqn:p_eps_dyn}, since viscoplastic effects are negligible for 10 RPM, the results only have minor differences when compared to rate-independent kinetic results in \Cref{subsec:Rate independent PT kinetics}. 
\Cref{fig:qdot-Rv-q-p_rate-dep} demonstrates
an average over the thickness profiles for (a-c)  accumulated plastic strain rate $\dot{q}$, (d,f) viscoplastic yield ratio $R_v$, (g-i) accumulated plastic strain $q$, and (j-l) pressure $p$. 
For 1,000 and 8,000 RPM, the averaged accumulated plastic strain $q$ (\Cref{fig:p-q-c_profile_rate-ind} (e-f)) and  strain rate $\dot{q}$ (\Cref{fig:qdot-Rv-sy_profile_rate-ind} (b,c))  for the rate-independent model have nearly the same radial profiles as for the rate-dependent one, excluding near the periphery for some rotation angles, where   $\dot{q}$ are lower for the rate-dependent kinetics due to significantly higher $c$, and, consequently, the yield strength,  in this region. The same behavior is exhibited by $R_v$ in
\Cref{fig:qdot-Rv-sy_profile_rate-ind} (e,f).
Still, $q$ for rate-dependent kinetics remains
the same as or even slightly larger than that for the rate-independent one (\Cref{fig:p-q-c_profile_rate-ind} (e,f))  at the periphery due to convective radial flow that brings material points  deformed at smaller $r$. The thickness profiles remain similar for both kinetics (\Cref{fig:Thickness_profiles} (3)).
Pressure profiles are quite similar for 1,000 RPM, but for 8,000 RPM (\Cref{fig:p-q-c_profile_rate-ind} (b,c)), there is a small reduction in the average pressure at the symmetry axis from $\approx5.5\; \mathrm{GPa}$ for rate-independent kinetics to $\approx5\; \mathrm{GPa}$, and all pressure curves are getting lower than those for  the compression and more nonlinear. 
Thus, all these parameters cannot cause the significant difference in the PT progress.
\par
\begin{figure}[h!] 
   \centering
   \includegraphics[width=16cm,trim={0cm 0cm 0cm 0cm},clip]{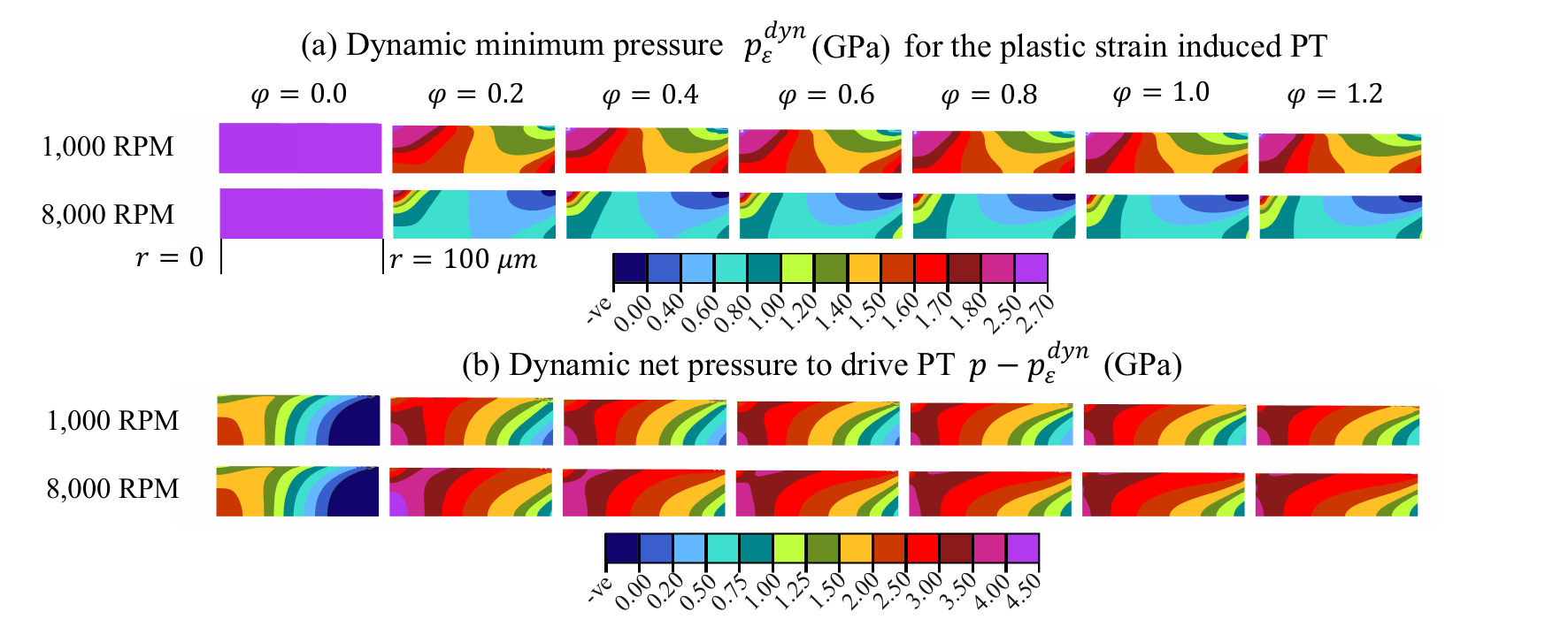}
   \caption{Contour plots for rate-dependent PT kinetics for (a) dynamic minimum pressure $p_\eps^{dyn} $ for the plastic strain-induced phase transformation and (b)   the dynamic net pressure to drive the  PT  $p-p_\eps^{dyn}$. 
}
   \label{fig:pe-dyn_contour_rate-dep}
\end{figure}

\begin{figure}[h]
   \centering
   \includegraphics[width=16cm,trim={0cm 0cm 0cm 0cm},clip]{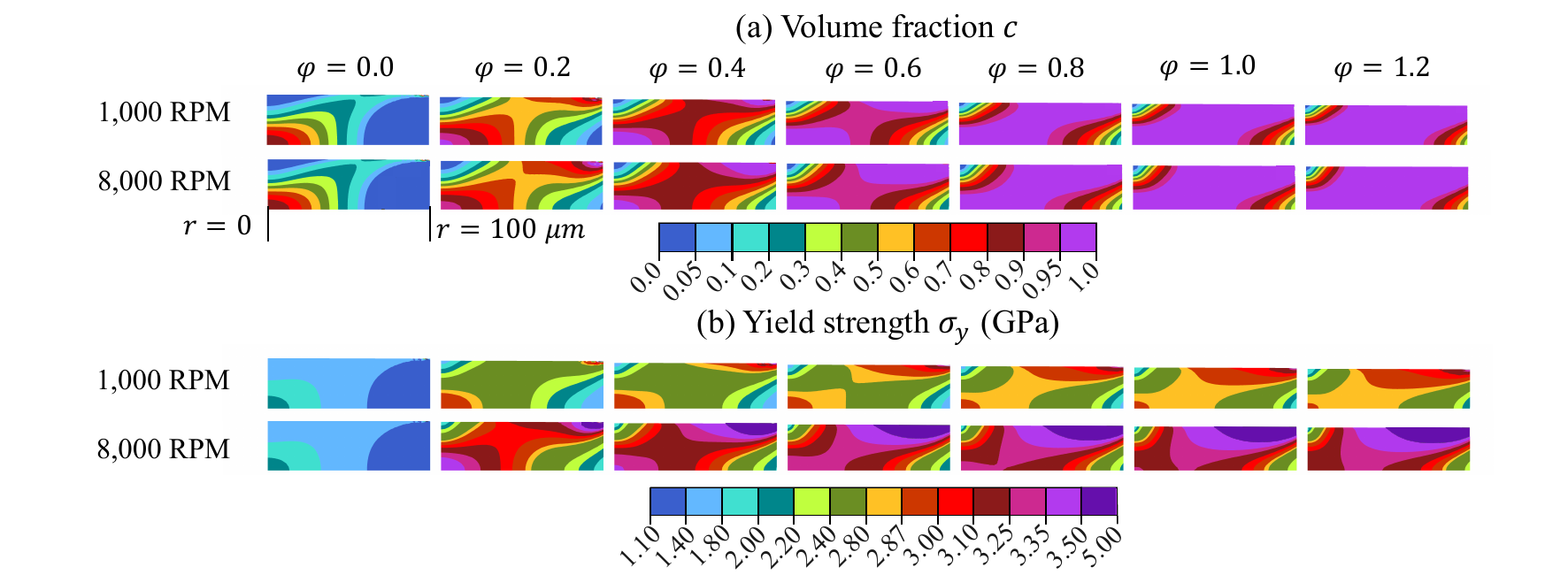}
   \caption{Contour plots at different rotation rates and angles for the rate-dependent PT kinetics for (a) volume fraction of $\omega$-Zr $c$ and (b) the yield strength $\sigma_y$. }
   \label{fig:c-sigy_contour_rate-dep}
\end{figure}

\begin{figure}[h!]
   \centering
   \includegraphics[width=12cm,trim={0cm 0cm 0cm 0cm},clip]{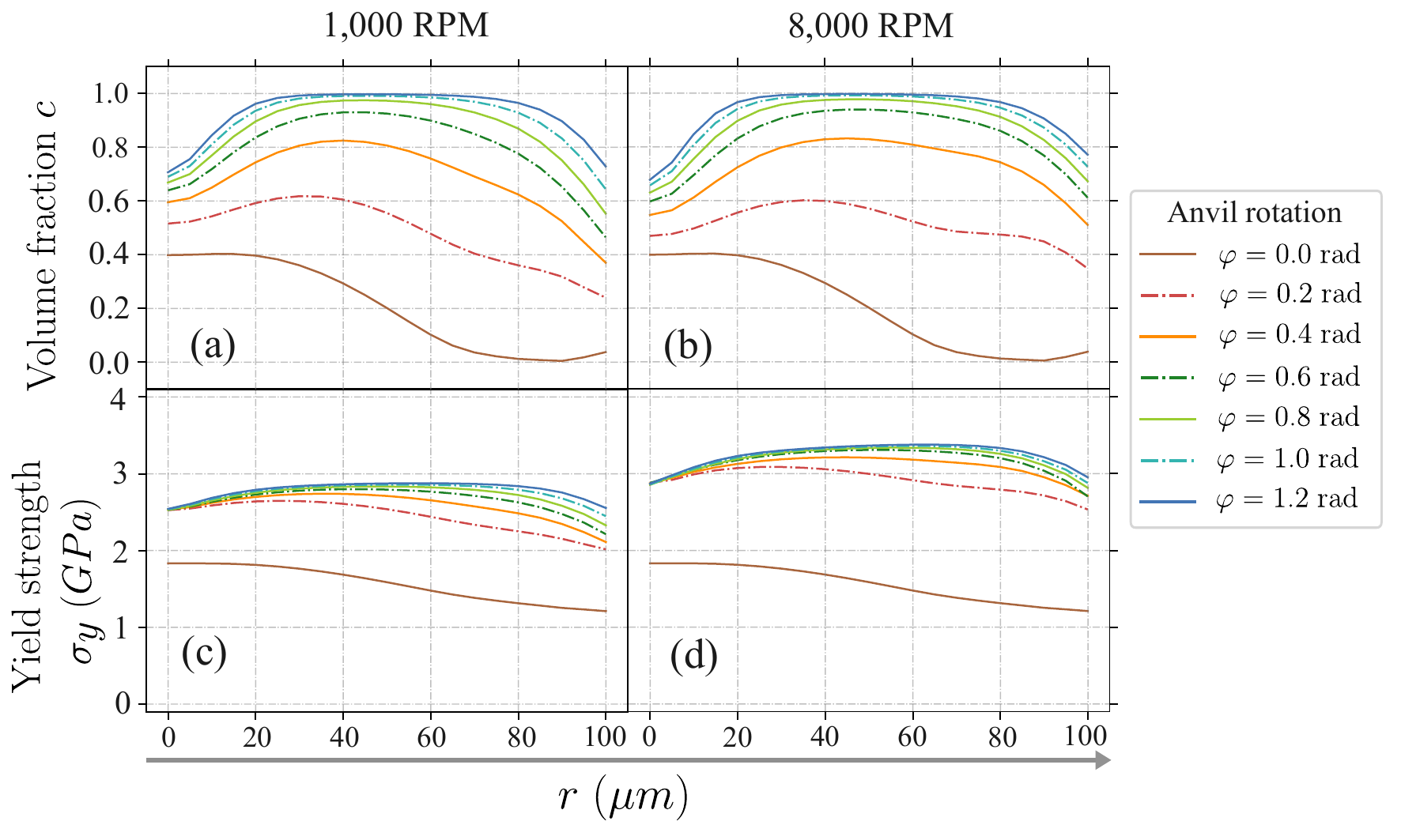}
   \caption{Averaged over the thickness radial profiles for (a,b) the volume fraction of $\omega$-Zr $c$ and (c,d) the yield strength $\sigma_y$  for the rate-dependent PT kinetics.}
   \label{fig:c-sigy_profile_rate-dep}
\end{figure}

\Cref{fig:pe-dyn_contour_rate-dep} (a) and (b) show the contour plots for the   dynamic minimum pressure $p_\eps^{dyn} $ for the plastic strain-induced  PT and the dynamic net pressure to drive the  PT $p-p_\eps^{dyn}$.
\Cref{fig:c-sigy_contour_rate-dep} (a) and (b) present the contour plots for the volume fraction of $\omega$-Zr $c$ and yield strength $\sigma_y$, respectively, for the rate-dependent PT kinetics. 
Finally, \Cref{fig:c-sigy_profile_rate-dep}
illustrates the averaged over the  thickness radial profiles  for (a,b) volume fraction of $\omega$-Zr $c$ and (c,d) the yield strength $\sigma_y$. Since all these parameters are interrelated, we will analyze these plots together.

Locally, the difference between strain-rate independent and dependent kinetics is caused by the viscoplastic yield strength ratio $R_v$ 
in \Cref{fig:qdot-Rv-sigy_contour_rate-ind} (b) and \Cref{fig:qdot-Rv-sy_profile_rate-ind} (d-f). 
This results in significantly reduced heterogeneous
$p_\eps^{dyn}$  and, consequently,  increased $p-p_\eps^{dyn}$
in  \Cref{fig:pe-dyn_contour_rate-dep} (a) and (b). In contrast to the rate-independent PT kinetics, there are no regions in the sample during the torsion with $p<p_\eps^{dyn}$. 
The maximum $p_\eps^{dyn}=2.5-2.7 \;\mathrm{GPa}$ is in the stagnation region on the sample axis for both 1,000 and 8,000 RPM,
which is much smaller for 8,000 RPM. 
The minimum $p_\eps^{dyn}$ for 1,000 RPM is near the contact surface at the periphery and reaches $0.6\; \mathrm{GPa}$, whereas for 8,000 RPM, $p_\eps^{dyn}$ becomes negative in the same region. 
The critical $\dot{q}$ required for $p_\eps^{dyn}=0$ from \Cref{eqn:p_eps_dyn} is $2,200\; \mathrm{s^{-1}} $, which is exceeded for 8,000 RPM. This  mean that in this region, strain-induced PT can occur even  at some negative pressures. 
  The highest values of $p-p_\eps^{dyn}$ are at the sample center for both rotation rates, and the contour profiles do not change significantly with rotation angle (similar to $\dot{q}$ and  $R_v$ profiles in \Cref{fig:qdot-Rv-sigy_contour_rate-ind}). 
However, since pressure does not differ essentially for both types of kinetics, the effect of the rate-dependent kinetics is the highest where  the strain rate is the highest and $p_\eps^{dyn}$ is maximally reduced, i.e., at the periphery. Indeed,
 the largest increase in volume fraction of  $\omega$-Zr in comparison with rate-independent kinetics is observed at the periphery (\Cref{fig:c-sigy_contour_rate-dep} (a)). The volume fraction of  $\omega$-Zr was close to zero at the periphery  for  all rate-independent simulations, but for the rate-dependent model, it  reaches 1 close to the contact surface, and the average over the thickness $c$ exceeds 0.75 (\Cref{fig:c-sigy_profile_rate-dep} (a-b)). 
 
 When comparing rate-dependent kinetics for 1,000 and 8,000 RPM, the major increase in $c$ for 8,000 RPM  is for small rotation angles,
 when $c$ is away from 1   (\Cref{fig:c-sigy_contour_rate-dep} (a) and \Cref{fig:c-sigy_profile_rate-dep} (a-b)). For $\varphi \geq 30^o$, the difference is minor. The positive effect of the rate-dependent kinetics exceeds the  PT suppression  due to reduced accumulated plastic strain with increasing strain rate. 
\par

The yield strength evolution in \Cref{fig:c-sigy_profile_rate-dep} (c-d) depends mainly on the evolution of the volume fraction of $\omega$-Zr. Since $\dot{q}$ and hence $R_v$ profiles are close for both kinetics, the contribution of viscoplastic hardening to yield strength does not change. An increased volume fraction of $\omega$-Zr below the contact surface near the periphery increases the yield strength considerably in comparison to the rate-independent case (\Cref{fig:qdot-Rv-sigy_contour_rate-ind} (c)). The averaged-over-the-thickness yield strength profiles  in  \Cref{fig:c-sigy_profile_rate-dep} (c-d) are similar to rate independent case for $r<50\; \mathrm{\mu m}$ but increased for all rotation angles for $r>50\; \mathrm{\mu m}$ due to the increase in $c$. The maximum yield strength at $r=100\; \mathrm{\mu m}$ increases form $~1.8 \;\mathrm{GPa}$ to $~2.6 \;\mathrm{GPa}$ for 1,000 RPM;  for 8,000 RPM, the maximum yield strength increases from $~2.3 \;\mathrm{GPa}$ to $~3\;\mathrm{GPa}$.

\subsection{Viscoplasticity without PT}
\label{subsec:Viscoplasticity with no PT}

This section discusses results from dRDAC simulations considering viscoplastic effects without PT. Such a problem was also never considered for RDAC before. For all three applied anvil rotation rates 1, 1,000 and 8,000 RPM, the contour and profile plots for $q,\dot{q}$, and $R_v$ are found to have only minor differences compared to those obtained for rate independent (\Cref{fig:p-q-c_profile_rate-ind} (d-f), \Cref{fig:qdot-Rv-sy_profile_rate-ind} (a-f)), and rate dependent (\Cref{fig:qdot-Rv-q-p_rate-dep} (a-i)) PT kinetic simulations. Due to similar accumulated plastic strain $q$ in the sample, the thickness profiles observed in \Cref{fig:Thickness_profiles} (1) again show only minor differences compared to rate-independent (2) and rate-dependent (3) PT kinetic simulations for all rotation rates and as torsion progresses. \par
\begin{figure}[h!]
   \centering
   \includegraphics[width=16cm,trim={0cm 0cm 0cm 0cm},clip]{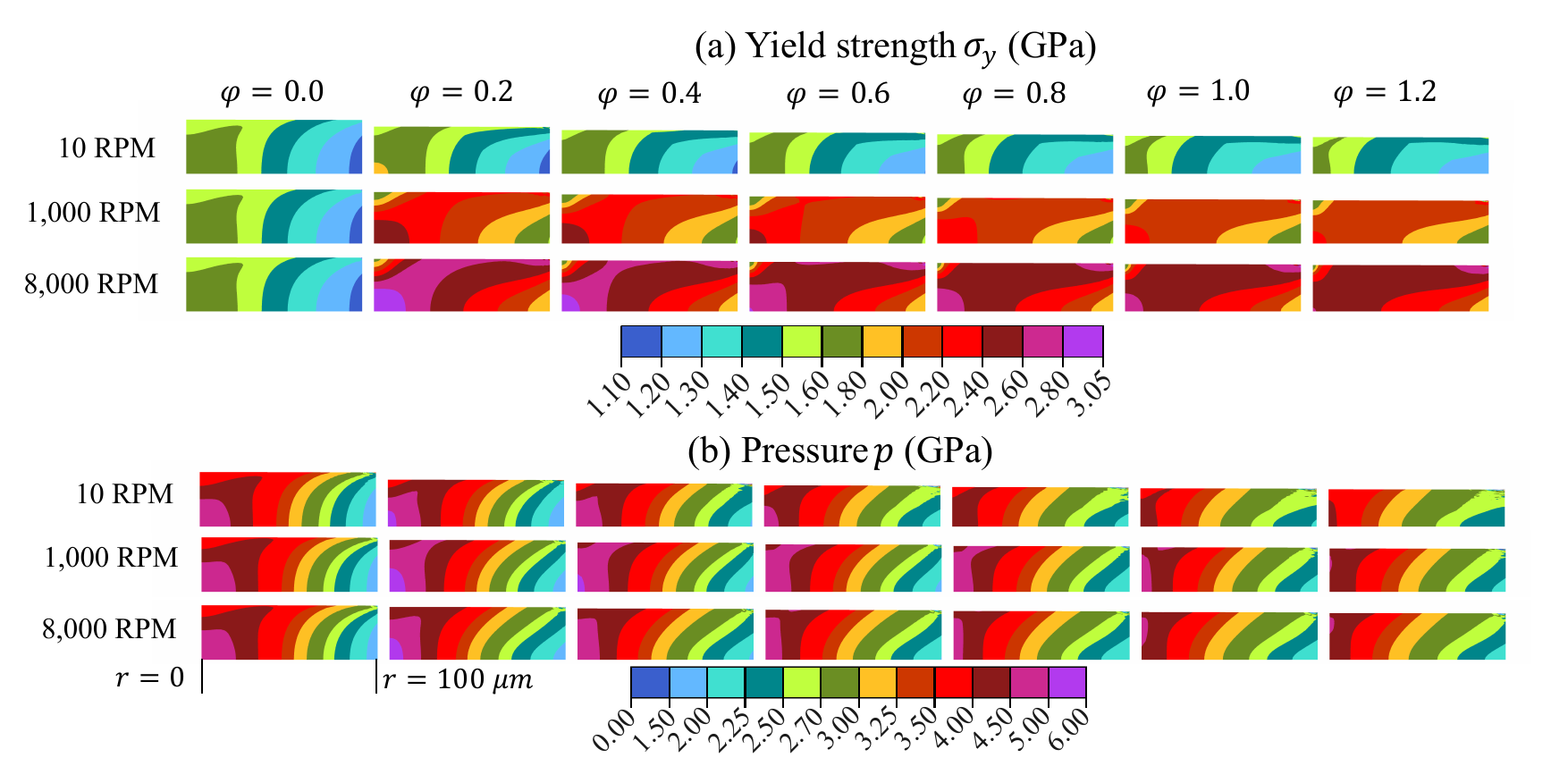}
   \caption{Contour plots for viscoplasticity without PT for (a) yield strength  ${\sig}_{y}$ and (b) pressure $p$. }
   \label{fig:sigy-p_contour_no-pt}
\end{figure}

The evolution of yield strength level curves in the sample in \Cref{fig:sigy-p_contour_no-pt} (a) results from a combination of pressure and viscoplastic effects in the absence of the transformed high-strength $\omega$-Zr phase. The increase in yield strength observed in rate-independent PT in \Cref{fig:qdot-Rv-sigy_contour_rate-ind} (c) due to the contribution of nucleated $\omega$-Zr at the center of the sample and for rate-independent PT in \Cref{fig:c-sigy_contour_rate-dep} (a) PT at both the center of the sample and the contact surface near the periphery is not observed in this case. This leads to reduced pressures near the symmetry axis compared to simulations with PTs.\par

\begin{figure}[h!]
   \centering
   \includegraphics[width=16cm,trim={0cm 0cm 0cm 0cm},clip]{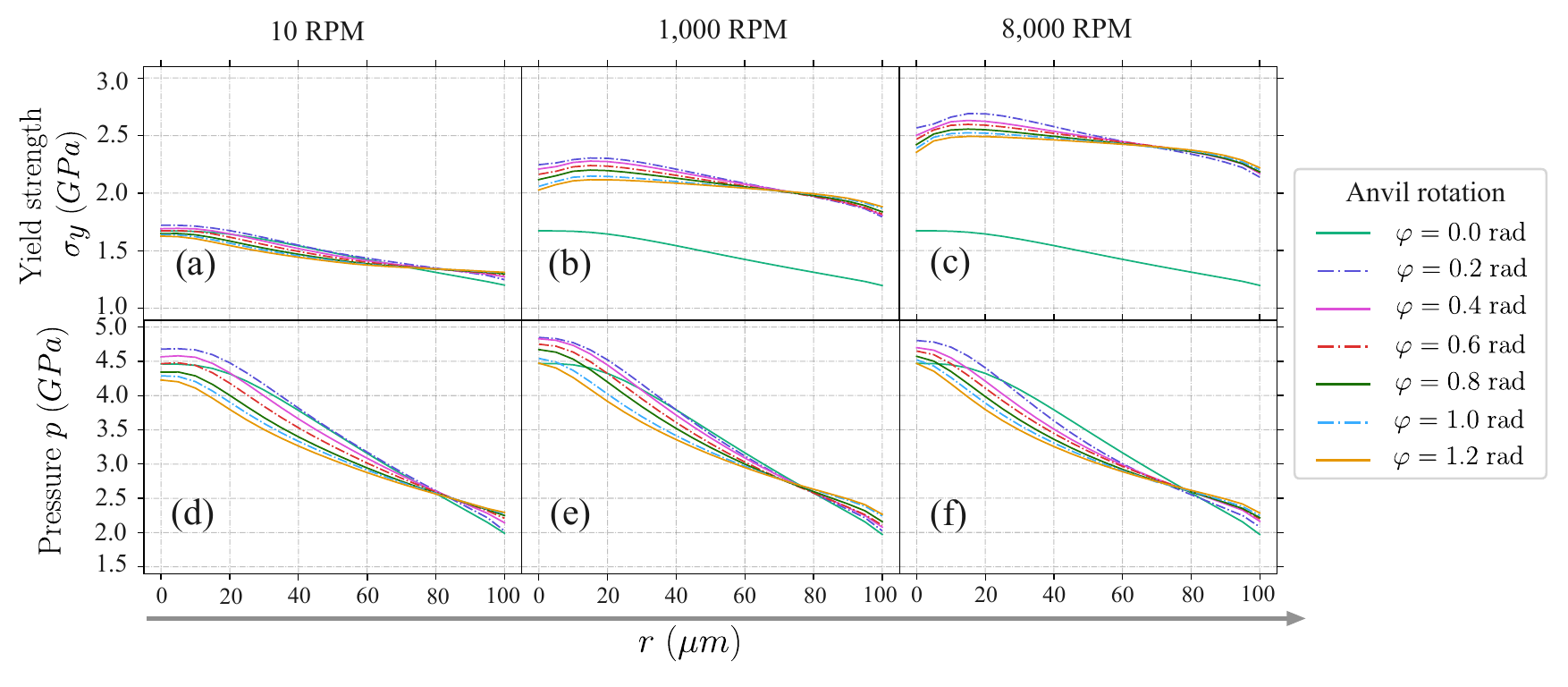}
   \caption{Profile plots for viscoplasticity without PT for (a) yield strength  ${\sig}_{y}$ and (b) pressure $p$  averaged over the sample thickness. }
   \label{fig:sigy-p_profile_no-pt}
\end{figure}

Analysis of the averaged-over-thickness radial profile plots in \Cref{fig:sigy-p_profile_no-pt} for pressure (d-f) and yield strength (a-c) shows the following.
At the periphery, pressure slightly monotonously grows with torsion for all rotation rates, from 2 to 2.3 GPa. Pressure at the center increases 
for the first torsion step $\varphi=0.2\; \mathrm{rad} $, but then reduces with further torsion for all rotation rates, becoming equal to or slightly smaller than 
pressure of 4.5 GPa after compression. 
It is interesting to note that although the averaged pressures are reduced at the sample symmetry axis compared to the models with a PT, they are nearly the same at the periphery. A similar but weaker trend is observed for the yield strength at the symmetry axis and periphery due to its pressure dependence. 
The maximum yield strength for the 10 RPM simulation at the symmetry axis is $\approx 1.75\; \mathrm{GPa}$, and it decreases monotonically to the periphery of the sample. For 1,000 and 8,000 RPM simulations, since $\dot{q}$ and $p$ produce increasing and decreasing trends along the radius, respectively, their contributions to yield strength  compete, and a maximum is observed at $r= 10-20\; \mathrm{\mu m}$. The maximum yield strength for 1,000 is $\approx 2.3\; \mathrm{GPa}$ and for 8,000 RPM is $\approx 2.7\; \mathrm{GPa}$ at the respective maxima.  \par

\begin{figure}[h!]
   \centering
   \includegraphics[width=16cm,trim={0cm 0cm 0cm 0cm},clip]{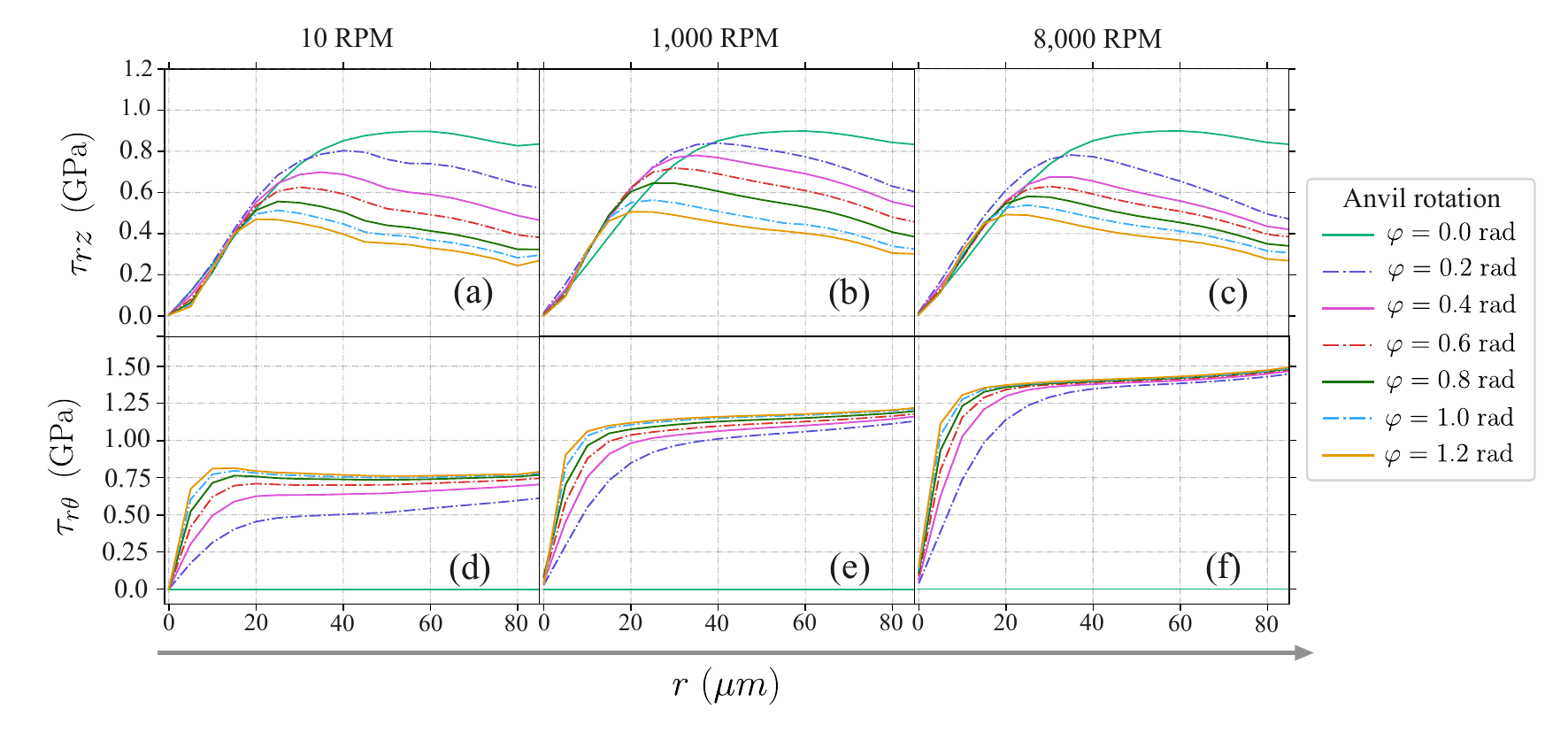}
   \caption{Contact friction shear stress for  viscoplasticity without PT in (a-c) $r-z$ plane $\tau_{rz}$ and (d-f) $r-\theta$ plane $\tau_{r\theta}$.}
   \label{fig:shear_stress_no-pt}
\end{figure}
\Cref{fig:shear_stress_no-pt} shows the contact friction shear stress $\tau_{rz}$ (a-c) and $\tau_{r\theta}$ (d-f) for  viscoplasticity without PT. Both $\tau_{rz}$ and $\tau_{r\theta}$ show reduced values for all rotation rates and angles compared to the respective  contact shear profiles in \Cref{fig:shear_stress_rate-ind} (a-f) for rate independent PT. This is because the resultant  contact shear stress is limited by the shear yield strength $\tau_y$, which is lower due to the lack of PT and stronger $\omega$-Zr. Normalized equivalent shear stress profiles show a trend similar to that observed in the rate-independent PT kinetic simulations (\Cref{fig:shear_stress_rate-ind} (g-i)).

\subsection{Thermal simulation results}
\label{subsec:Thermal simulation results}
\begin{figure}[h!]
   \centering
   \includegraphics[width=16cm,trim={0cm 0cm 0cm 0cm},clip]{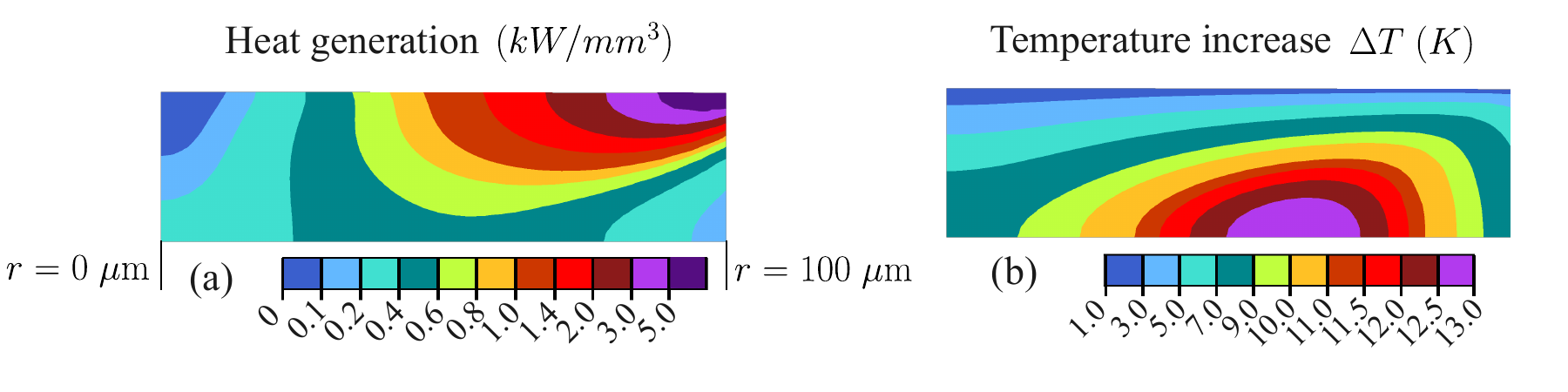}
   \caption{Contour plots for maximum (a) plastic heat generation $(KW/mm^3)$ and (b)  temperature increase $\Delta T \;(K)$ for 8,000 RPM at $t=1.4\; \mathrm{ms} $.}
   \label{fig:temp_heatgen}
\end{figure}

According to \Cref{fig:rotation_speed_angle}, heating occurs from $t=0\; \mathrm{ms}$ to $t=1.6\; \mathrm{ms}$. \Cref{fig:temp_heatgen} shows the distribution of steady-state heating rate $Q_p$ (a) and maximum temperature distribution (b) at $t=1.4\; \mathrm{ms}$ in a sample. Since  plastic heat generation is proportional to $\dot{q}$ (see \Cref{eqn:plastic_heat_rate}), the heating rate level curves are congruent to those for $\dot{q}$ for rate-independent PT in \Cref{fig:qdot-Rv-sigy_contour_rate-ind} (a). The heating rate exceeds $5\; \mathrm{KW/mm^3}$ in the upper right corner of the sample and has a minimum  in the stagnation region near the symmetry axis. The maximum temperature increase of 13 K is  on the sample symmetry plane at $r\approx 60\; \mathrm{\mu m} $; the minimum temperature increment of 2 K is at the diamond-Zr  contact. Such small temperature increments are a consequence of the high thermal conductivity of diamond and small sample thickness.   
\par
\begin{figure}[h!]
   \centering
   \includegraphics[width=16cm,trim={0cm 0cm 0cm 0cm},clip]{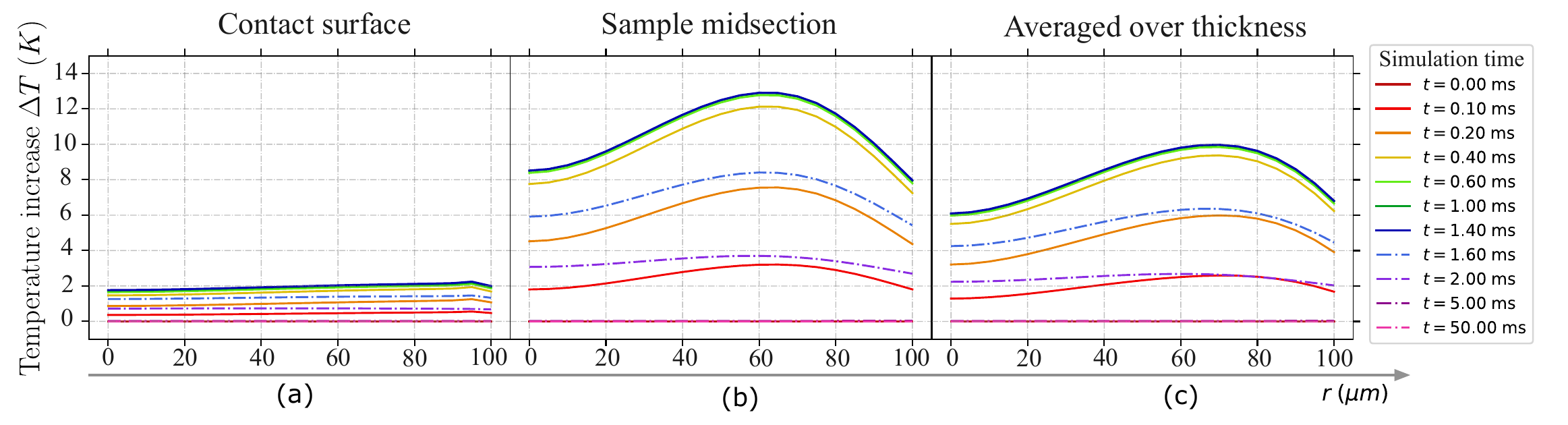}
   \caption{Evolution of the radial temperature distribution increase in the sample for 8,000 RPM. (a) The diamond-Zr contact surface,  (b)Sample midsection contact surface, and (c) averaged over the thickness. Solid lines represent increasing temperatures, and dashed lines are for decreasing temperatures. }
   \label{fig:temp_profiles}
\end{figure}

\begin{figure}[h!]
   \centering
   \includegraphics[width=16cm,trim={0cm 0cm 0cm 0cm},clip]{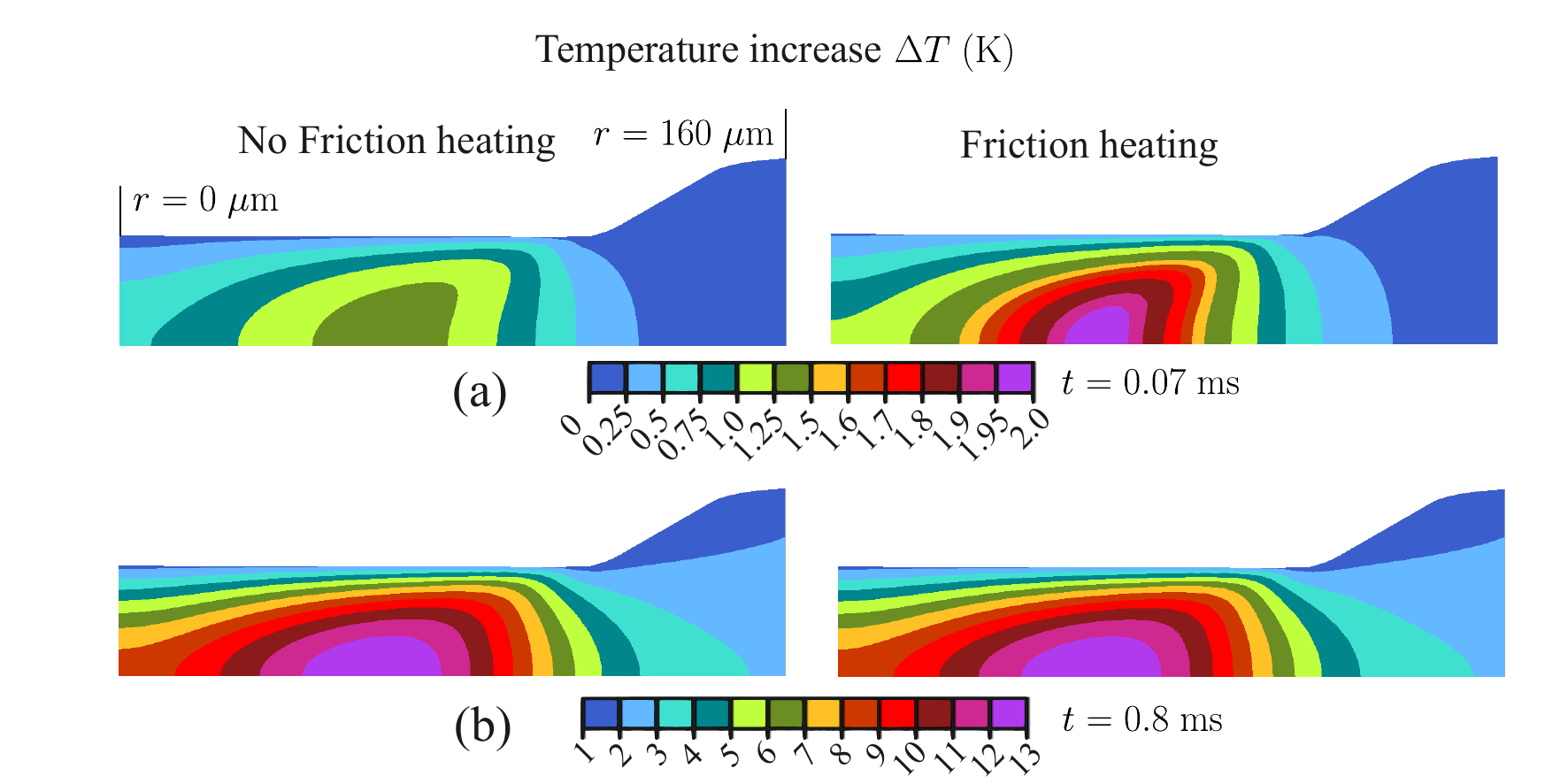}
   \caption{Temperature increase without (left) and  with  (right) friction heating at times (a) $t=0.07\; \mathrm{ms} $  and (b) $t=0.8\; \mathrm{ms}$ for 8,000 RPM.}
   \label{fig:temp_inc_firc_heat_compare}
\end{figure}

The radial temperature distributions in \Cref{fig:temp_profiles} are presented for (a) the diamond-Zr contact surface, (b) the sample midsection, and (c) the average over the thickness. 
A visible increase in temperature profiles is observed till $t=0.6\; \mathrm{ms}$, then they remain steady till $t=1.4\; \mathrm{ms}$, after which the rotation and heating rates reduce.  Due to the high thermal conductivity of diamond, the temperature increase profiles are nearly uniform at the contact surface, reaching a maximum of $\approx 2.2\; \mathrm{K}$ at $r=95\; \mathrm{\mu m}$ and at steady state. The sample midsection shows the highest temperature rise, with a maximum of $\approx 13\; \mathrm{K}$ at $r\approx 60\; \mathrm{\mu m}$, since this region is most isolated from the anvil and is approximately in the middle along the radius of the most heated region.  Average over thickness temperature does not exceed $10\; \mathrm{K} $. As heating ceases, the temperature in the sample drops sharply to near ambient temperature at $t=5\; \mathrm{ms}$.
It is clear from \Cref{fig:temp_inc_firc_heat_compare} that the steady-state temperature distribution in the sample is practically independent of friction heating due to sliding along the inclined diamond surface. 

Adapting simplified analytical solution from \cite{levitas2021resolving} for a shear band,  using $\gamma\simeq \omega r/h$, and neglecting radial flux, we approximately estimate
\begin{align}
   &\Delta T \sim \tau_t \gamma h^2 = \tau_t \omega r h.
       \label{eqn:shear-band}
\end{align}
Eq. (\ref{eqn:shear-band}) shows that the temperature increase is proportional to $\tau_t$, $ \omega$, and $h$, and approximately to a radial sample size.
It allows us to approximately rescale current results for different materials, geometries, and rotation rates. 

\subsection{Implications for the experimental studies}
\label{subsec:Implications}

For quasi-static experiments, there is possibility to collect XRD patterns along the radius and obtain fields of volume fraction of phases, pressure, and elastic radial and hoop strains, all averaged over the sample thickness, and the sample thickness profile after any loading stage. This information was used to 
develop combined experimental-analytical-FEM approaches to 
determine  very heterogeneous  tensorial stress and plastic strain  fields in the sample, friction shear
stress, and volume fraction of phases by fitting the FEM solution to big  experimental data  via solving the inverse problem, so far  for compression in DAC
(\cite{Levitas-etal-NatCom-23,Dhar-Levitas-kinetics-24}) only.
For torsion in dRDAC with a high strain rate and current time resolution threshold of 5 ms (\cite{Yesudhas-rDAC-arxiv-26}), real time data can be collected in a single spot only, with scanning along the radius or diameter before and after torsion only. Therefore, careful design of experiments must be done iteratively based on the best-guess model and its calibration from a few experiments and iterative improvement of the model. To rich maximum strain rates, maximum radius and small initial sample thickness must be chosen.
However, the region close to the edge of the culet is affected by the transition from the flat to conical diamond/sample boundary, the largest gradients of all fields along the sample thickness, lowest pressure, and, potentially, no PT (\Cref{fig:p-q-c_contour_rate-ind} (c)). 
Material points away from the edge of the culet by $(0.5-1)h$ have much lower axial gradients of all fields.   
Too thin  initial sample thickness, after the thickness reduction during torsion, may lead to thicknesses on the order of 10 $\mu m$.
Further torsion of such a sample is dangerous, since it may cause  progressive non-parallelism of two culets, their contact, and fracture of diamonds.

To model behaviour of a sample for a specific material, e.g., for Fe-7\%Mn alloy (\cite{Yesudhas-rDAC-arxiv-26}), first, quasi-static properties must be determined based on the experimental data measured along the radius, e.g., like for Zr in  \cite{Pandey-Levitas-ActaMat-20,Levitas-MRL-23,Levitas-etal-NatCom-23,Dhar-Levitas-kinetics-24} for compression in DAC, but extended for RDAC. In addition to  EoS and  pressure dependence of the elastic moduli of phases, known from the hydrostatic experiments and literature, this includes pressure dependence of the yield strength of phases and static version of the strain controlled kinetic  \Cref{eqn:PT_kinetics-0}.  Strain rate 
dependence of the yield strength of each phase can be determined using the measured real-time evolution of the XRD patterns in single phase regions in  selected material  points at different strain rates and pressures. 
This can be done using   either the line shift method for determining  elastic macrostrain
(\cite{Singh-JAP-93,Singh-JAP-94,hemley-97,Karato-PRB-09,Merkel-JGR-02,Merkel-Sci-06,Immoor-Nat-22})
or line width method based on the  elastic microstrain (\cite{Zhao-Zhang-2007,Singh-broadening-JPCS-06,Liu-JAP-12,Perreault-Ta-JAP-22}).
For RDAC studies, axial diffraction is used, i.e., the beam and load are parallel.  
For this case, the  line width method
is mostly utilized (\cite{Zhao-Zhang-2007,Singh-broadening-JPCS-06,Storm-McMahon-JAP-23,Liu-JAP-12,Perreault-Ta-JAP-22}). 
Despite broad application, it is not well justified. Thus, the theoretical justification of this method must be advanced, and it should be 
made consistent with the more reliable expression for the quasi-static pressure-dependent yield strength  based on the 
radial pressure gradient method (\cite{Pandey-Levitas-ActaMat-20,Levitas-MRL-23}). 

Strain rate dependence of the kinetic equation can be determined from the measured real-time evolution of the XRD patterns in two-phase regions in a single material  point at different strain rates and pressures. Useful information for checking the total increment in $c$ during the torsion can be obtained from XRD patterns by scanning along the radius before and after high-speed torsion increments. 
Then, with all known quasi-static mechanical and transformational properties, limited data points on the strain rate dependence of the yield strength and kinetic equation, and data along the radius before and after high-speed torsion increments, one can develop a combined 
experimental-FEM approach to determine and verify all rate-dependent properties.

Note that for pressures close to $p_{\eps}$ and for high strain rates, PT did not occur in  \cite{Yesudhas-rDAC-arxiv-26} during the torsion but occurred during some time after torsion stops.
This implies that combined plastic strain- and stress-induced PTs occur and a new corresponding theory must be developed and implemented. 
 
 Very useful information comes from \Cref{fig:p-q-c_contour_rate-ind} (a) and \Cref{fig:p-q-c_profile_rate-ind} (a) that pressure varies
 slightly during the torsion for all strain rates, which corresponds to experiments   in  \cite{Yesudhas-rDAC-arxiv-26} for selected points.
 This allows one to collect real-time data on PT kinetics at fixed pressures. However, strain rate varies during the torsion due to thickness reduction. Broader variation of the strain rate can be achieved by changing rotation rate, radius of the spot, and initial sample thickness.  
 
 A small temperature increase during high-strain-rate torsion justifies that HPT in dRDAC is the only dynamic method that avoids coupling strain rate and temperature, which leads to unique experimental data.

\section{Concluding remarks}
\label{sec:Discussion}
In the paper, 

(a) the first model for the coupled viscoplasticity and viscoplastic strain-induced PTs under high pressure is developed at finite strains.

(b) numerical algorithm for the FEM solution  for this model is suggested, with the crucial part of deriving the expressions for the consistent tangent moduli, which was done using two different methods. Even without the PT, we are not aware of such expressions for the finite strains.

(c) Problems on coupled viscoplastic flow and viscoplastic strain-induced $\alpha-\omega$ PT in Zr during torsion under constant load in dRDAC are solved and analyzed.

(d) The problem on the viscoplastic heating and heating due to contact friction is solved, demonstrating that the temperature grows by less than 15 K at 8,000 RPM, justifying that high-speed torsion in dRDAC is the first dynamic testing method with decoupled temperature rise.

(e) Some practical recommendations for a future coupled experimental-FEM approach for determination of all strain rate-dependent material properties and fields are presented.

To summarize, a system of equations for the coupled elasto-viscoplastic material undergoing dynamic phase transformation is developed for finite elastic, plastic, and transformational strains and specified  for Zr. The yield strength depends on pressure and the volume fraction of $\omega$-Zr. Viscoplastic effects were introduced by means of the viscoplastic yield ratio of phases $  R_{vi}\vbr{\dot{q}}= \left(\dot{q}/\dot{q}_0\right)^{n_i}$. For quasi-static loading, the previously well experimentally justified and verified for Zr plastic strain controlled kinetic equation  is utilized. The simplest generalization for fast processes is suggested, motivated by known experiments 
that the   minimum pressure for the plastic strain-induced PT $p_{\eps}$ linearly decreases with an increase in the yield strength, i.e.,
with viscoplastic  ratio $ R_{vi}\vbr{\dot{q}}$. This is consistent with the two-time increase in the steady volume fraction of the hcp phase after torsion at 1,000 RPM compared to the quasi-static experiment in  \cite{Yesudhas-rDAC-arxiv-26}: 

\par
A numerical algorithm for the solution of a system of equations for the viscoplastic regime using the Newton-Raphson method is presented. The system of equations is time-integrated using Backward Euler's method and represented in residual form for this implementation.
Two methods are presented for deriving the tangent stiffness for the developed model. Since the consistency condition used for models without viscoplasticity is not applicable, previous methods for plastic deformation and PT (\cite{feng2017coupled}) could not be employed for this derivation. The consistent tangent stiffness matrix was derived using the same time-integrated residual  \Cref{eqn:sample_system_of_equations} used for the solution of stresses and other state variables. This method ensures preservation of the quadratic rate of convergence of global equilibrium equations using Newton-Raphson (\cite{simo1985consistent,ju1990consistent}). Also, the same Jacobian appears for the coupled system of equations and the consistent tangent stiffness, which makes implementation of consistent tangent stiffness simpler. An alternate method for the derivation of the tangent stiffness was discussed, which uses the finite difference form of the rate constitutive equation along with Taylor's series linearization of time-integrated rate variables. To get an explicit relation for accumulated plastic strain rate, the viscoplastic hardening exponents were assumed to be the same for both phases with their average value. This method was found to give a similar convergence rate as the consistent tangent stiffness. Since we use the same viscoplastic hardening exponents for both phases, the assumption of using averaged hardening exponents is valid for the current model.
\par
An axisymmetric FEM model including geometry, boundary conditions, contacts and mesh for the dRDAC simulation was developed and discussed. The rough anvil sticking contact condition was justified experimentally in \cite{Yesudhas-rDAC-arxiv-26} and used here for the sample-culet contact region. Eight-noded quadratic elements with twist and reduced integration (CGAX8R) were used for the sample undergoing large deformation due to several advantages over other available elements. These elements do not suffer from shear locking, have reduced volumetric locking and zero energy modes, and, if triggered, do not propagate through the mesh, minimizing errors.
\par
Simulations were performed for rate-independent and rate-dependent PT kinetics for three anvil rotation rates: 10, 1,000, and 8,000 RPM, and the distribution of fields of $p$, $\sigma_y$, $q$, $\dot{q}$, $  R_{vi}$, $p_\eps^{dyn} $,  $p-p_\eps^{dyn}$, and $c$ was discussed and compared. A significant increase in yield strength was observed due to viscoplastic hardening at higher anvil rotation rates for both cases. The increase in yield strength  resulted in a smaller reduction of the  thicknesses of a sample, reduced plastic strains, and, consequently, a reduced volume fraction of $\omega$-Zr for the rate-independent kinetics. Dynamic PT kinetics significantly accelerated PT with increased strain rates, more than it was slowed down by the reduced  plastic strain.   Averaged over the thickness profiles for fields of $\dot{q}$, $q$, and $p$ for all cases did not change significantly with rotation angle.    
The solution of the problem on the viscoplastic heating and heating due to contact friction demonstrated the temperature growth of less than 15 K at 8,000 RPM, justifying that high-speed torsion in dRDAC is the first high-strain-rate testing method  decoupled from the temperature rise.
Various suggestions for the future coupled experimental-FEM approach to determine all strain rate-dependent material properties and fields are suggested.

\section*{Acknowledgements}
\phantomsection
The support of ARO (W911NF2420145), NSF (DMR-2246991 and CMMI-2519764), and Iowa State University (Murray Harpole Chair in Engineering) is gratefully acknowledged.

\clearpage
\bibliographystyle{elsarticle-harv}

\bibliography{References}

\clearpage
\appendix
\section{}

\subsection{Derivatives for the Jacobian of the  system of equations for a sample}
\label{subsec:Sample system of equations derivatives for Jacobian}

For calculating the Jacobian matrix $J_{NR}$ in 
\Cref{eqn:consistent_tangent_final} we require the derivatives of the residual system of equations $\bs{g}\sbr{\bs{z}\tdtnp}=0$  in \Cref{eqn:dz_deps} and  \Cref{eqn:sample_system_of_equations} with respect to the solution variables $\bs{z}\tdtnp=\vbr{\Betdt,\bsigtdt,\qdottdt,\ctdt}$.
Note that when taking the derivative with respect to symmetric tensors, the resulting derivative is symmetrized with respect to the indices of that symmetric tensor. For example, the derivative of $\bs{g}_1$ with respect to $\Betdt$,  $\frac{\pd g_{1\rbr{ij}}}{\pd B\tdtnp_{e\rbr{kl}}}$,  has symmetry with respect to the indices $k$ and $l$. 

\subsubsection{\texorpdfstring{$g_1$ derivatives}{g1 derivatives}}
\label{subsubsec:g1 derivatives}

For the kinematic equation $\bs{g}_1\vbr{\Betdt,\bsigtdt,\qdottdt,\ctdt}$ we have
\begin{equation}
     \frac{\pd g\tdtnp_{1\rbr{i j}}}{\pd B\tdtnp_{e\rbr{k l}}}=\frac{\pd B\tdtnp_{e \rbr{ij}}}{\pd B\tdtnp_{e \rbr{kl}}}-2 \Delta t \frac{\pd}{\pd B\tdtnp_{e \rbr{kl}}}\left(d_{i p} B\tdtnp_{e\rbr{p j}}\right)_s+\Delta t \frac{\pd}{\pd B\tdtnp_{e \rbr{kl}}} \rbr{\left(2 B\tdtnp_{e \rbr{ip}}+I_{i p}\right) D_{i \rbr{pj}}\vbr{\bsigtdt,\qdottdt,\ctdt} }  \;.\label{eqn:dg1_dBetdt_unsolved}  
\end{equation}    
Here the derivative of $\Betdt$ with respect to itself is the fourth-order symmetric identity tensor
\begin{equation}
   \frac{\pd B\tdtnp_{e\rbr{i j}}}{\pd B\tdtnp_{{e \rbr{kl}}}}=\idenfthsym_{i j k l}=\frac{1}{2}\left(\delta_{i k} \delta_{j l} + \delta_{i l} \delta_{j k}\right)\; .\label{eqn:dBetdt_dBetdt}
\end{equation}
Using \Cref{eqn:dBetdt_dBetdt} and product rule for evaluating derivative of $\left(d_{i p} B\tdtnp_{e\rbr{p j}}\right)_s$ with respect to $\Betdt$, we have
\begin{align}
   \frac{\pd\left(d_{i p} B\tdtnp_{e \rbr{p j}}\right)_s}{\pd B\tdtnp_{e \rbr{kl}}} & =\frac{1}{2} \frac{\pd}{\pd B\tdtnp_{e \rbr{kl}}}\left(d_{i p} B\tdtnp_{e\rbr{p j}}+d_{j p} B\tdtnp_{e\rbr{p i}}\right) \nn\\
   & =\frac{1}{2}\left(d_{i p} \idenfthsym_{p j k l}+d_{j p} \idenfthsym_{p i k l}\right). \label{eqn:dg1dsig2}
\end{align}
For the derivative in the final term in \Cref{eqn:dg1_dBetdt_unsolved}, we obtain
\begin{align}
   \frac{\pd}{\pd B\tdtnp_{e \rbr{kl}}} \rbr{ \left(2 B\tdtnp_{e \rbr{ip}}+I_{i p}\right)  D_{i\rbr{pj}} } =\frac{\pd\left(2 B\tdtnp_{e \rbr{ip}}+I_{i p}\right)}{\pd B\tdtnp_{e \rbr{kl}}} D_{i \rbr{pj}}
   =2 \idenfthsym_{i p k l}D_{i \rbr{pj}} \;. \label{eqn:dg1dsig3}
\end{align}
Utilizing \Cref{eqn:dBetdt_dBetdt,eqn:dg1dsig2,eqn:dg1dsig3} in \Cref{eqn:dg1_dBetdt_unsolved},  we summarize
\begin{equation}
   \frac{\pd g\tdtnp_{1 \rbr{i j}}}{\pd B\tdtnp_{_{e \rbr{kl}}}}=\idenfthsym_{i j k l}-\Delta t\left(d_{i p} \idenfthsym_{p j k l}+d_{j p} \idenfthsym_{p i k l}\right)+2  \idenfthsym_{i p k l}\left(\sqrt{\frac{3}{2}} \qdottdt\;n\tdtnp_{pj}\Delta t+\frac{1}{3} \bar{\eps}_{t 0} \delta_{pj} \left(\ctdt-\ct\right)\right)\;. \label{eqn:dg1_dBetdt} 
\end{equation}
For derivatives of $\bs{g}_1\rbr{\Betdt,\bsigtdt,\qdottdt,\ctdt}$ with respect to $\bsigtdt$, we have
\begin{equation}
     \frac{\pd g\tdtnp_{1\rbr{i j}}}{\pd \sig\tdtnp_{k l}} 
                   =\frac{\pd}{\pd \sigtdt_{k l}}\rbr{\left(2 B\tdtnp_{e \rbr{ip}}+I_{i p}\right) D_{i\rbr{p j}} \Delta t }
                   =\Delta t\left(2 B\tdtnp_{e \rbr{ip}}+I_{i p}\right) \frac{\pd}{\pd \sigtdt_{k l}}\left(\sqrt{\frac{3}{2}} \qdottdt \; n\tdtnp_{pj}\right) \;. \label{eqn:dg1_dsig_unsolved}  
\end{equation}
For the derivative of the direction of the deviatoric stress tensor $\bsigdevtdt$ with respect to stress, we evaluate
\begin{equation}
    \frac{\pd \; n\tdtnp_{p j}}{\pd \sigtdt_{k l}}=\frac{\pd}{\pd \sigtdt_{k l}} \left(\frac{s\tdtnp_{p j}}{\sqrt{s\tdtnp_{m n} s\tdtnp_{n m}}}\right)=\frac{1}{\sqrt{s\tdtnp_{m n} s\tdtnp_{n m}}} \frac{\pd s\tdtnp_{p j}}{\pd \sigtdt_{k l}}+s\tdtnp_{p j} \frac{\pd}{\pd \sigtdt_{k l}}\left(\frac{1}{\sqrt{s\tdtnp_{m n} s\tdtnp_{n m}}}\right)\;. \label{eqn:dndsig_unsolved}
\end{equation}
The derivatives of the deviatoric stress tensor $\bsigdevtdt$ with respect to stress $\bsigtdt$ is: 
\begin{equation}
   \frac{\pd s\tdtnp_{p j}}{\pd \sigtdt_{k l}}=\frac{\pd}{\pd \sigtdt_{k l}}\left(\sigtdt_{p j}-\delta_{p j} \frac{\sigtdt_{q q}}{3}\right) =\idenfthsym_{p j k l}-\frac{1}{3}\delta_{p j} \delta_{kl}=\idenfthsym_{p j k l}-\frac{1}{3} \mathbb{I}_{pkjl} \;;\label{eqn:dsdsig}
\end{equation}
\begin{equation}   
   \frac{\pd}{\pd \sigtdt_{k l}}\left(\frac{1}{\sqrt{s\tdtnp_{m n} s\tdtnp_{n m}}}\right)=-\frac{1}{2\left(s\tdtnp_{m n} s\tdtnp_{n m}\right)^{3 / 2}} \frac{\pd}{\pd \sigtdt_{k l}}\left(s\tdtnp_{m n} s\tdtnp_{n m}\right) 
    =-\frac{1}{\left(s\tdtnp_{m n} s\tdtnp_{nm}\right)^{3 / 2}} \left(s\tdtnp_{m n} \frac{\pd s\tdtnp_{n m}}{\pd \sigtdt_{k l}}\right). \label{eqn:d1bysqrtsddotsdsig}
\end{equation}
Substituting \Cref{eqn:dsdsig} in above expression, we have
\begin{align}  
    \frac{\pd}{\pd \sigtdt_{k l}}\left(\frac{1}{\sqrt{s\tdtnp_{m n} s\tdtnp_{n m}}}\right)& =-\frac{s\tdtnp_{m n}}{\left(s\tdtnp_{m n} s\tdtnp_{n m}\right)^{3 / 2}}\left(\delta_{n k} \delta_{m l}-\frac{1}{3} \delta_{n m} \delta_{k l}\right) \nn \\
    &=\frac{-s\tdtnp_{l k}+\frac{1}{3} s\tdtnp_{m m} \delta_{k l}}{\rbr{s\tdtnp_{m n} s\tdtnp_{n m}}^{3/2}}=-\frac{s\tdtnp_{l k}}{\rbr{s\tdtnp_{m n} s\tdtnp_{n m}}^{3/2}}\;. \label{eqn:d1bysqrtssdsig}
\end{align}
Since the trace of the deviatoric stress tensor is zero, i.e., $s\tdtnp_{m m}=0$. 
Substituting \Cref{eqn:dsdsig,eqn:d1bysqrtssdsig} in \Cref{eqn:dndsig_unsolved} and using definition of $\bs{n}$, we derive
\begin{equation}
     \frac{\pd \; n\tdtnp_{p j}}{\pd \sigtdt_{k l}}=\frac{1}{\sqrt{s\tdtnp_{m n} s\tdtnp_{n m}}}\left(\idenfthsym_{p j k l}-\frac{1}{3} \mathbb{I}_{pk j l}-n\tdtnp_{pj}n\tdtnp_{lk}\right)\;. \label{eqn:dndsig} 
\end{equation}
Using \Cref{eqn:dndsig} in \Cref{eqn:dg1_dsig_unsolved} we get
\begin{equation}  
   \frac{\pd g_{1 \rbr{i j}}}{\pd \sigtdt_{k l}}=\Delta t\left(2 B\tdtnp_{e \rbr{ip}}+I_{i p}\right) \sqrt{\frac{3}{2}} \qdottdt \frac{1}{\sqrt{s\tdtnp_{m n} s\tdtnp_{n m}}}\left(\idenfthsym_{p j k l}-\frac{1}{3} \mathbb{I}_{pk j l}-n\tdtnp_{pj}n\tdtnp_{lk}\right)\;. \label{eqn:dg1dsig}
\end{equation}
The derivative of $g_1\vbr{\Betdt,\bsigtdt,\qdottdt,\ctdt}$ with respect to $\qdottdt$ and $\ctdt$ are straightforward to evaluate:
\begin{align}
     &\frac{\pd g_{1 \rbr{i j}}}{\pd \qdottdt}=\Delta t\left(2 B\tdtnp_{e \rbr{ip}}+I_{i p}\right) \sqrt{\frac{3}{2}} n\tdtnp_{p j} \,; \\ 
   &\frac{\pd g_{1 \rbr{i j}}}{\pd \ctdt}=\left(2 B\tdtnp_{e \rbr{i p}}+\delta_{i p}\right) \frac{\bar{\eps}_{t 0}}{3} I_{p j}\,. 
\end{align}

\subsubsection{\texorpdfstring{$g_2$}{g2} derivatives}
\label{subsubsec: g2 derivatives}

Derivative of $g_2\vbr{\Betdt,\ctdt}$ with respect to $\Betdt$ is evaluated as follows
\begin{align}
  & \frac{\pd g_{2 \rbr{i j}}}{\pd B\tdtnp_{{e \rbr{kl}}}} = -\frac{\pd}{\pd B\tdtnp_{{e \rbr{kl}}}}\left(J^{-1}\left(2 B\tdtnp_{e\rbr{i p}}+I_{i p}\right) \frac{\pd \Psi_s\vbr{\Betdt,\ctdt}}{\pd B\tdtnp_{e\rbr{p j}}}\right) \nn \\
   &=-\frac{\pd J^{-1}}{\pd B\tdtnp_{e \rbr{kl}}}\left(2 B\tdtnp_{e \rbr{ip}}+I_{i p}\right) \frac{\pd \Psi_s\vbr{\Betdt,\ctdt}}{\pd B_{e\rbr{p j}}}-J^{-1}\left[\frac{\pd}{\pd B\tdtnp_{e \rbr{kl}}}\left(2 B\tdtnp_{e \rbr{ip}}+I_{i p}\right) \frac{\pd \Psi_s\vbr{\Betdt,\ctdt}}{\pd B_{e\rbr{p j}}}\right. \nn \\
   &\quad \left.+\left(2 B\tdtnp_{e \rbr{ip}}+I_{i p}\right) \frac{\pd}{\pd B\tdtnp_{e\rbr{kl}}}\left(\frac{\pd \Psi_s\vbr{\Betdt,\ctdt}}{\pd B\tdtnp_{e \rbr{pj}}}\right)\right]\;. \label{eqn:dg2sbe_unsolved}
\end{align}
The derivative of the strain energy function $\Psi_s\vbr{\Betdt,\ctdt}$ in \Cref{eqn:sample_helmholtz_free_energy} with respect to $\Betdt$ is:
\begin{align}
   \frac{\pd \Psi_s\vbr{\Betdt,\ctdt}}{\pd B\tdtnp_{e\rbr{ij}}}&=\frac{\left(\lambda_e+2 G\right)}{2} \frac{\pd I_1^2}{\pd B\tdtnp_{e\rbr{ij}}}-2 G \frac{\pd I_2}{\pd B\tdtnp_{e\rbr{ij}}}+\left(\frac{l+2 m}{3}\right) \frac{\pd I_1^3}{\pd B\tdtnp_{e\rbr{ij}}}-2 m \frac{\pd I_1 I_2}{\pd B\tdtnp_{e\rbr{ij}}}+n_e \frac{\pd I_3}{\pd B\tdtnp_{e\rbr{ij}}} \nn\\ 
   &= \lambda_e I_1 \delta_{i j}+2 G B_{e\rbr{i j}}+l I_1^2 \delta_{i j}+2 m\left(I_1 B_{e\rbr{{i j}}}-I_2 \delta_{i j}\right)+n_e \frac{\pd I_3}{\pd B_{e\rbr{i j}}}\;.\label{eqn:dpsi_dBetdt}  
\end{align}
Derivatives of invariants of $\Betdt$ with respect to $\Betdt$ in \Cref{eqn:dpsi_dBetdt} are provided in \Cref{eqn:invariant_derivatives}. 
The second derivative of the strain energy function $\Psi_s\vbr{\Betdt,\ctdt}$ with respect to $\Betdt$ is evaluated using \Cref{eqn:dpsi_dBetdt} as follows
\begin{align}
   \text{}\frac{\pd}{\pd B_{e\rbr{k l}}}\left(\frac{\pd \Psi_s\vbr{\Betdt,\ctdt}}{\pd B_{e\rbr{i j}}}\right)&=\frac{\pd}{\pd B_{e\rbr{k l}}}\left(\lambda_e I_1 \delta_{i j}+2 G B_{e\rbr{i j}}+l I_1^2 \delta_{i j}\right.\nn \\
   & \quad \left.+2 m\left(I_1 B_{e\rbr{i j}}-I_2 \delta_{i j}\right)+n_e \frac{\pd I_3}{\pd B_{e\rbr{i j}}}\right)\nn\\
   & =\lambda_e \delta_{i j} \delta_{k l}+2 G \idenfthsym_{i j k l}+2 l I_1 \delta_{i j} \delta_{k l}+2 m\left(\left(\delta_{i j} B_{e\rbr{k l}}+I_1 \idenfthsym_{i j k l}\right)\right.\nn\\
   & \quad \left.-\left(I_1 \delta_{i j}-B_{e\rbr{i j}}\right) \delta_{k l}\right)+n_e \frac{\pd}{\pd B_{e\rbr{k l}}}\left(\frac{\pd I_3}{\pd B_{e\rbr{i j}}}\right)\,,
\end{align}
where the second derivative of the third invariant of $\Betdt$ with respect to $\Betdt$ is 
\begin{equation}
   \frac{\pd }{\pd B\tdtnp_{e\rbr{kl}}}\rbr{\frac{\pd I_3}{\pd B\tdtnp_{e\rbr{ij}}}}= B\tdtnp_{e \rbr{i p}} \idenfthsym_{p j k l}+\idenfthsym_{ipkl}B_{e\rbr{p j}}-\idenfthsym_{i j k l} I_1-B\tdtnp_{e\rbr{i j}} \delta_{k l}+\delta_{i j}\left(\delta_{k l} I_1-B\tdtnp_{e \rbr{k l}}\right)\;. \label{eqn:d2I3dBe2}
\end{equation}
Hence, substituting \Cref{eqn:dpsi_dBetdt,eqn:d2I3dBe2,eqn:d1byJdBe} in \Cref{eqn:dg2sbe_unsolved}, we obtain the final expression for the derivative of $g_2\vbr{\Betdt,\ctdt}$ with respect to $\Betdt$. 
The derivative of $g_2$ with respect to $\bsigtdt$ and $\qdottdt$ are straightforward to evaluate 
\begin{align}
     &\frac{\pd g_{2\rbr{ij}}}{\pd \sig\tdtnp_{kl}}=\idenfthsym_{i j k l}\;; \label{eqn:dg2dsg} \\
   \text{} \quad  &\frac{\pd g_{2\rbr{ij}}}{\pd \qdottdt}=0\;. \label{eqn:dg2dqdot}
\end{align}
For deriving the derivative of $g_2$ with respect to $\ctdt$, we use $ \frac{\pd \Psi_s\vbr{\Betdt,\ctdt}}{\pd B\tdtnp_e}$ from \Cref{eqn:dpsi_dBetdt} and the linear mixture rule \Cref{eqn:linear_mixture_rule} for all constants in the strain energy function $\Psi_s\vbr{\Betdt,\ctdt}$ to obtain 
\begin{align}
 &   \frac{\pd g_{2\rbr{ij}}}{\pd \ctdt}=0-J^{-1}(2 B\tdtnp_{e \rbr{ip}}+\delta_{ip}) \frac{\pd}{\pd \ctdt}\left(\frac{\pd \Psi_s\vbr{\Betdt,\ctdt}}{\pd B\tdtnp_{e \rbr{pj}}}\right)\nn \\ 
   &=-J^{-1}\left(2 B\tdtnp_{e \rbr{ip}}+\delta_{ip}\right) {\left[\left(\lambda_{e2}-\lambda_{e 1}\right) I_1 \delta_{pj}+2\left(G_2-G_1\right) B\tdtnp_{e \rbr{pj}}+\left(l_2-l_1\right) I_1^2 \delta_{pj}\right.} \nn\\ 
   & \left. -2\left(m_2- m_1\right) \left(\delta_{pj} I_2 -I_1 B\tdtnp_{e \rbr{pj}}\right)+\rbr{n_{e2}-n_{e1}}\left( \rbr{B\tdtnp_e}^2_{pj} -I_1 B\tdtnp_{e \rbr{pj}}+I_2 \delta_{pj}\right)\right]\;. 
\end{align}

\subsubsection{\texorpdfstring{$g_3$}{g3} derivatives}
\label{subsubsec:g3 derivatives}

The derivative of $g_3\vbr{\bsigtdt,\qdottdt,\ctdt}$ with respect to $\Betdt$ is zero since the $g_3$ is independent of $\Betdt$:
\begin{equation}
     \frac{\pd g_3}{\pd B\tdtnp_{e\rbr{ij}}}=0  \;.
\end{equation}
We obtain the derivative of $g_3$ with respect to $\bsigtdt$ by applying derivation similar to that used for result in \Cref{eqn:d1bysqrtssdsig}:
\begin{equation}
   \frac{\pd g_3}{\pd \sigma\tdtnp_{ij}}=\sqrt{\frac{3}{2}} n\tdtnp_{ij}+\frac{\delta_{i j}}{3}\left(c b_{p 2}R_{v2}+(1-c) b_{p 1}R_{v1}\right)\;. \nn  
\end{equation}
We will have two cases for the derivative of $g_3$ with respect to $\qdottdt$ since $R_v$ has different expressions for $\qdottdt>1$ and $\qdottdt<1$. 
\begin{align}
   \text{for $\qdottdt \geqslant 1$}\quad  &\frac{\pd g_3}{\pd \qdottdt}=-\left(c \rbr{\sig_{y02}+b_{p2}p}  \rbr{\qdottdt}^{n_2-1} n_2+(1-c) \rbr{\sig_{y01}+b_{p1}p}  \rbr{\qdottdt}^{n_1-1} n_1\right) \;;   \\
   \text{for $\qdottdt < 1$} \quad  &\frac{\pd g_3}{\pd \qdottdt}=0 \;.\nn 
\end{align}
The derivative of $g_3$ with respect to $\ctdt$ is straightforward to evaluate:
\begin{equation}
   \frac{\pd g_3}{\pd \ctdt}=-\sigtdt_{y p 2}R_{v2}+\sigtdt_{y_{p 1}}R_{v1}  \;.
\end{equation}

\subsubsection{\texorpdfstring{$g_4$ derivatives}{g4 derivatives}}
\label{subsubsec:g4 derivatives}
Introducing $\bar{\sigma}_y\vbr{\ctdt,\qdottdt}=c\sig_{y01}R_{v1}\vbr{\qdottdt}+(1-c)\sig_{y02}R_{v2}\vbr{\qdottdt}$ and $\bar{p}_d^{dyn}=\rbr{p-p_{\eps}^{dyn}}/\rbr{p_h-p_{\eps}^{st}}$, the kinetic equation $g_4\vbr{\bsigtdt,\qdottdt,\ctdt}$ can be written as 
\begin{equation}
   g_4\vbr{\bsigtdt,\qdottdt,\ctdt}=\rbr{\ctdt - \ct} - \frac{k \qdottdt \Delta t\left(1-\ctdt\right) \bar{p}_d^{dyn}\vbr{p,\qdottdt}\sig_{y02}R_{v2}\vbr{\qdottdt}}{\bar{\sigma}_y\vbr{\ctdt,\qdottdt}} \;.\label{eqn:g4_for_derivatives}
\end{equation}
The derivative of $g_4\vbr{\bsigtdt,\qdottdt,\ctdt}$ with respect to $\Betdt$ is zero since the $g_4$ is independent of $\Betdt$:
\begin{equation}
     \frac{\pd g_4}{\pd B\tdtnp_{e\rbr{ij}}}=0\;.
\end{equation}
The derivative of $g_4\vbr{\bsigtdt,\qdottdt,\ctdt}$ with respect to $\bsigtdt$ is
\begin{equation}
     \frac{\pd g_4}{\pd \sigma\tdtnp_{ij}}=-\frac{k \qdottdt \Delta t(1-\ctdt)\sig_{y02}R_{v2}\vbr{\qdottdt}}{\bar{\sigma}_y\vbr{\ctdt,\qdottdt}} \frac{\pd\bar{p}_d^{d y n}\vbr{p,\qdottdt}}{\pd \sigma\tdtnp_{ij}} \;.
\end{equation}
The derivative of $\bar{p}_d^{dyn}\vbr{p,\qdottdt}$ with respect to $\bsigtdt$ is
\begin{equation}
     \frac{\pd \bar{p}_d^{dy n}\vbr{p,\qdottdt}}{\pd \sigma\tdtnp_{ij}}=\frac{\pd}{\pd \sigma\tdtnp_{ij}}\left(\frac{p\tdtnp-p_{\eps}^{dy n}}{p_h-p_{\eps}^{s t}}\right)=\frac{-\delta_{i j}}{3\left(p_h-p_{\eps}^{s t}\right)}\;,  
\end{equation}
giving
\begin{equation}
     \frac{\pd g_4}{\pd \sigma\tdtnp_{ij}}=\frac{k \qdottdt \Delta t\left(1-c\tdtnp\right) \sig_{y02}R_{v2}\vbr{\qdottdt} \delta_{i j}}{3 \bar{\sigma}_y \rbr{p_h-p_{\eps}^{s t}}}\;.  \label{eqn:dg4dsig} 
\end{equation}
The derivative of $g_4$ with respect to $\qdottdt$ is
\begin{align}
     \frac{\pd g_4}{\pd \qdottdt}&=-k \Delta t\left(1-c\tdtnp\right) \frac{\pd}{\pd \qdottdt}\left(\frac{\qdottdt\; \bar{p}_d^{dy n}\vbr{p,\qdottdt} \sig_{y02}R_{v2}\vbr{\qdottdt}}{\bar{\sigma}_y\vbr{\qdottdt,\ctdt}}\right) \nn \\ 
   &=-k \Delta t\left(1-c\tdtnp\right)\left(\qdottdt \bar{p}_d^{dy n} \sig_{y02}R_{v2}\vbr{\qdottdt} \frac{\pd}{\pd \qdottdt}\left(\frac{1}{\bar{\sigma}_y\vbr{\qdottdt,\ctdt}}\right)\right.\nn \\
   & \qquad\left.+\frac{1}{\bar{\sigma}_y\vbr{\qdottdt,\ctdt}} \frac{\pd}{\pd \qdottdt}\left(\qdottdt \bar{p}_d^{dy n}\vbr{p,\qdottdt} \sig_{y02}R_{v2}\vbr{\qdottdt}\right)\right) \;.\label{eqn:dg4dqdot_unsolved}
\end{align}
\begin{equation}
   \frac{\pd}{\pd \qdottdt}\left(\frac{1}{\bar{\sigma}_y\vbr{\qdottdt,\ctdt}}\right)=-\frac{1}{\bar{\sigma}_y^2} \frac{\pd\bar{\sigma}_y\vbr{\qdottdt,\ctdt}}{\pd \qdottdt}\; \rightarrow \nn
\end{equation}
\begin{equation}
\begin{aligned}
   \text{for $\qdottdt \ge 1$}\quad \frac{\pd}{\pd \qdottdt}\left(\frac{1}{\bar{\sigma}_y\vbr{\qdottdt,\ctdt}}\right)&=-\frac{1}{\bar{\sigma}_y^2}\left(\ctdt \sigma_{y 01}(\qdottdt)^{n_1-1} n_1+(1-\ctdt) \sigma_{y 0 2}(\qdottdt)^{n_2-1} n_2\right)\;;  \\ 
   \text{for $\qdottdt < 1$}\quad \frac{\pd}{\pd \qdottdt}\left(\frac{1}{\bar{\sigma}_y\vbr{\qdottdt,\ctdt}}\right)&=0 \;.
   \end{aligned}
   \label{eqn:d1bysigybardqdot}
\end{equation}
Next,
\begin{align}
     &\frac{\pd}{\pd \qdottdt}\left(\qdottdt \; \bar{p}_d^{d y n}\vbr{p\tdtnp,\qdottdt} \sig_{y02}R_{v2}\vbr{\qdottdt}\right)=\bar{p}_d^{d y n}\vbr{p\tdtnp,\qdottdt} \sig_{y02}R_{v2}\vbr{\qdottdt}\nn \\
   &\qquad +\qdottdt\left(\sig_{y02}R_{v2}\vbr{\qdottdt} \frac{\pd \bar{p}_d^{d y n}\vbr{p\tdtnp,\qdottdt}}{\pd \qdottdt}+\bar{p}_d^{d y n}\vbr{p\tdtnp,\qdottdt} \frac{\pd\sig_{y02}R_{v2}\vbr{\qdottdt}}{\pd \qdottdt} \right)\;. 
\end{align}
We  have two cases for the derivative of $\bar{p}_d^{dyn}$ with respect to $\qdottdt$:
\begin{equation}
\begin{aligned}
   \text{for $\qdottdt\geq 1$}\quad  \frac{\pd \bar{p}_d^{d y n}\vbr{p\tdtnp,\qdottdt}}{\pd \qdottdt}&=\frac{\pd}{\pd \qdottdt}\left(\frac{p-\left(p_h -\rbr{p_h- p_{\eps}^{s t}}\rbr{\qdottdt}^{n 1}\right) }{p_h-p_{\eps}^{s t}}\right)= n_1 \rbr{\qdottdt}^{n_1-1}\;; \\
    \text{for $\qdottdt< 1$}\quad \frac{\pd \bar{p}_d^{d y n}\vbr{p\tdtnp,\qdottdt}}{\pd \qdottdt}&=0 \;. 
\end{aligned}\label{eqn:dpdyn_dqdot}
\end{equation}
Similarly, 
\begin{equation}
\begin{aligned}
   \text{for $\qdottdt\geq 1$}\quad \frac{\pd \sig_{y02}R_{v2}\vbr{\qdottdt}}{\pd \qdottdt}&=\sigma_{y 02} \rbr{\qdottdt}^{n_2-1} n_2 \;;\\
   \text{for $\qdottdt< 1$}\quad \frac{\pd \sig_{y02}R_{v2}\vbr{\qdottdt}}{\pd \qdottdt}&=0 \;.
\end{aligned}
\end{equation}
The derivative of $g_4$ with respect to $\ctdt$ is
\begin{equation}
   \frac{\pd g_4}{\pd \ctdt}=1-k \;\qdottdt \;\Delta t \;\sig_{y02}R_{v2}\vbr{\qdottdt} \;\bar{p}_d^{dy n}\vbr{p,\qdottdt} \frac{\pd}{\pd c}\left(\frac{1-\ctdt}{\bar{\sigma}_y\vbr{\ctdt, \qdottdt}}\right) \;.\label{eqn:dg4dc_unsolved}
\end{equation}
The expression for the derivative in \Cref{eqn:dg4dc_unsolved} can be evaluated using the chain rule as follows
\begin{align}
     \frac{\pd}{\pd \ctdt}\left(\frac{1-\ctdt}{\bar{\sigma}_y\vbr{\ctdt, \qdottdt}}\right)&=(1-\ctdt) \frac{\pd}{\pd \ctdt}\left(\frac{1}{\bar{\sigma}_y\vbr{\ctdt, \qdottdt}}\right)+\frac{1}{\bar{\sigma}_y} \frac{\pd}{\pd \ctdt}(1-\ctdt) \nn \\
   &=(1-c)\left(\frac{-1}{\bar{\sigma}_y^2}\right)\left(\sigma_{y0 1}R_{v1}-\sigma_{y0 2}R_{v2}\right)-\frac{1}{\bar{\sigma}_y} \;. \label{eqn:dg4dc_d1}
\end{align}
Substituting \Cref{eqn:dg4dc_d1} in \Cref{eqn:dg4dc_unsolved} and some simplification gives
\begin{equation}
     \frac{\partial g_4}{\partial c}=1+\frac{k \dot{q} \Delta t \sigma_{y 01} R_{v 1} \sigma_{y 02} R_{v 2} \bar{p}_d^{d y n}}{\bar{\sigma}_y^2} \;. \label{eqn:dg4dc_final} 
\end{equation}

\subsubsection{Assembly of Jacobian matrix}
\label{subsubsec:Assembly of Jacobian matrix}

The solution variables $\bs{z}=\sbr{\Betdt,\bsigtdt,\qdottdt,\ctdt}$ are constructed as follows
\begin{equation}
\bs{z}_{1\times14}=\sbr{B_{e11}\; B_{e22}\; B_{e33}\; B_{e12}\; B_{e13}\; B_{e23}\; \sigma_{11}\; \sigma_{22}\; \sigma_{33}\; \sigma_{12}\; \sigma_{13}\; \sigma_{23}\; \qdottdt\; \ctdt} \;.\label{eqn:z_array}
\end{equation}
Note that the shear components of $\Betdt$ and $\bsigtdt$ in \Cref{eqn:z_array} are the symmetric shear components, $B^{sym}_{e12}=\frac{1}{2}\rbr{B_{e12}+B_{e21}}$ and $\sigma^{sym}_{12}=\frac{1}{2}\rbr{\sigma_{12}+\sigma_{21}}$, respectively. This is important when considering the derivatives with respect to symmetric shear components in the Jacobian matrix. Hence, for example, the derivative of $\bs{g}_1$ with respect to $B_{e12}^{sym}$ is:
\begin{equation}
\frac{\pd g_{1\rbr{i j}}}{\pd B_{e12}^{s y m}}  =\frac{\pd g_{1\rbr{i j}}}{\pd B_{e12}} \frac{\pd B_{e12}}{\pd B_{e12}^{s y m}}+\frac{\pd g_{1\rbr{i j}}}{\pd B_{e21}} \frac{\pd B_{e21}}{\pd B_{e12}^{s y m}} 
 =\frac{\pd g_{1\rbr{i j}}}{\pd B_{e12}}+\frac{\pd g_{1\rbr{i j}}}{\pd B_{e21}}\;.
\end{equation}
The Jacobian matrix is assembled as follows 
\begin{equation}
   {J_{NR}}=\begin{bmatrix}
       \rbr{\frac{\pd \bs{g}_1}{\pd \Betdt}}_{6\times6} & \rbr{\frac{\pd \bs{g}_1}{\pd \bsigtdt}}_{6\times6} & \rbr{\frac{\pd \bs{g}_1}{\pd \qdottdt}}_{6\times1} & \rbr{\frac{\pd \bs{g}_1}{\pd \ctdt}}_{6\times1} \\
       \rbr{\frac{\pd \bs{g}_2}{\pd \Betdt}}_{6\times6} & \rbr{\frac{\pd \bs{g}_2}{\pd \bsigtdt}}_{6\times6} & \rbr{\frac{\pd \bs{g}_2}{\pd \qdottdt}}_{6\times1} & \rbr{\frac{\pd \bs{g}_2}{\pd \ctdt}}_{6\times1} \\
       \rbr{\frac{\pd g_3}{\pd \Betdt}}_{1\times6} & \rbr{\frac{\pd g_3}{\pd \bsigtdt}}_{1\times6} & \rbr{\frac{\pd g_3}{\pd \qdottdt}}_{1\times1} & \rbr{\frac{\pd g_3}{\pd \ctdt}}_{1\times1} \\
       \rbr{\frac{\pd g_4}{\pd \Betdt}}_{1\times6} & \rbr{\frac{\pd g_4}{\pd \bsigtdt}}_{1\times6} & \rbr{\frac{\pd g_4}{\pd \qdottdt}}_{1\times1} & \rbr{\frac{\pd g_4}{\pd \ctdt}}_{1\times1}
   \end{bmatrix}_{14\times14}\;. \label{eqn:jacobian_matrix}
\end{equation}

\subsection{Derivatives for the sample consistent tangent stiffness}
\label{subsec:Derivatives for sample consistent tangent stiffness}
By definition,
\begin{equation}
     \frac{\pd g_{1\rbr{ij}}}{\pd \eps_{kl}}=-\frac{\pd \eps_{ij}}{\pd \eps_{kl}}-2 \frac{\pd}{\pd \eps_{kl}}(\bepstdt \cdot \Betdt)_{s\rbr{ij}} \;. 
\end{equation}
Since
\begin{gather}
   \frac{\pd \eps_{ij}}{\pd \eps_{kl}}=\idenfthsym_{ijkl} \;; \\
   \frac{\pd}{\pd \eps_{kl}}\left(\beps\cdot \Betdt\right)_{s\rbr{ij}}=\frac{1}{2} \frac{\pd}{\pd \eps_{k l}}\left(\eps_{i p} B_{e\rbr{p j}}+\eps_{j p} B_{e\rbr{p i}}\right)=\frac{1}{2}\left(\idenfthsym_{i p k l} B_{e\rbr{p j}}+\idenfthsym_{j p k l} B_{e\rbr{p i}}\right) \,,  
\end{gather}
we have
\begin{equation}
   \frac{\pd g_{1\rbr{ij}}}{\pd \eps_{kl}}=-\idenfthsym_{i j k l}-\left(\idenfthsym_{i p k l} B_{e\rbr{p j}}+\idenfthsym_{j p k l} B_{e\rbr{p i}}\right) \;.\label{eqn:dg1deps}
\end{equation}

\subsubsection{Consistent tangent evaluation}
\label{subsubsec:Consistent tangent evaluation}
Matrix dimensions of terms in \Cref{eqn:dz_deps} are given below
\begin{equation}
     \left(\frac{\pd \bs{z}}{\pd \beps}\right)_{14 \times 6}=-\left(J_{N R}\right)_{14 \times 14}^{-1}\left(\frac{\pd \bs{g}\vbr{\bs{z},\beps}}{\pd \beps}\right)_{14 \times 6} \;.
\end{equation}
The derivatives of the residual functions with respect to $\beps$ are assembled into a matrix like
\begin{equation}
     \frac{\pd \bs{g}\vbr{\bs{z},\beps}}{\pd \beps}=\begin{bmatrix}
           \rbr{\frac{\pd \bs{g}_1}{\pd \beps}}_{6\times6} \\
           \rbr{\frac{\pd \bs{g}_2}{\pd \beps}}_{6\times6} \\
           \rbr{\frac{\pd g_3}{\pd \beps}}_{1\times6} \\
           \rbr{\frac{\pd g_4}{\pd \beps}}_{1\times6}
       \end{bmatrix}_{14 \times 6}=\begin{bmatrix}
           \rbr{\frac{\pd \bs{g}_1}{\pd \beps}}_{6\times6} \\
           0_{6\times6} \\
           0_{1\times6} \\
           0_{1\times6}
       \end{bmatrix}_{14 \times 6} \;.\label{eqn:dgdeps}
\end{equation}
Matrix dimensions of terms in \Cref{eqn:consistent_tangent_final} are given below
\begin{equation}
   \rbr{\frac{\pd \bsigtdt}{\pd \beps}}_{6\times6}=\bs{P}_{6\times14}\rbr{\frac{\pd \bs{z}}{\pd \beps}}_{14\times6}\;. \label{eqn:dsigdeps_matrix}
\end{equation}
The derivatives of the solution variables with respect to $\beps$ are assembled into a matrix as follows
\begin{equation}
     \rbr{\frac{\pd \bs{z}}{\pd \beps}}_{14\times6}=\begin{bmatrix}
           \rbr{\frac{\pd \Betdt}{\pd \beps}}_{6\times6} \\
           \rbr{\frac{\pd \bsigtdt}{\pd \beps}}_{6\times6} \\
           \rbr{\frac{\pd \qdottdt}{\pd \beps}}_{1\times6} \\
           \rbr{\frac{\pd \ctdt}{\pd \beps}}_{1\times6}
       \end{bmatrix}_{14 \times 6} \;.\label{eqn:dzdeps}
\end{equation}
The projection matrix is given by
\begin{equation}
     \bs{P}_{6\times14}= \begin{bmatrix}
           0_{6\times6} & \iden_{6\times6} &0_{6\times1} & 0_{6\times1}
       \end{bmatrix}_{6 \times 14} \;,\label{eqn:projection_matrix}
\end{equation}
where $\iden_{6\times6}$ is the identity tensor of dimension 6 with all diagonal components equal to 1 and all off-diagonal components equal to 0. 

\subsection{Simplified form of geometrically nonlinear consistent tangent stiffness}
\label{subsec:Simplified form of geometrically nonlinear consistent tangent stiffness}
The form for consistent tangent stiffness in \Cref{eqn:consistent_tangent_stiffness_form} is derived as follows.
Since $J\tn$ and $\bsig\tn$ are known and kept constant during the increment, we have
\begin{align}
   \bs{C}\tdtnp&=\frac{1}{J\tdtnp} \frac{\pd}{\pd \Delta \beps} J\tdtnp \bsig\tdtnp =\frac{1}{J\tdtnp}\left(J\tdtnp \frac{\pd \bsig\tdtnp}{\pd \Delta \beps}+\bsig\tdtnp \frac{\pd J\tdtnp}{\pd \Delta \beps}\right)
  =\frac{\pd \bsig\tdtnp}{\pd \Delta \beps}+\bsig\tdtnp\left(\frac{1}{J\tdtnp} \frac{\pd J\tdtnp}{\pd \Delta \beps}\right)  \;.\label{eqn:consistent_tangent_unsolved}
\end{align}
The definition of $\Delta \beps$ from Abaqus documentation is
\begin{equation}
      \Delta \beps=\int\limits_t^{t+\Delta t} \bs{d} \; d t \;.\label{eqn:tr_delta_epsilon}
\end{equation}
Taking the trace of both sides, we have
\begin{equation}
     \operatorname{tr}(\Delta \beps)=\int_t^{t+\Delta t} \operatorname{tr}(\bs{d}) d t \;.
\end{equation}
To get relationship between $J$ and $\Delta \beps$ we apply the Jacobi formula 
\begin{equation}
     \frac{\dot{J}}{J}=\operatorname{tr}(\bs{d})=\frac{d \;}{d t}\mathrm{ln} \rbr{J} \;.\label{eqn:Jacobi_formula}
\end{equation}
Substituting the Jacobi formula in \Cref{eqn:tr_delta_epsilon}, we obtain
\begin{equation}
   \operatorname{tr}(\Delta \beps)=\ln \left(\frac{J\tdtnp}{J\tn}\right) \qtex{or} 
   \ln \left(J\tdtnp\right)=\operatorname{tr}(\Delta \beps)+\ln \left(J\tn\right) \;.
\end{equation}
Taking derivative with respect to $\Delta \beps$ we have
\begin{align}
   \frac{\pd}{\pd \Delta \beps} \ln \left(J\tdtnp\right)&=\frac{\pd}{\pd \Delta \beps} \rbr{\text { tr }(\Delta \beps)+\ln \left(J\tn\right)}\;; \\ 
   \frac{1}{J\tdtnp} \frac{\pd J\tdtnp}{\pd \Delta \beps}&=\iden\;. \label{eqn:dlnJdDeltaEps}
\end{align}
Substituting \Cref{eqn:dlnJdDeltaEps} in \Cref{eqn:consistent_tangent_unsolved} we have the required form of consistent tangent stiffness as 
\begin{equation}
     \bs{C}\tdtnp=\bsig\tdtnp \otimes\iden+\frac{\pd \bsig\tdtnp}{\pd \Delta \beps}=\bsig\tdtnp \otimes\iden+\left.\frac{\pd \bsig\tdtnp}{\pd  \beps}\right|_{\rbr{n+1}}\;. \label{eqn:consistent_tangent_used}
\end{equation}

\subsection{Numerical implementation for alternative sample tangent stiffness}
\label{subsec:Numerical implementation for alternateive sample tangent stiffness}
Since the  Cauchy stress $\bsig$ and the total strains $\beps$ are symmetric, the consistent tangent stiffness has both minor symmetries. Abaqus uses the following convention for stress-strain relationships:
\begin{align}
     &\begin{bmatrix} \sigma_{11} \\ \sigma_{22} \\ \sigma_{33} \\ \tau_{12} \\ \tau_{13} \\ \tau_{23} \end{bmatrix} =
           \begin{bmatrix}
       D_{1111} & D_{1122} & D_{1133} & D_{1112} & D_{1113} & D_{1123} \\
       D_{2211} & D_{2222} & D_{2233} & D_{2212} & D_{2213} & D_{2223} \\
       D_{3311} & D_{3322} & D_{3333} & D_{3312} & D_{3313} & D_{3323} \\
       D_{1211} & D_{1222} & D_{1233} & D_{1212} & D_{1213} & D_{1223} \\
       D_{1311} & D_{1322} & D_{1333} & D_{1312} & D_{1313} & D_{1323} \\
       D_{2311} & D_{2322} & D_{2333} & D_{2312} & D_{2313} & D_{2323} \\
   \end{bmatrix}_{6\times6}
       \begin{bmatrix}
       \varepsilon_{11} \\ \varepsilon_{22} \\ \varepsilon_{33} \\ \gamma_{12} \\ \gamma_{13} \\ \gamma_{23}
   \end{bmatrix}\;,
       \label{eqn:ABQ_4th_to_2nd_symm_map}  \\
   \text{Shear strains}\quad  & \gamma_{12} =2 \varepsilon_{12} \msemi \gamma_{13} =2 \varepsilon_{13} \msemi \gamma_{23} =2 \varepsilon_{23} \;.\nn
\end{align}
Here, when components of the stress and strain tensors are presented as $6\times 1$ matrices,  the resulting tangent stiffness matrix is $6\times6$.
The derivatives for \Cref{eqn:alternate_tangent_stiffness} are given as follows
\begin{align}
     \frac{\pd \dot{\varepsilon}_{v p(i j)}}{\pd \sigma_{k l}}&=\sqrt{\frac{3}{2}} \frac{\pd Q\rbr{\bsig, c}}{\pd \sigma_{k l}} n_{i j} 
   =\sqrt{\frac{3}{2}}\rbr{n_{i j} \frac{\pd Q\rbr{\bsig, c}}{\pd \sigma_{k l}} +Q\rbr{\bsig, c}\frac{\pd n_{i j}}{\pd \sigma_{k l}} }\;. 
\end{align}
Using $\sigma_{y p}\rbr{p, c}=(1-c) \sigma_{y p 1}\rbr{p}+c \sigma_{y p 2}\rbr{p}$, we have
\begin{align}
     &\frac{\pd Q\rbr{\bsig, c}}{\pd \sigma_{k l}}=\frac{\pd}{\pd \sigma_{k l}}\left(\frac{\sqrt{\frac{3}{2} \bs{s}:\bs{s}}}{\sigma_{y p}\rbr{p, c}}\right)^\frac{1}{n_{av}} \nn \\ 
   &=\frac{1}{n_{av}}\left(\frac{\sqrt{\frac{3}{2} \bs{s}:\bs{s}}}{\sigma_{y p}}\right)^{\frac{1}{n_{av}}-1}\left(\sqrt{\frac{3}{2}} \frac{1}{\sigma_{y p}} \frac{\pd \sqrt{\bs{s}:\bs{s}}}{\pd \sigma_{kl}}+\sqrt{\frac{3}{2} \bs{s}:\bs{s}} \frac{\pd}{\pd \sigma_{kl}}\left(\frac{1}{\sigma_{y p}\vbr{p, c}}\right)\right) \;.\label{eqn:dQdsig_unsolved}
\end{align}
Since $\sigma_{y p}\rbr{p, c}=(1-c) \sigma_{y p 1}\rbr{p}+c \sigma_{y p 2}\rbr{p}$, we obtain
\begin{equation}
     \frac{\pd}{\pd \sigma_{ij}}\left(\frac{1}{\sigma_{y p}\rbr{p, c}}\right)=-\frac{1}{\sigma_{y p}^2} \frac{\pd\sigma_{y p}\rbr{p, c}}{\pd \sigma_{ij}}  =\frac{\delta_{i j}}{3 \sigma_{y p}^2}\left((1-c) b_{p 1}+c b_{p 2}\right) \;.\label{eqn:d1sigmaydsig}
\end{equation}
Then, from \Cref{eqn:stress_qdot_relation_simplified} we obtain
\begin{equation}
      \frac{\pd Q\rbr{\sigma,c}}{\pd \sigma_{ij}} =\frac{1}{n_{av}}\left(\frac{\sqrt{\frac{3}{2} \bs{s} : \bs{s}}}{\sigma_{y p}\vbr{p,c}}\right)^{\frac{1}{n_{av}}-1}\left(\sqrt{\frac{3}{2}} \frac{n_{i j}}{\sigma_{y p}\vbr{p,c}}+\sqrt{\frac{3}{2} \bs{s} : \bs{s}} \frac{\delta_{i j}}{3 \sigma_{y p}^2}\left((1-c) b_{p1}+c b_{p 2}\right)\right) \;.\label{eqn:dQdsig} 
\end{equation}
Substituting \Cref{eqn:dQdsig} and \Cref{eqn:dndsig} in \Cref{eqn:dQdsig_unsolved}, we obtain  the final expression for $\frac{\pd \dot{\varepsilon}_{v p(i j)}}{\pd \sigma_{k l}}$.

\subsection{Diamond energy derivative example}
\label{subsec:Diamond energy derivative example}
For the elasticity rule for diamond \Cref{eqn:diamond_anvil_elasticity_rule} the components $\tilde{{T}}_{11}$ are given as follows
\begin{align}
     &\tilde{T}_{11}=\frac{\pd \Psi_d\vbr{\bs{E}_e}}{\pd \eta_1}=  c_{11} \eta_1 +c_{12}(\eta_2+\eta_3) \nn \\
   &\qquad+\frac{1}{2}c_{111} \eta_1^2+\frac{1}{2} c_{112}\left(\eta_2^2+\eta_3^2+2 \eta_1(\eta_2+\eta_{3})\right)+c_{123} \eta_2 \eta_3+\frac{1 }{2}c_{144}\eta_4^2+\frac{1}{2} c_{155}\left(\eta_5^2+\eta_6^2\right) \nn \\
   &\qquad +\frac{1}{6}c_{1111} \eta_1^3+\frac{1}{6} c_{1112}\left(\eta_2^3+\eta_3^3+3 \eta_1^2(\eta_2+\eta_{3})\right)+\frac{1}{4} c_{1122}\left(2 \eta_1 \eta_2^2+2 \eta_1 \eta_3^2\right) \nn\\
   &\qquad+\frac{1}{2} c_{1123} \rbr{\eta_1 \eta_2 \eta_3+\eta_2 \eta_3(\eta_1+\eta_2+\eta_3)}+\frac{1}{2} c_{1144} \eta_1 \eta_4^2+c_{1456} \eta_4 \eta_{5} \eta_{6}+\frac{1}{2} c_{1155} \eta_1\left(\eta_5^2+\eta_6^2\right)\nn \\
   &\qquad+\frac{1}{2} c_{1255}\left(\eta_2\left(\eta_4^2+\eta_5^2\right)+\eta_3\left(\eta_4^2+\eta_6^2\right)\right)+\frac{1}{2} c_{1266}\left(\eta_3 \eta_5^2+\eta_2 \eta_6^2\right)\;.
\label{eqn:dpsideta1}
\end{align}
Note that since Voigt strains are used in the energy function, the energy function is symmetrized with respect to the shear strain components. Hence, to find the stress components, one  needs to differentiate  with respect to the Voigt strains. 
Examples of the second derivatives of the energy function with respect to the Voigt strains for consistent tangent stiffness \Cref{eqn:anvil_consistent_tangent_stiffness} are:
\begin{align}
     \frac{\pd}{\pd \eta_1}\frac{\pd \Psi_d\vbr{\bs{E}_e}}{\pd \eta_1}&= c_{11}+c_{111} n 1+c_{112}(\eta_2+\eta_3)+\frac{1}{2}c_{1111} \eta_1^2+c_{1112} \eta_1(\eta_2+\eta_3) \nn \\
   &\quad +\;c_{1123} \eta_2 \eta_3+\frac{1}{2}c_{1144}\eta_4^2 +\frac{1}{4} c_{1122}\left(2 \eta_2^2+2 \eta_3^2\right)+\frac{1}{2} c_{1155}\left(\eta_5^2+\eta_6^2\right)\;; \label{eqn:d2psideta1eta1} \\ 
   \frac{\pd}{\pd \eta_1}\frac{\pd \Psi_d\vbr{\bs{E}_e}}{\pd \eta_2}&= c_{1456} \eta_4 \eta_5 + c_{155} \eta_6 + c_{1155} \eta_1 \eta_6 + c_{1266} \eta_2 \eta_6 + c_{1255} \eta_3 \eta_6\;. \label{eqn:d2psideta1eta2}
\end{align}
\subsection{Usefull expressions}
\label{subsec:Usefull expressions}
Invariants of second Eulerian ealstic strain tensor $\bs{B}_e$
\begin{equation}
\begin{aligned}
   &I_{1}=B_{e11}+B_{e22}+B_{e33} \; ; \; \\ 
   &I_{2}=B_{e11} B_{e22}+B_{e22} B_{e33}+B_{e33} B_{e11}-B_{e12} B_{e21}-B_{e23} B_{e32}-B_{e31} B_{e13}  \\
   &I_{3}=det(\bs{B}_e) \; .
\end{aligned} \label{eqn:Be_invariants}
\end{equation}
Derivatives of invariants of a second-order tensor with respect to the tensor
\begin{equation}
     \frac{\pd I_{1}}{\pd B_{e}}=\iden \quad ; \quad \frac{\pd I_{2}}{\pd B_{e}}=I_{1}\iden-\bs{B}_{e} \quad ; \quad \frac{\pd I_{3}}{\pd B_{e}}=\mathbf{B}_e^2-\mathrm{I}_{1} \mathbf{B}_e+\mathrm{I}_{2}\iden \; . \label{eqn:invariant_derivatives}
\end{equation}
Determinant of elastic deformation gradient in terms of invariants of Eulerian strain tensor  is
\begin{equation}
     J=det(\bs{F}_e)=\sqrt{\mathrm{det}\rbr{\bs{F}_e\cdot\bs{F}_e^{T}}}=\sqrt{\mathrm{det}\rbr{ 2\bs{B}_e+\iden}} \;,
\end{equation}
in the principal axes and values, 
\begin{align}
 &  J=\sqrt{\left(1+2 B_{e1}\right)\left(1+2 B_{e2}\right)\left(1+2 B_{e3}\right)} \nn\\ 
   & = \sqrt{1+2\left(B_{e1}+B_{e2}+B_{e3}\right)+4\left(B_{e1} B_{e2}+B_{e1} B_{e3}+B_{e2} B_{e3}\right)+8\left(B_{e1} B_{e2} B_{e3}\right)} \nn \\ 
  &=\left(1+2 I_1+4 I_2+8 I_3\right)^{1 / 2} \;.\label{eqn:detFe_BeInvariants}
\end{align}
\begin{align}
   &\frac{\pd}{\pd \bs{B}_e}\rbr{\frac{1}{J}}=\frac{\pd}{\pd J}\rbr{\frac{1}{J}}\frac{\pd J}{\pd \bs{B}_e}
   =-\frac{1}{J^2} \frac{\pd}{\pd \bs{B}_e}\left(\rbr{1+2 I_1+4 I_2+8 I_3}^{1 / 2}\right) \nn \\ 
   &=-\frac{1}{2 J^3} \frac{\pd}{\pd \bs{B}_e}\left(2 I_1+4 I_2+8 I_3\right) 
   =-\frac{1}{J^3}\left(\delta_{i j}+2\left(I_1 \delta_{i j}-B_{i j}\right)+4 \frac{\pd I_3}{\pd \bs{B}_e}\right) \;.\label{eqn:d1byJdBe} 
\end{align}

\subsection{Numerical implementation pointers}
\label{subsec:Numerical implementation pointers}
Backward Euler's method for approximating derivative for a function $y=f(x,t)$ is as follows
\begin{equation}
      \dot{f}^{(n+1)}=\left.\frac{\pd y}{\pd t}\right|_{n+1} = \frac{y^{(n+1)}-y^{(n)}}{\Delta t}\;. \label{eqn:Bacward_Eulers_method} 
\end{equation}
The velocity gradient $\bs{l}$ is calculated from the total deformation gradient $\bs{F}$ at the current time $t+\Delta t$ and the previous time $t$ using Backward Euler's method:  
\begin{equation}
      \bs{l}\tdtnpone= \dot{\bs{F}}\tdtnpone\cdot \bs{F}^{-1\rbr{n+1}} 
   = \rbr{\frac{\bs{F}\tdtnpone-\bs{F}\tn}{\Delta t}}\cdot \bs{F}^{-1\rbr{n+1}} \; . 
\end{equation}
Abaqus does not have any unit system; hence, all units need to be consistent through calculations.

\end{document}